\RequirePackage{rotating}
\PassOptionsToPackage{usenames,dvipsnames}{xcolour}
\documentclass[twocolumn,twocolappendix,iop]{openjournal}

\usepackage{hyperref}

\usepackage{amsmath,amstext}
\usepackage{ae,aecompl}
\usepackage[utf8]{inputenc}
\usepackage[figure,figure*]{hypcap}

\usepackage{url}
\usepackage{mdwlist}
\usepackage{listings}
\usepackage{rotating}
\usepackage{multirow}
\usepackage{newtxtext,newtxmath}
\usepackage{xspace}
\usepackage{natbib}
\usepackage[dvipsnames,svgnames,table]{xcolor}
\hypersetup{colorlinks,linkcolor=blue,citecolor=teal,urlcolor=violet}

\usepackage[a4paper,marginpar=10pt,headheight=20pt, right=1cm, top=1.5in, left=1in, bottom=0pt, footskip=0pt, footnotesep=10pt]{geometry}

\renewcommand{\arraystretch}{1.2}

\usepackage[T1]{fontenc}

\DeclareRobustCommand{\VAN}[3]{#2}
\let\VANthebibliography\thebibliography
\def\thebibliography{\DeclareRobustCommand{\VAN}[3]{##3}\VANthebibliography}

\newcommand{\blockfont}[1]{{\textsc{#1}}\xspace}

\usepackage{graphicx}	
\usepackage{amsmath}	

\newcommand{\omegam}{\ensuremath{\Omega_\mathrm{m}}}
\newcommand{\omegab}{\ensuremath{\Omega_\mathrm{b}}}

\newcommand{\as}{\ensuremath{A_\mathrm{s}}}
\newcommand{\ns}{\ensuremath{n_\mathrm{s}}}
\newcommand{\lcdm}{$\Lambda$CDM}
\newcommand{\wcdm}{$w$CDM}

\begin{document}

\title{A unified reanalysis of cosmic shear from Stage III surveys: \\ understanding intrinsic alignment model preferences \vspace{-1.5cm}}

\author{S. Samuroff$^{1*}$}
\author{J. Blazek$^{2}$}
\author{C. Georgiou$^{1}$}
\author{D. Sanchez-Cid$^{3}$}
\author{A. Bera$^{4}$}
\author{N. \v{S}ar\v{c}evi\'c$^{5}$}
\author{\\and The LSST Dark Energy Science Collaboration
\vspace{0.2cm}}


\affiliation{$^1$ Institut de F\'{i}sica d'Altes Energies (IFAE), The Barcelona Institute of Science and Technology, Campus UAB, 08193 Bellaterra (Barcelona), Spain}
\affiliation{$^2$ Department of Physics, Northeastern University, Boston, MA, 02115, USA}
\affiliation{$^3$ Physik-Institut, University of Z\"urich, Winterthurerstrasse 190, CH-8057 Z\"urich, Switzerland}
\affiliation{$^4$ Department of Physics, The University of Texas at Dallas, Richardson, Texas 75080, USA}
\affiliation{$^5$ Department of Physics, Duke University Durham, NC 27708, USA}

\email[$^*$]{ssamuroff@ifae.es}

\begin{abstract}
We present a unified analysis of real-space cosmic shear measurements from three contemporary galaxy imaging surveys: the Dark Energy Survey Year 3 (DES Y3), the Kilo Degree Survey data release 5 (KiDS-Legacy) and Hyper Suprime-Cam Subaru Strategic Program Year 3 (HSC Y3). We develop and validate an analysis framework for comparing these data, including consistent modelling, priors and derivation of scale cuts. Using this framework, we compare a range of intrinsic alignment models across and within surveys. We see up to $1.5\sigma$ variation in the mean value of the matter clustering amplitude $S_8$ and up to $35\%$ change in the marginalised uncertainty, depending on the choice of IA model. Notably, however, HSC Y3 is more stable to these choices, suggesting some level of self-calibration afforded by narrower redshift distributions and deeper data. 
We find the model preferences to be significantly affected by the choice of scale cuts, with the exclusion of small scales effectively reducing the variance between models of differing complexity. The choice of two-point statistic is also seen to have a significant impact, primarily driven by their different ability to separate out B-modes. 
We see some evidence for a linear alignment amplitude that evolves with redshift, with HSC Y3 favouring a power law with a negative slope. The overall picture is consistent with a non-monotonic $A_1(z)$ function, which peaks and then falls away at high $z$. We also find all surveys, to differing degrees, prefer a small or negative tidal alignment coefficient $b_{\rm TA}$, which diverges from the interpretation of this parameter as a galaxy bias for source galaxies. Projected forward into a simulated Rubin Observatory Legacy Survey of Space and Time (LSST) Y1 like analysis, we show that likely scenarios drawn from the TATT parameter posteriors from Stage III data can translate into $>5\sigma$ bias in $S_8$ if a simple 2-parameter NLA model is assumed.
\end{abstract}


\maketitle

\section{Introduction}\label{sec:intro}

Over the past decade or so the study of weak lensing as a probe of cosmology has developed into a precision science. The first detection of lensing by the continuous background of dark matter between us and distant galaxies happened over 25 years ago \citep{kaiser00,vanWaerbeke00,wittman00,bacon00}. While early papers recognised the potential of cosmic shear, measurements were limited by small sample sizes, leading to very large statistical uncertainties on cosmological parameters (see, for example, \citealt{hoekstra02,jarvis03,hamana03}). The theoretical promise was, however, sufficient to motivate dedicated instruments designed to image millions of galaxies over large volumes of the low-redshift universe. The largest of these so-called Stage III surveys (a term to describe the current generation of surveys coined by the US Dark Energy Task Force 20 years ago; \citealt{albrecht06}) are the Dark Energy Survey (DES; \citealt{flaugher15}), the Kilo Degree Survey (KiDS; \citealt{wright24}) and Hyper Suprime-Cam Strategic Survey Program (HSC-SSP or more commonly just HSC; \citealt{aihara18}). These have allowed measurement of the properties of large scale structure at low $z$ of a few percent, which in turn motivated funding for even bigger, more powerful instruments. At the present time we are between eras; two of the three major Stage III surveys have released their final lensing analyses (DES Y6 and KiDS-Legacy; \citealt{y6-3x2pt,y6-cosmicshear,wright25}). The final HSC results are in progress \citep{dalal23,li23}. Simultaneously, Stage IV galaxy imaging surveys such as the Rubin Observatory Legacy Survey of Space and Time (LSST), \textit{Euclid} and the Nancy Grace Roman Space Telescope (\citealt{spergel15,ivezic19,euclid25}) have begun to take data in the first steps of what will be huge programmes covering tens of thousands of square degrees to greater depth than possible with older telescopes. 

The precision allowed by these instruments has brought sustained focus on understanding and reducing sources of systematic error. One outstanding source is an effect known as intrinsic alignment (IA; see e.g. \citealt{troxel18,lamman24,chisari25}), which comes from the fact that galaxies tend to align with each other locally due to the gravitational potential around them. This local alignment of shapes can contaminate lensing measurements, leading to potential biases in cosmological parameters if not properly accounted for \citep{krause16,blazek19,campos23,navarro26}. Unfortunately the impact of IA is difficult to predict from first principles due to a non-trivial dependence on galaxy properties (colour, luminosity, morphology etc; \citealt{heymans06,hirata07,heymans13,samuroff18,johnston19,samuroff22,hervas25,georgiou25,navarro25}). For this reason, the most common strategy in lensing analyses is to marginalise over the parameters of an analytic IA model with wide priors. Even here, however, there are generally implicit priors in the choice of model and which parameters to include \citep{campos23}. Given that this process accounts for a potentially large proportion of the systematic error budget in Stage III surveys (see \citealt{y6-cosmicshear} Fig. 7), understanding IAs is important for future cosmology analyses. 

One route both for understanding the impact of analysis choices on cosmological inference, and for identifying possible systematics, is the unified analysis. There have been a handful of such studies \citep{troxel18a,chang19,joudaki20,deskids23,longley23,jefferson25,porredon25}, which have set out to analyse multiple lensing data sets from different experiments within a consistent framework.
Unlike some of those previous papers cited above, our aim in this study is not to combine data or to present the tightest cosmological constraints possible from each given dataset. These data, have been the subject of rigorous highly-validated analyses, representing years of work from the respective collaborations. Rather what we are seeking to do here is to zoom in on one particular aspect of the analysis to consider in more detail. We will study what the various lensing data can tell us about intrinsic alignments, quantitatively comparing IA models of varying complexity on each survey. We will also consider the impact of priors choices and IA parametrisations, seeking to better understand how they impact cosmological inference.

A caveat to this kind of study is that cosmic shear data is subject to various forms of systematics (e.g. redshift calibration error, baryon feedback etc), the impact of which may be degenerate with IA. Although measures are taken to control them, by nature lensing data has greater sensitivity to possible systematics than measurements constructed to isolate a single effect (e.g. direct IA studies, B-mode null tests, PSF $\rho$ statistics).

This paper is structured as follows: in Section \ref{sec:data} we introduce the weak lensing data sets we will use in this work, briefly summarising the calibration choices made by the different collaborations. In Section \ref{sec:theory} we then describe the modelling choices adopted for this paper. In Section \ref{sec:results} we set out our results using these three data sets, and discuss the relative preferences in terms of intrinsic alignments and what they suggest for future surveys. Section \ref{sec:interpretation} considers the possible causes of these trends, and what we can draw from them. In Section \ref{sec:diff_scale_cuts} we consider some candidate mitigation methods to reduce sensitivity to IA model choices. Section \ref{sec:lsst} then considers what the Stage III model preferences could mean if propagated to a mock LSST analysis. We conclude in Section \ref{sec:conclusions}.

\vspace{0.5cm}
\section{Cosmic shear data sets}\label{sec:data}

In this paper we make use of three of the newest lensing data sets, from DES Y3\footnote{The DES Y6 $3\times2$pt and shear results papers are public at the time of writing \citep{y6-cosmicshear, y6-3x2pt}, but the data and likelihoods are not. For this reason, and because Y3 is already reasonably constraining, we use DES Y3 for this work.}, KiDS-Legacy and HSC Y3. We will briefly describe the respective survey properties and pipelines below. Since our focus here is on modelling choices, we do not modify the data processing or remeasure data vectors. In all cases, we use the public data vectors, covariance matrices and estimated redshift distributions. As such, we provide a fairly high level overview for context, but refer reader to the survey collaboration papers cited for further details. For a visual representation of where these surveys are in relation to each other, see Figure 1 of \citet{y6-3x2pt}. A summary of the different survey properties can be found in Table \ref{tab:surveys}. The data vectors and associated scale cuts (as explained in Section \ref{sec:theory}) are shown in Figures \ref{fig:xipm_des}-\ref{fig:xipm} (Appendix \ref{app:scale_cuts}).

\begin{table}
	\centering	 
	\vspace{-0.2cm}
	\begin{tabular}{l|ccc}
		\hline
		    & DES Y3 & KiDS-Legacy & HSC Y3 \\ 
            \hline
        Area [sq. deg.] & 4143 & 1347 & 416 \\
        Bands & $griz$ (wide)  & $ugriZYJHK_s$ & $grizy$ \\
              & $grizJHK_s$ (deep) & & \\
        $n_{\rm eff}$ [/sq. arcmin] & 5.59 & 8.79 & 14.96 \\
        Redshift Bins & 4 & 6 & 4 \\
		\hline
	\end{tabular}
 \caption{A comparison of the properties of the different lensing catalogues used in this work. As discussed in Section \ref{sec:data} we do not re-do data calibration or repeat measurements beyond what exists in the literature. }\label{tab:surveys}
\end{table}

\begin{figure}
    \centering    \includegraphics[width=\columnwidth]{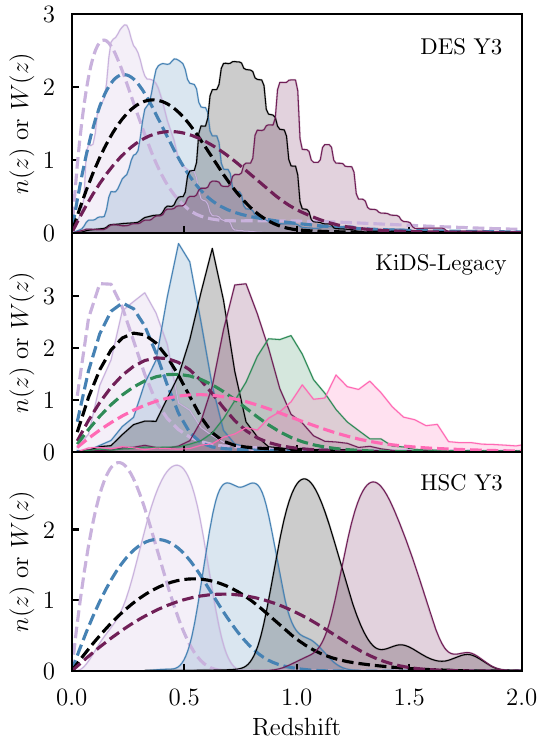}
    \caption{Estimated photometric redshift distributions for the lensing data sets considered in this paper. From top we have DES Y3 (as estimated using the SOMPZ + WZ method, \citealt*{y3-sompz}); KiDS-Legacy (estimated using a slightly different SOM-based method, \citealt{kidsL_nofz,vandenBusch22}); HSC Y3 (obtained using DESI cross-correlations, \citealt{choppindejanvry25b}). In each case we show both the estimated distributions (shaded curves), and the predicted lensing kernel for each bin (dashed). Note that both the $n(z)$ and the lensing kernels have been normalised to 1 over the redshift range shown. \vspace{0.25cm}
    }
    \label{fig:nofz}
\end{figure}

\subsection{DES Y3}

The Dark Energy Survey (DES) was a six-year campaign using the Blanco telescope at the Cerro Tololo Inter-American Observatory (CTIO), Chile. The survey has a footprint of around 5000 square degrees. Data were taken in five bands $grizY$, covering a region of the optical and near infrared spectrum. Object detection was performed on the multi-band coadded images using Source Extractor \citep{bertin96}. Photometry for the resulting catalogue was estimated using Multi-Object Fitting \citep{y3-gold} to correct for blending. Galaxy shapes were obtained by fitting a Gaussian profile simultaneously to the $riz$ single-epoch images, and calibrated using a technique called \blockfont{MetaCalibration} (see \citealt*{y3-cat} and the references therein). The catalogue has a magnitude cut at $i<23.5$, designed to limit the sample to galaxies with reliable redshift estimates \citep*{y3-cat}.
The final Y3 footprint of 4143 square degrees includes initial masking of bright stars and foreground objects \citep{y3-gold}, bad pixel masking \citep*{y3-cat} and finally the imposition of a joint mask to match the Y3 fiducial lens sample \citep{y3-kp}.
Photometric redshift binning and estimation of the $n(z)$ in each bin were performed using a Self-Organising Map (SOM; see \citealt{campos24} for discussion) based algorithm, which incorporates information from DES deep fields \citep*{y3-deepfields} and overlapping spectroscopic samples \citep*{y3-sompz}. Additional information from clustering redshifts, or cross-correlation between the source sample and overlapping samples with well-known redshift distributions, is also incorporated to improve the $n(z)$ estimates (often referred to as the WZ method; see \citealt*{y3-wz} for details). Finally image simulations are used to estimate the impact of redshift dependent blending, allowing a correction factor to be applied \citep{y3-imagesims}.
The published cosmology results of \citet*{y3-cosmicshear2}; \citet{y3-cosmicshear1} also include ratios of galaxy-galaxy lensing measurements on small scales as an additional likelihood (referred to as shear ratios; SR). As this adds information about IAs on scales at which simpler models are expected to fail, we choose not to include SR in our DES Y3 analyses.
We finally note that the DES Y3 data vector used in this work has a minor update to the redshift binning compared to the version in the original papers. This was identified in \citet{mccullough24} (see their Footnote 5), and results in a small difference in the measured correlation functions (but not the redshift distributions themselves).

After cuts, the DES Y3 cosmic shear analysis (\citealt*{y3-cosmicshear2}; \citealt{y3-cosmicshear1}) included just over 100 million galaxies with a mean redshift of $z\sim0.63$ and an effective number density of $n_{\rm eff} = 5.59 $ galaxies/arcmin$^2$. These galaxies are divided into four roughly equal number redshift bins. The estimated redshift distributions within each of these bins are shown in the top panel of Figure \ref{fig:nofz}. For all DES Y3 analyses in this work, we use the public data products (two-point measurements, $n(z)$, covariance matrix) available on the data release page\footnote{\url{https://des.ncsa.illinois.edu/releases/y3a2}}.

\subsection{KiDS-Legacy}

The Kilo-Degree Survey (KiDS) is a weak lensing survey from the European Southern Observatory, using the OmegaCAM on the Very Large Telescope (VLT; again in Chile, on Cerro Paranal). The primary images were taken in the $r-$band. When combined with infrared data from the VIKING survey (VISTA Kilo-degree INfrared Galaxy survey), galaxies are observed in nine optical and near-infrared bands, $u g r i Z Y J H K_s$ \citep{wright19}. KiDS-Legacy covers just over 1300 square degrees, and forms the fifth KiDS data release \citep{wright24}\footnote{\url{https://kids.strw.leidenuniv.nl/DR5/index.php}}. The final mask is designed to remove bad regions from scattered light and bright sources and involves both automated and manual artefact flagging (see \citealt{wright24} for details). The catalogues benefit from both larger calibration samples and methodological improvements in the pipeline, summarised in \citet{wright25} Sec. 3.1. 

Shear estimates for KiDS galaxies were obtained using \emph{lens}fit \citep{miller13}, and calibrated using image simulations \citep{kannawadi19,li24}. There is no explicit faint magnitude cut but the median $5\sigma$ limiting magnitude in the $r$ band is 24.8.
Redshift binning was performed using point-estimates from a template-based photometric redshift code called \blockfont{BPZ} \citep{benitez04}, and $n(z)$ estimates were then made using a SOM-based algorithm (see \citealt{kidsL_nofz} and \citealt{vandenBusch22} for details). Calibration of the mean in each bin and estimation of uncertainties was then done using SKiLLS, which is a set of multi-band image simulations constructed using cosmological mock catalogues \citep{li24}. \blockfont{MICE2} mocks were used as validation, to test the sensitivity to the choice of simulation \citep{crocce15,vandenBusch20}.
The final redshift distributions were further validated using clustering redshifts with spectroscopic redshift samples \citep{hildebrandt21}.

The KiDS-Legacy source sample contains $\sim41$ million galaxies, with an effective number density of $n_{\rm eff}=8.79$ galaxies/arcmin$^2$ \citep{wright25}. Galaxies are divided into six redshift bins (middle panel Figure \ref{fig:nofz}).

\subsection{HSC Y3}

The Hyper Suprime-Cam Subaru Strategic Program (HSC) is a weak lensing imaging survey carried out using the Hyper Suprime-Cam wide-field camera on the the Subaru Telescope (in Hawaii, on the summit of Mauna a Wākea/Maunakea). The survey includes ``wide", ``deep" and ``ultradeep" layers, each of which were observed in five broad filters $grizY$, plus additional narrow-band filters in the deep and ultradeep layers. The median seeing for HSC is relatively small compared with DES and KiDS, allowing for high image quality. When the wide survey fields are combined, they cover an area of roughly 450 square degrees to a depth of $i\sim26$. This includes a masking strategy designed to remove bright stars and image artefacts described in \citet{aihara22} (see their Sec 4.2.7 for a summary).

The image processing pipeline and deblending is described in detail in \citet{li22}. Galaxy shapes were measured from $i-$band coadded images using an algorithm called \blockfont{Re-Gaussianization} (see \citealt{li22} Section 3.1.2 and \citealt{hirata03}). The galaxy shapes were then calibrated using image simulations as described in \citet{mandelbaum18}.
The catalogue selection includes a cut at $i<24.5$, which limits the number of very faint objects \citep{li22}. The fiducial photometric redshift distributions for HSC Y3 were based on three of the more traditional template-based photo$-z$ codes. Binning was carried out using point estimates from the \blockfont{DNNz} code. Instead of the original $n(z)$ estimates within those bins, we opt to use the updated ones presented in \citet{choppindejanvry25,choppindejanvry25b}. Those papers use the WZ methodology with spectroscopic samples from DESI DR1 and DR2 to improve the redshift calibration, especially in the upper two bins. Notably the re-calibration places informative priors on the upper two redshift bins, replacing the wide uniform priors of \citet{dalal23,li23}, and thus significantly improving the constraining power of the HSC Y3 data.

After cuts, the HSC source sample contains $\sim25$ million galaxies over 416 square degrees. Given the depth, the effective number density is somewhat higher than that of DES and KiDS, at $n_{\rm eff}=14.96$ galaxies/arcmin$^2$. The galaxies are divided into four equal number bins, shown in the lower panel of Figure \ref{fig:nofz}. 
The HSC measurements used in this work were part of the public data release, available at this page\footnote{\url{http://gfarm.ipmu.jp/~surhud/}}.

\vspace{0.5cm}
\section{Modelling}\label{sec:theory}

\subsection{Cosmology, priors and sampling}

\begin{table}
	\centering	 
	\vspace{-0.2cm}
	\begin{tabular}{lcc}
		\hline
		Parameter & Fiducial value & Prior \\ \hline
            $\as \times 10^9$ & 1.831 & $[0.5, 5.0]$ \\
            $\omegam$ & 0.31 & $[0.1, 0.6]$ \\
            $\omegab$ & 0.051 & $[0.03, 0.07]$ \\
            $h$ & 0.69 & $[0.58, 0.80]$\\
            $\ns$ & 0.965 & $[0.93, 1.00]$\\
            $m_\nu$ [eV] & 0.077 & $[0.06, 0.6]$ \\
            $\mathrm{log}_{10}T_{\rm AGN}$ & 7.7 & $\delta[7.7]$ \\
		\hline
          $A_1$ & 0 & [-1,3] \\
          $A_2$ & 0 & [-3,3] \\
          $\eta_1$, $\eta_2$ & 0 & $\mathcal{N}(0,3)$ \\
          $\beta_1$, $\beta_2$ & 0 & $\mathcal{N}(0,3)$ \\
          $b_{\rm TA}$ & 0 & [-2,2] \\
          $A_{1 \delta}$ & 0 & [-2,6] \\
          $\eta_{1\delta}$ & 0 & $\mathcal{N}(0,3)$ \\
         \hline
	\end{tabular}
 \caption{A summary of the shared priors used in this paper. Square brackets $[a,b]$ indicate a flat prior over the range shown, while $\mathcal{N}(\mu,\sigma)$ denotes a Gaussian with mean $\mu$ and standard deviation $\sigma$. These priors are applied in all analyses presented in this paper, regardless of the data set and IA model being considered. The fiducial values correspond to $S_8=0.77$ and $\sigma_8=0.76$. The lower section shows priors on IA parameters. Note that different parameters are relevant for different models and are not all varied in any one case.\vspace{-0.1cm}}\label{tab:cosmology_priors}
\end{table}

Our fiducial cosmological model is a flat $\Lambda$CDM model with six free parameters. We choose to sample the following: \omegam, $10^9 \times A_\mathrm{s}$, \ns, \omegab, $h$, $m_\nu$. They are all varied with wide flat priors, as shown in Table \ref{tab:cosmology_priors}. To estimate the nonlinear matter power spectrum we use \blockfont{CAMB} \citep{lewis00} and \blockfont{HMCode2020} \citep{mead20}. As we will return to below, we also use the \blockfont{HMCode2020} halo model to account for the effects of baryon feedback, adopting a fixed value of $\mathrm{log}_{10}T_{\rm AGN} = 7.7$ (the same as \citealt{y6-modelling}). The basic model taking us from nonlinear $P(k)$ at a given cosmology to predicted cosmic shear two-point functions $\xi_\pm$ follows \citet{y3-methods}. That is, we use the Limber approximation \citep{loVerde08} to estimate angular power spectra, and the transforms given in Equation 19 of \citet{y3-methods} to obtain predictions as a function of $\theta$. The approach to $\theta$ averaging the model prediction here differs slightly from that used in the fiducial KiDS and HSC analyses. We explore this further is Appendix \ref{app:theta_binning} and find the DES-like and KiDS-like averaging approaches are interchangeable at the precision of current data. 

We use the \blockfont{CosmoSIS}\footnote{\url{https://cosmosis.readthedocs.io/en/latest/}} \citep{zuntz15} framework for evaluating our model and sampling over its parameters. Likelihood sampling is performed using \blockfont{Nautilus} \citep{lange23}, which is a fast nested sampling algorithm\footnote{$n_\mathrm{live} = 4000$, discard\_exploration = T, 
$n_\mathrm{networks} = 16$}. This method has been shown to be significantly faster than many widely used sampling methods while giving posteriors of similar accuracy. 

\subsection{Posteriors and parameter constraints}\label{sec:modelling:projection_effects}

It is well established at this point that the standard Bayesian methodologies for presenting cosmological results can suffer from prior volume effects (see \citealt{y6-modelling} for discussion). In other words, the position and shape of marginalised posteriors can be subject to shifts that arise from the volume of the prior, or from nonlinearities in how the data vector responds to changes in less-constrained parameters. While not technically biases, such effects can complicate the interpretation of results and lead to apparent tensions between data sets impacted to differing degrees.
To account for this, when comparing models, we do not only consider marginalised mean parameter values, but also a range of other statistics. This includes the best $\chi^2$ achieved by the model and the Bayesian evidence $\mathcal{Z}$, defined as the probability of measuring the observed data $D$ assuming a particular model $M$. 
When comparing two models used to analyse the same data, a useful quantity is the Bayes ratio:
\begin{equation}
    R = \frac{\mathcal{Z}_{M_1}}{\mathcal{Z}_{M_2}}
\end{equation}
\noindent
where $M_1$ and $M_2$ are the two models under consideration. As discussed elsewhere \citep{y6-cosmicshear}, $R$ is prior-dependent. In the context of model comparison, this can be thought of as an advantage: the metric naturally penalises empty parameter volume that does not contribute to describing the data. It does mean, however, we should be careful not to over-interpret the exact numbers, since the width of ``uninformative" priors can have an impact, even if they do not change the posterior. Ideally one might re-run each model with a range of reasonable prior choices, and use the variation in $R$ as an uncertainty estimate. Given the high computational cost of such an exercise, and the relatively strong trends accompanied by $\chi^2$ differences seen in Section \ref{sec:results}, we choose not to pursue such an approach in this paper.
Where relevant we also compute the \emph{projected joint highest posterior density} region (PJ-HPD), as defined in \citealt{joachimi20}. In brief, this is the highest posterior density region that encompasses $68\%$ of the marginal posterior mass for a given parameter. The PJ-HPD should, by construction, encompass the \emph{maximum a posteriori} (MAP) point.

We note that we are using \blockfont{nautilus} for our sampling, which gives a denser sampling around the posterior maximum than comparable nested sampling algorithms (e.g. \blockfont{PolyChord} or \blockfont{MultiNest}; \citealt{handley15,feroz09}).
There is still some noise in the MAP parameter values estimated with \blockfont{nautilus}, but it gives us a stable estimate for the best $\chi^2$ value, used for estimating best fits and $p-$values. For assessing the goodness-of-fit we also calculate an effective number of parameters $N_{\rm param, eff}$ for each model using the process described in Appendix \ref{app:nparam}.

\subsection{Mitigating baryonic feedback and small scale systematics}

From many studies of the mass distribution in hydrodynamic simulations, we know that baryonic physics (primarily feedback from Active Galactic Nuclei) can shift matter around on small scales, and thus alter the matter power spectrum at high $k$ \citep{chisari19}. Although simulations are largely consistent in showing that baryon feedback tends to suppress clustering power, they differ considerably in their predictions of the magnitude and scale dependence of the suppression (see e.g. \citealt{vanDaalen20,arico21,pandey_baryons23,bigwood24,schaller24,bera26}). This presents a significant systematic uncertainty in modelling cosmic shear. The most common approach to this, which we also follow in this work, is to cut the worst affected angular scales.

In order to compare the data sets fairly, we apply a consistent baryon mitigation strategy to the three surveys, broadly following the approach of \citet{y6-cosmicshear}. Note that this differs slightly from the original methodologies in \citet*{y3-cosmicshear2}; \citet{y3-cosmicshear1,wright25,li23}, who each present their own approaches. In short, we apply scale cuts to each $\xi_\pm$ measurement in order to render our analysis insensitive to the details of small scale baryonic physics. We will summarise the process used to derive the cut for each bin pair below, but a fuller description can be found in Appendix \ref{app:scale_cuts}. That Appendix also includes an approximate translation of the minimum angular scales to physical separation. We see there that our analyses of the three surveys (after scale cuts) have more or less the same minimum comoving scale.

Since our model includes a fixed amount of baryonic contamination (as predicted by \blockfont{HMCode2020} with $\mathrm{log_{10}}T_{\rm AGN} = 7.7$), we need our scale cuts to protect us both against more extreme and less extreme baryon feedback scenarios. 
To do this, we generate two mock data vectors for each survey: (a) containing no feedback (i.e. a dark matter only, or DMO, \blockfont{HMCode2020} prediction), and (b) containing the $P(k)$ suppression predicted by the most extreme of the \blockfont{bahamas} simulations ($\mathrm{log}_{10} T_{\rm AGN}=8.0$; see \citealt{mccarthy18}). These serve as upper and lower bounds on what is considered plausible. For simplicity, these mock data contain zero IA signal. The contaminated cases are compared to a baseline data vector $D_0$ generated using the fiducial $\mathrm{log_{10}}T_{\rm AGN} = 7.7$ model. For each subset of the data vector (a particular bin pair $ij$ in either $\xi_+$ or $\xi_-$), we iteratively remove points until the $\chi^2$ between baseline and both contaminated data vectors reaches some decided threshold value. Since this iteration is done for each bin pair and the threshold is fixed, the overall $\chi^2$ is distributed evenly across the data vector. For each set of trial scale cuts, we run mock analyses. To avoid having to re-test our cuts for different IA models, we run these mock analyses with the most constraining possible IA setup (i.e. with all IA parameters fixed to zero)\footnote{This is not entirely optimal for the constraining power of any particular model, and the result likely differs from what we would do in a cosmological analysis with a single fiducial model. It does, however, allow us to compare IA models on the same scales and avoids the need to re-run the scale cut validation process for each new IA model we wish to consider.}.
A set of cuts ``passes" if the bias in both $S_8$ and in the 2D $S_8-\omegam$ plane is below $0.5 \sigma$ (the same value used in \citealt{y6-cosmicshear}; see \citealt{y6-modelling} for discussion). In this way we define a robust set of cuts for each data set.
For DES Y3, KiDS-Legacy and HSC this process leaves us with 291 (184 in $\xi_+$ and 107 in $\xi_-$, $73\%$ of the total), 
274 (168 and 106, $72\%$)
and 193 (119 and 74, $84\%$\footnote{The relatively large fraction in this case is, at least in part, down to the format of the public HSC data. As we can see in Figure \ref{fig:xipm}, the measurement in $\xi_-$ has a built-in cut-off at $\theta_{\rm min}=10$ arcmin, which means many points that would be removed by our scale cuts are already absent.}) data points respectively (note that the $\theta$ binning is not the same in the three cases). We calculate the signal-to-noise ($S/N$) of the three data vectors using eq. (4) of \citet{y6-cosmicshear}, and find values of 32, 24 and 25 respectively for DES Y3, KiDS-Legacy and HSC Y3.

For comparison, we also define a set of conservative cuts. For this we set the threshold $\chi^2 = 0.2$. The idea here is that these cuts are less optimal in terms of constraining power, but they should be robust to baryonic feedback to well below the $0.5\sigma$ tolerance set above. We confirm using our mock data that both DMO and \blockfont{bahamas-8} scenarios give bias $<0.2\sigma$ using these cuts (see Appendix \ref{app:scale_cuts} and Table \ref{tab:scale_cuts} for a summary). 

Finally we test the fiducial cuts for each survey against data vectors generated with a power spectrum emulator. Specifically we test using the \blockfont{EuclidEmu2} \citep{knabenhans21} nonlinear dark matter power spectrum emulator. In each case, and with both sets of scale cuts, we find only very small shifts ($<0.2\sigma$), suggesting uncertainty in the nonlinear matter power spectrum is subdominant for the current generation of models, and at the precision of the current surveys. Note that this is consistent with the conclusions of \citet{y6-modelling,wright25,deskids23,y3-methods,joudaki20}.

\subsection{Observational systematics}\label{sec:modelling:obssys}

In this paper we do not recalibrate any of our lensing data sets, or remeasure two-point functions. With one exception discussed below, when running our cosmological analyses we adopt the treatment for observational systematics used in the original papers. In more detail:
\begin{itemize}
    \item \textbf{DES Y3}: We allow one shear calibration parameter $m^i$ and one parameter $\Delta z^i$ that shifts the mean redshift per redshift bin. We thus have eight free nuisance parameters, which are varied with the uncorrelated Gaussian priors listed in \citet*{y3-cosmicshear2} and \citet*{y3-cosmicshear1}. Note that the DES Y6 analysis \citep{y6-cosmicshear} employs a more complex method for incorporating photo$-z$ error, as well as correlations between shear and redshift parameters. At Y3 precision, however, the uncorrelated $\Delta z$/$m$ approach was found to be sufficient (see Appendix F of \citealt{y6-modelling}).
    \item \textbf{KiDS-Legacy}: We follow \citet{wright25} and vary one $\Delta z^i$ parameter per bin (a total of 6). As discussed in that paper, the published KiDS-Legacy analysis adopted correlated Gaussian priors to account for correlations in photo$-z$ error between bins. We do the same here. The public KiDS covariance matrix also includes a contribution that analytically marginalises over shear calibration uncertainty. As a result, our KiDS-Legacy chains do not include free $m^i$ parameters, unlike equivalent DES and HSC ones.
    \item \textbf{HSC Y3}: We again mostly follow the methodology of the original analysis here, in this case \citet{li23}. This includes four shear calibration parameters, with uniformly zero-centred Gaussian priors of width 0.01. Uncertainty in the redshift distributions is parametrised with a mean shift per bin $\Delta z^i$. Note that we choose to use the recalibrated redshift distributions and priors on $\Delta z$ of \citet{choppindejanvry25b}, since this represents a major improvement in both constraining power and a better representation of the shape of the distributions.  
    Since the published analysis of \citet{li23,dalal23} use a covariance matrix derived from 1404 mock catalogues rather than an analytic estimator, this does not need to be recomputed after the update to the $n(z)$.
    Finally, \citet{li23} opted to also marginalise parameters accounting for higher-order error in the modelling of the point spread function (PSF). This adds another four parameters (see \citealt{li23} Sec IV-E and Table II for details). Overall, then, our HSC Y3 reanalysis has 12 free parameters for observational systematics. 
    
\end{itemize}

\subsection{Modelling Intrinsic Alignments}\label{sec:modelling:ias}

\begin{figure*}
    \centering
    \includegraphics[width=2\columnwidth]{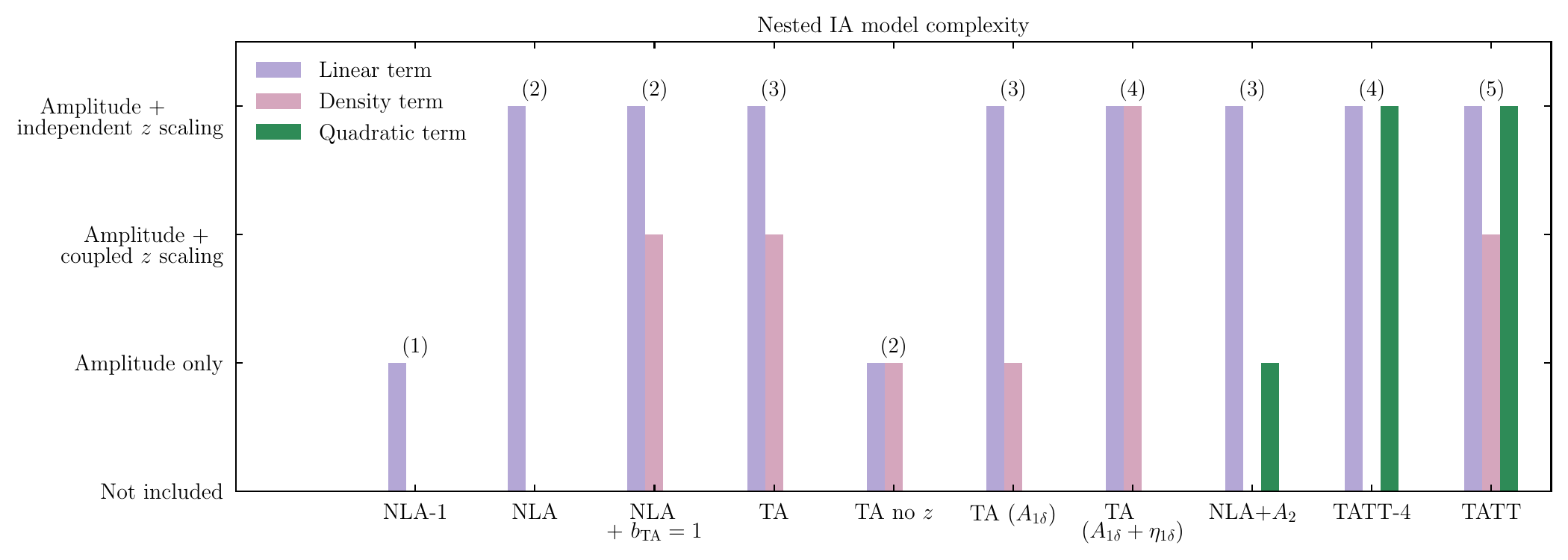}
    \caption{An overview of the models described in Section \ref{sec:modelling:ias} and Table \ref{tab:models}. Models in the TATT nested family have 3 terms (Equation \ref{eq:tatt_expansion}; represented here by vertical bars), each of which can have an associated amplitude and redshift scaling parameter. In the case of the density term there is a middle option, where the $z$ dependence is coupled to that of the linear term. The number in brackets shows the number of free parameters in each model. Note this excludes model re-parametrisations such as the linear and per bin variants.}
    \label{fig:model_complexity}
\end{figure*}

\subsubsection{Higher-order IA terms}

Intrinsic alignment modelling is done in the framework of the tidal alignment and tidal torque (TATT) model of \citet{blazek19}. This model is essentially an expansion in powers of the tidal field ($s$) up to a certain order, including linear and quadratic terms, as well as a term dependent on the product of the tidal and matter density fields $\delta \times s$: 

\begin{equation}\label{eq:tatt_expansion}
    \gamma^{\rm I}_{ij} = C_1s_{ij} + C_{1\delta} \delta s_{ij} + C_2\sum_k s_{ik}s_{kj}.
\end{equation}

Each of the contributions is scaled by an amplitude $C_X$, which is analogous to a galaxy bias coefficient at a given order in the galaxy density field. Note that in principle there is another second order term, $C_t t_{ij}$, which we are neglecting here (see \citealt{blazek19}). The coefficients in Equation \ref{eq:tatt_expansion} can be rewritten in terms of a series of amplitudes that we can readily sample: $A_1$ (the linear term), $A_2$ (quadratic term) and $A_{1\delta}$ (density weighted linear term). For details see \citet{blazek19} (see also \citealt*{y3-cosmicshear2} and \citealt{y6-modelling}, although beware of differences in notation). Like most papers before, by convention we relate $A_{1\delta}$ to $A_{1}$ via a linear factor $b_{\rm TA}$, which we sample. However we also consider models where $A_{1\delta}$ is sampled directly in Section \ref{sec:results:bta}. The various power spectra entering the TATT model are evaluated using \blockfont{fast-pt} \citep{mcewen16,fang17}, as implemented in \blockfont{CosmoSIS}. By fixing or freeing terms in Equation \ref{eq:tatt_expansion} one can define nested subsets of TATT with different levels of flexibility. For a summary of all the nested variants considered in this paper see Figure \ref{fig:model_complexity}.

\subsubsection{Redshift dependence}

Current spectroscopic data sets have not yet given us a clear indication of how IAs evolve with redshift (see e.g. \citealt{samuroff22} for discussion). On top of this, IAs are known to vary with galaxy properties, and so any redshift dependence in the selection function of the lensing sample will induce an effective redshift dependence in the IA signal. 
To this point, the most common parametrisation, used to marginalise our uncertainty, is a power law \citep{joachimi11}. Under this model, the IA amplitudes $A_1$ and $A_2$ take the form:
\begin{equation}\label{eq:ia_power_law}
    A_{1,2}(z) = A_{1,2} \times \left ( \frac{1+z}{1+z_0} \right )^{\eta_{1,2}}.
\end{equation}
\noindent
Here $\eta_i$ is a power law index, controlling how rapidly the IA amplitude increases/decreases with redshift. The term in the denominator $z_0$ is a pivot redshift, which we can choose. Although there is no ``correct'' choice of $z_0$, the choice does impact the interpretation of the free amplitude (since in a model with redshift dependence, $A_{1,2}$ is effectively the amplitude \emph{at the pivot redshift}). It can also affect the shape of the posterior, and the behaviour of the model in multi-dimensional parameter space. 
Using noiseless simulated data we identify optimised values $z_{0, \mathrm{DES}} = 0.3$, $z_{0, \mathrm{KiDS}} = 0.3$ and $z_{0, \mathrm{HSC}} = 0.5$, which were found to minimise projection effects in the $\eta_{1,2}$ parameters\footnote{This test consisted of running simulated analyses using a range of pivot redshifts in the model. In all cases the model could reproduce the data perfectly, but overly high or low $z_0$ produced a skew in $\eta_{1,2}$ towards the upper or lower edge of the prior. The values shown were found to remove this skew, leaving the posteriors correctly centred (see also \citealt{y6-modelling} for a discussion of a similar exercise).}. Note this differs slightly from the pivot at $z_0=0.62$ commonly used in previous analyses (\citealt*{y3-cosmicshear2}; \citealt{y3-cosmicshear1}; \citealt{dalal23}; \citealt{li23}).

An alternative parametrisation is a linear one. One can easily re-formulate the equation above as:
\begin{equation}\label{eq:ia_linear}
    A_{1,2}(z) = A_{1,2} + \beta_{1,2} \times (z - z_0).
\end{equation}
\noindent
Instead of the power law index $\eta$, we now have a linear slope $\beta$. Note that as above, we have a pivot redshift $z_0$, which must be chosen. This parametrisation has benefits, in that it is simple and does not suffer from numerical effects in the way Equation \ref{eq:ia_power_law} does as the amplitude parameter approaches zero. It also allows for a change in the sign of the IA signal at high/low redshift, behaviour that is not possible with a power law.

Later in the paper we also consider model variants with either one free amplitude (NLA; $A_1$), or two free amplitudes (TATT; $A_1$, $A_2$) per redshift bin. These parameters $A^{1...N_{\rm z bins}}_1$ and $A^{1...N_{\rm z bins}}_2$ are varied with flat uncorrelated priors, as described below. 
This is designed to add flexibility, since it allows arbitrary variation between bins, including non-monotonic behaviour and sign flips. Analogously to how galaxy bias and magnification are often treated \citep{pandey25}, however, it does rely on a lack of evolution \textit{within} each redshift bin (at least beyond the passive evolution caused by factors of the growth factor $D(z)$, which appear in the definitions of $A_1$ and $A_2$), which itself is an assumption.

The models above are different from the fiducial KiDS-Legacy model. Details can be found in \citet{wright25}, but in brief their ``NLA$-M$" model has an effective redshift dependence that emerges from including explicit halo mass and red fraction scalings. Since this model uses a KiDS-specific mass calibration \citep{fortuna25}, we do not include it here.

\subsubsection{Intrinsic alignment priors}

Our fiducial choice of IA priors follows \citet{y6-cosmicshear}. Note that unlike with nuisance parameters for observational systematics, where we have informative priors derived for each survey (see Section \ref{sec:modelling:obssys}), the priors on IA parameters are intended to be uninformative. As such, it is valid to apply the same priors for each of the 3 surveys.
For $A_1$ this means a flat prior $A_1\in[-1,3]$. We can justify the upper bound by noting that this parameter is relatively well constrained. We can see this both from published results and from our mock chains: for a mean $A_1\sim 0-1$, the $2\sigma$ posteriors are easily contained by the bound $A_1<3$; the parameter space $A_1 \in [3,6]$ is largely unfilled for reasonable amplitude values. The lower bound can be justified with physical and empirical arguments. We expect a tidal alignment signal such as that seen in bright low redshift red galaxies \citep{samuroff22} to give positive $A_1$. If blue galaxies are aligned by a different mechanism, and the result is close enough to a TA type signal that it can be absorbed by the linear IA term, this could result in mildly negative $A_1$. However, given the lack of a clear detection of IAs in blue galaxies \citep{samuroff22,mccullough24}, we expect any possible such signal to be small. 
For $A_2$ the argument is simpler -- for each of the surveys considered here, the posteriors are largely constrained within the $A_2\in[-3,3]$ bounds. 
For the redshift parameters $\eta_1$ and $\eta_2$ we impose wide Gaussian priors $\mathcal{N}(0,3)$ with a mean value of 0 and width $\sigma=3$. Although the mean is somewhat arbitrary, the Gaussian width is sufficient to allow significant shifts, should the data prefer them. This setup is arguably a better reflection of our prior knowledge about IAs and their evolution with redshift; instead of cutting off at a particular value, a Gaussian prior instead gradually downweights more extreme scalings without forbidding them.
In variants with $b_{\rm TA}$ we impose a flat prior in the range $[-2,2]$, which is designed to be completely agnostic about the value of this parameter. 

\section{Results}\label{sec:results}

\begin{figure*}
    \centering
    \includegraphics[width=2\columnwidth]{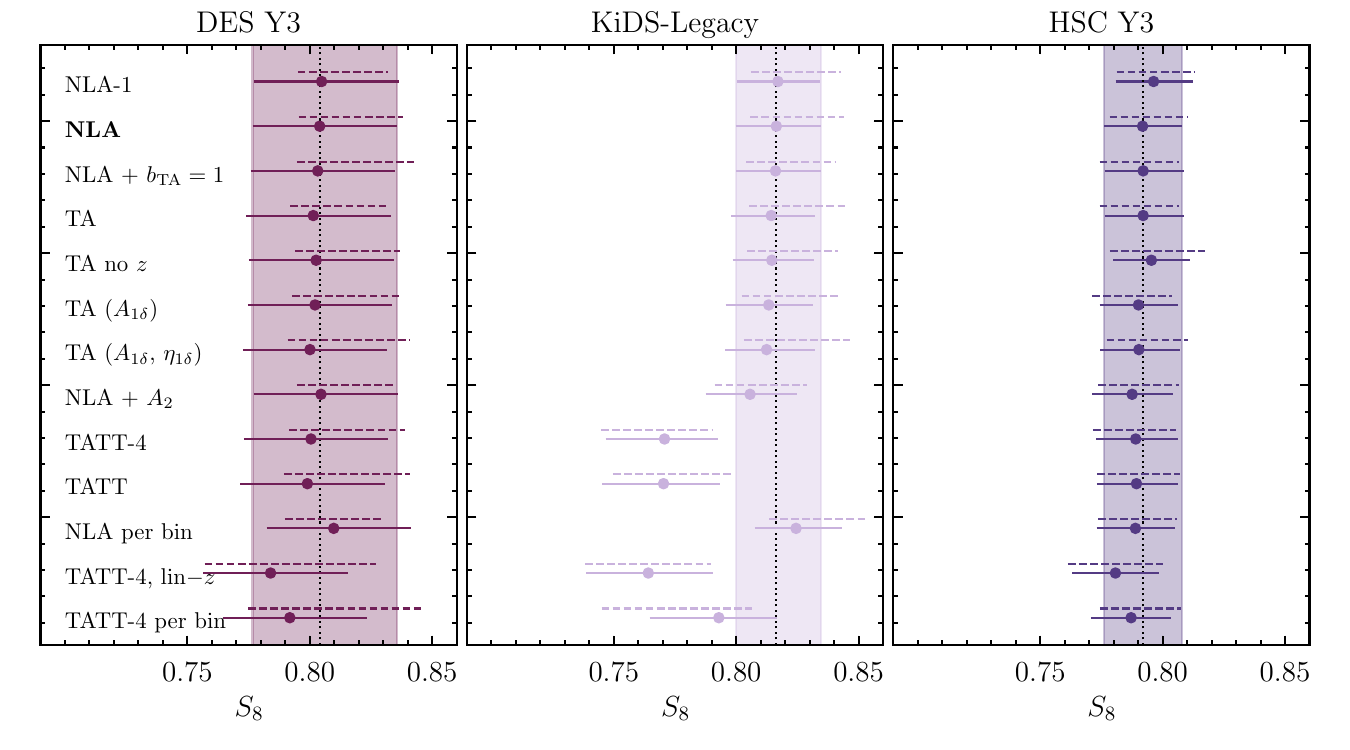}
    \caption{A summary of the best-constrained cosmological parameter $S_8$ from three lensing surveys, assuming different IA models. The solid error bars and points show the marginal mean and $1\sigma$ confidence interval in each case. The shaded band and vertical dotted line in each case is the baseline NLA model. The dashed horizontal lines are the PJ-HPD region, as estimated from the chains (see Section \ref{sec:theory}). DES and HSC are very stable to different choices around complexity and parametrisation.
    KiDS-Legacy shows a shift of about $1.5\sigma$, driven by the inclusion of a redshift dependent quadratic alignment term $A_2(z)$.
    }
    \label{fig:s8_1d_allmodels}
\end{figure*}

In this section we carry out a model comparison between TATT subspaces using our 3 data sets. In each case we use two main metrics to gauge the value of an extra model term: the ratio of Bayesian evidences $R$ and the difference in best-fit $\Delta \chi^2$. For the purposes of systematically comparing models, it is useful to choose a setup as a baseline. For this we follow \citet{deskids23} and adopt a two parameter NLA model ($A_1$, $\eta_1$). Note that this choice is simply a way of structuring the analysis, and does not affect our results. A summary of $S_8$ constraints under all of the models considered below can be found in Figure \ref{fig:s8_1d_allmodels}. Here we show both the marginal posterior means (solid lines) and also the PJ-HPD region (dashed). Goodness-of-fit and model comparison statistics can also be found in Table \ref{tab:models}. We will refer back to both of these as we discuss each model. 

For completeness we also include results using KiDS-1000 \citep{asgari21} in Appendix \ref{app:kids1000}. These data are less constraining and correlated with KiDS-Legacy, but nonetheless may be interesting for reference. 

\subsection{Baseline comparison: NLA and TATT models}

\begin{figure*}
    \centering
    \includegraphics[width=\columnwidth]{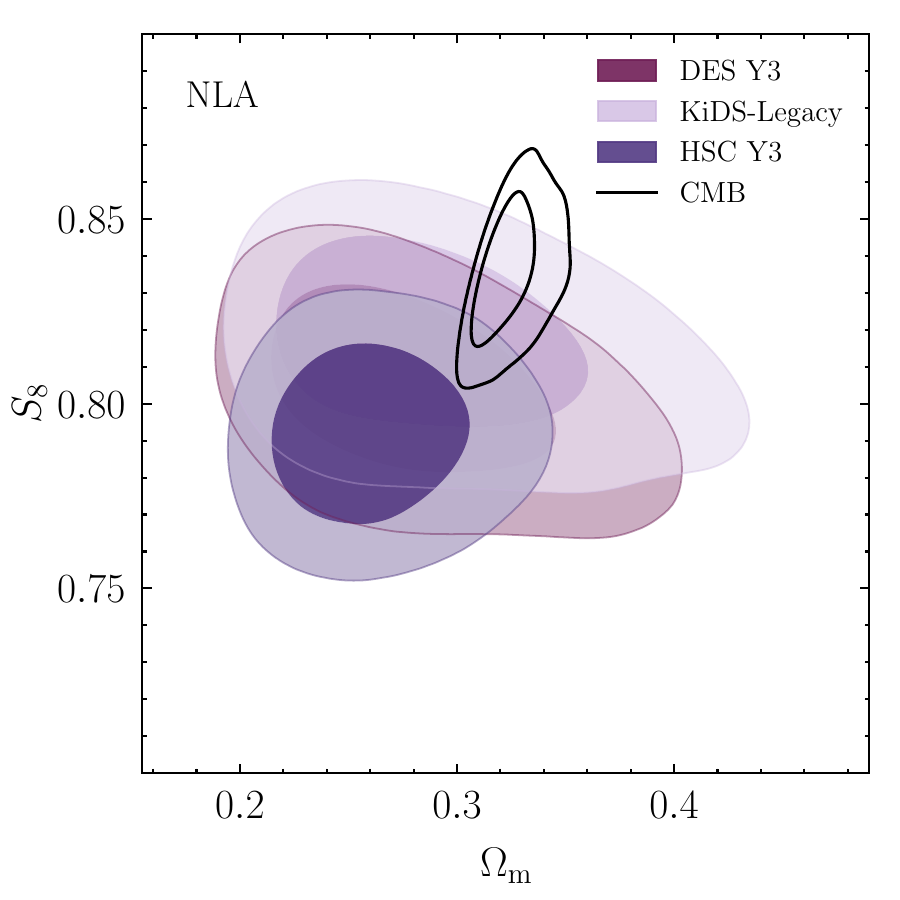}
    \includegraphics[width=\columnwidth]{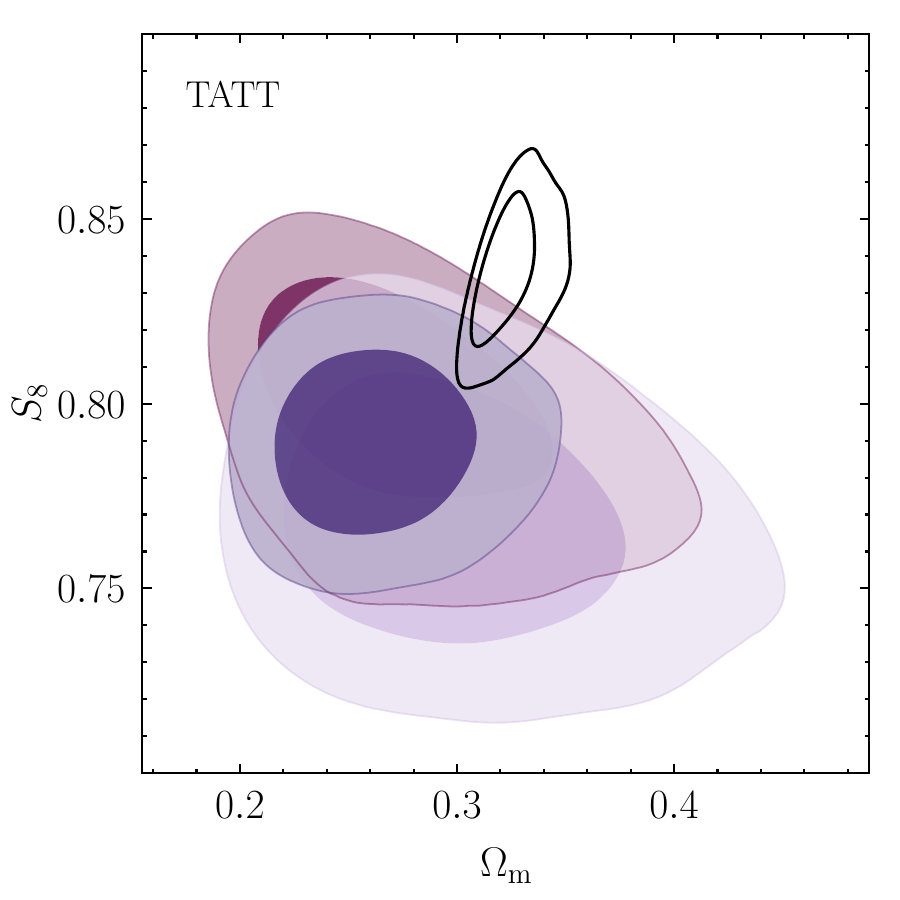}
    \caption{Posteriors ($68\%$ and $95\%$ confidence intervals) on cosmological parameters from the three weak lensing surveys described in Section \ref{sec:data}. We show both the baseline NLA model (2 parameters; left) and a maximally flexible TATT model (5 parameters; right). For comparison in black we also show constraints on these parameters from a combination of CMB primary measurements, without CMB lensing (\emph{Planck} + SPT + ACT; see \citealt{y6-3x2pt} for details). To see how these compare with published cosmology results for these datasets see Appendix \ref{app:des_binning}.}
    \label{fig:s8omm_baseline}
\end{figure*}

We show baseline posterior constraints on the matter clustering amplitude $S_8$ and the mean matter density $\Omega_{\rm m}$ in Figure \ref{fig:s8omm_baseline} (also the ``NLA'' and ``TATT'' rows in Figure \ref{fig:s8_1d_allmodels}). For discussion of how these compare with the published results for these surveys, see Appendix \ref{app:des_binning} and Figure \ref{fig:published_vs_reanalysed}. The left hand panel shows the 2-parameter NLA model described above. The right hand panel shows a maximally flexible TATT model (5 free parameters with uninformative priors). As we can see, when analysed consistently in our model framework, all three datasets are consistent with each other, and lie slightly below the preferred CMB value of $S_8$. This is true under both of the assumed IA models. We should note here that the apparently strong constraint on $\Omega_{\rm m}$ from HSC Y3 is an artifact of the fact that the posterior hits the prior edge in $\Omega_{\rm m} - A_{\rm s}$ space, which makes the projected contours appear smaller (see \citealt{dalal23} Sec. V.G. for discussion).

\begin{table*}
	\centering	 
	\vspace{-0.2cm}
	\begin{tabular}{ll||ccc|ccc|ccc}
		\hline
              & Free & & \textbf{DES Y3} & &  & \textbf{KiDS-Legacy} &  &  & \textbf{HSC Y3} &  \\
            \textbf{Model} & parameters & $\mathcal{Z}/\mathcal{Z}_{\rm NLA}$ & $\chi^2/N_{\rm dof}$ & $p(>\chi^2)$ & $\mathcal{Z}/\mathcal{Z}_{\rm NLA}$ & $\chi^2/N_{\rm dof}$ & $p(>\chi^2)$ & $\mathcal{Z}/\mathcal{Z}_{\rm NLA}$ & $\chi^2/N_{\rm dof}$ & $p(>\chi^2)$ \\
            \hline
            \hline
            no IA & - & 5.90 & $315/287$ & 0.12 & 3.48 & $294/271$ & 0.16 & 0.01 & $222/189$ & 0.05 \\
            NLA-1 & $A_1$ & 1.09 & $315/286$ & 0.12 & 1.07 & $294/270$ & 0.15 &  0.37 & $218/189$ & 0.07  \\
            \textbf{NLA} & $A_1,\eta_1$ & 1.00 & $315/286$ & 0.12 & 1.00 & $294/270$ & 0.15 & 1.00 & $214/188$ & 0.09  \\
            NLA + $b_{\rm TA}=1$ & $A_1,\eta_1$ & 0.49 & $315/286$ & 0.12 & 0.49 & $294/270$ & 0.15 & 0.11 & $219/188$ & 0.06 \\
            TA  & $A_1,\eta_1,b_{\rm TA}$ & 0.73 & $315/286$ & 0.12 & 0.81 & $295/270$ & 0.15 & 0.59 & $212/187$ & 0.10  \\
            TA no $z$ & $A_1,\eta_1,b_{\rm TA}$ & 0.79 & $315/286$ & 0.12 & 0.85 & $295/270$ & 0.14 & 0.16 & $218/188$ & 0.07 \\
            TA ($A_{1\delta}$) & $A_1,\eta_1,A_{1\delta}$  & 0.08 & $315/285$  & 0.11 & 0.16 & $295/270$ & 0.14 & 0.30 & $214/187$ & 0.09  \\
            TA ($A_{1\delta}$, $\eta_{1\delta}$)  & $A_1,\eta_1,A_{1\delta},\eta_{1 \delta}$ & 0.09 & $315/286$ & 0.11 & 0.61 & $285/270$ & 0.26 & 0.28 & $213/187$ & 0.09   \\
            NLA + $A_2$  & $A_{1},\eta_1,A_2$ & 0.17 & $314/285$ & 0.11 & 0.99 & $291/270$ & 0.18 & 0.75 & $211/187$ & 0.12  \\
            TATT-4  & $A_{1},\eta_{1}, A_{2},\eta_{2}$ & 0.20 & $314/286$ & 0.12 & 12.10 & $282/269$ & 0.28 & 0.60 & $211/187$ & 0.11  \\
            TATT  & $A_{1},\eta_{1},A_{2},\eta_{2},b_{\rm TA}$ & 0.14 & $314/285$ & 0.12 & 7.50 & $282/269$ & 0.28 & 0.23 & $211/186$ & 0.10  \\
            \hline 
            NLA per bin & $A_1^{i}$ & 0.15 & $314/286$ & 0.12 & 0.25 & $294/268$ & 0.14 & 0.49 & $214/187$ & 0.09   \\
            TATT-4 lin$-z$ & $A_{1},\beta_{1},A_{2},\beta_{2}$ & 0.22 & $312/285$ & 0.13 & 22.60 & $281/269$ & 0.29 & 1.87 & $210/187$ & 0.12  \\
            TATT-4 per bin & $A_1^{i},A_2^{i}$  & 0.00 & $310/283$ & 0.13 & 0.03 & $285/265$ & 0.12 & 0.30 & $209/185$ & 0.12   \\
		\hline
	\end{tabular}
 \caption{A comparison of IA models across three lensing surveys. The cosmology and IA model space is the same for each row, though the different surveys each have their own specific observational nuisance parameters. For each of DES Y3, KiDS-Legacy and HSC Y3 we show the Bayesian evidence ratio $R$ (evaluated relative to the baseline 2-parameter NLA model) and a $p-$value, calculated using the effective number of degrees of freedom (see Appendix \ref{app:nparam}). For each IA model we also specify the free parameters, as defined in Section \ref{sec:results}. In the ``pre bin" cases the parameters are defined per redshift bin, $i = 1,2,...N_{\rm zbin}$.  }\label{tab:models}
\end{table*}

As has been noted elsewhere \citep{y6-cosmicshear}, the general trend is for higher order TATT terms to shift the preferred $S_8$ downwards, at least to some degree.
Interestingly, however, the impact is different in the three cases. For DES Y3, opening up the model space asymmetrically widens the contours to low $S_8$, effectively shifting the mean downwards while leaving the upper $1\sigma$ contour relatively stable. This may be put down to internal degeneracies in the parameter space, an idea supported by the fact that the extended model does not particularly improve the best fit or the Bayesian evidence (compare the NLA and TATT rows in Table \ref{tab:models} in the DES Y3 section). Overall we see a shift of $\Delta S_8 = 0.18\sigma$, and a small (roughly $25\%$) increase in the marginalised error on $S_8$ when switching between models.

In contrast, KiDS-Legacy does seem to prefer the more complex model, with a Bayes ratio $R=7.5$ in favour of 5 parameter TATT (compared with NLA). We can also see a more coherent shift in the contours of $\Delta S_8 = 1.5 \sigma$ combined with an fairly significant improvement in the best $\chi^2$ ($\Delta \chi^2\sim 12$). The shift is also present in both marginalised mean and MAP/PJ-HPD statistics, suggesting that it cannot be explained by differing projection effects in the two models (notice the agreement between dashed and solid lines in Figure \ref{fig:s8_1d_allmodels}). We should note that this is qualitatively similar to the recent DES Y6 results, which report a slightly smaller shift between the models considered here ($\Delta S_8=1\sigma$), with a Bayes ratio of $\mathcal{Z}_{\rm TATT}/\mathcal{Z}_{\rm NLA}=2.5$ and a $\Delta \chi^2\sim10$ (\citealt{y6-cosmicshear}; see their Fig. 3 and Table IV). It is also similar to the trend seen when doing the same comparison for KiDS-1000 (see Appendix \ref{app:kids1000}). Exactly which parameters are causing this shift will be explored more in the sections below.

We can next compare the HSC Y3 contours in dark blueish purple. As we can see, the contours change very little in either constraining power or preferred cosmology when the extra flexibility is added. 
It is likely that what we are seeing here is an improved level of self-calibration afforded by greater depth and cleaner separation between redshift bins. That is, HSC constrains the parameters well enough to avoid major loss of cosmological constraining power or projection effects. This seems plausible, given how different forms of data have been shown to help mitigate model biases \citep{samuroff24}. It is also in line with the recent findings of \citet{navarro26}, who show comparable uncertainties on $S_8$ while modelling IA with NLA or TATT in a simulated \emph{Euclid} like setup.
This is encouraging for LSST (and Stage IV surveys in general), as it implies that the systematic uncertainty from IA modelling will decline as the data gets deeper and more constraining.   

\subsection{Tidal alignment}\label{sec:results:bta}

We next analyse our three datasets again, including an extra free parameter $b_{\rm TA}$ (which scales the $\delta s$ term in Equation \ref{eq:tatt_expansion}) on top of the 2 parameter baseline (NLA) model. The posteriors on $S_8$ and IA parameters are shown in Figure \ref{fig:ta_all}. This model corresponds to ``TA'' in Figure \ref{fig:s8_1d_allmodels}. From the three surveys we obtain marginalised mean values of $b_{\rm TA}$:

\begin{figure}
    \centering
    \includegraphics[width=\columnwidth]{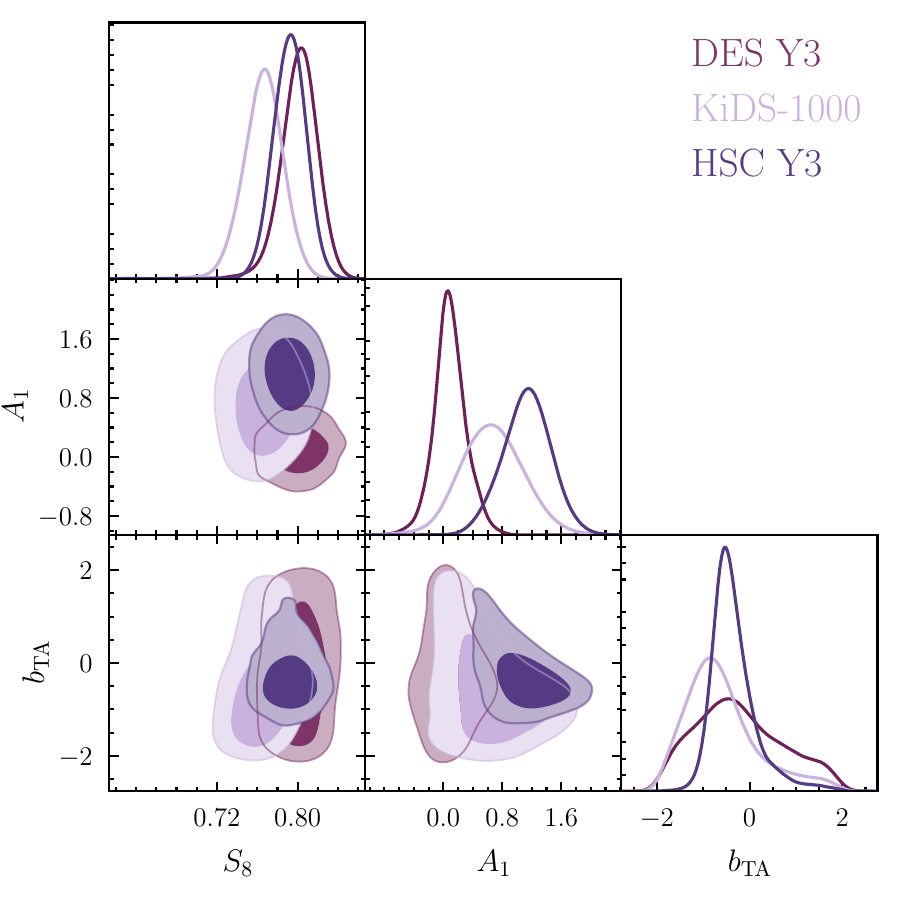}
    \includegraphics[width=\columnwidth]{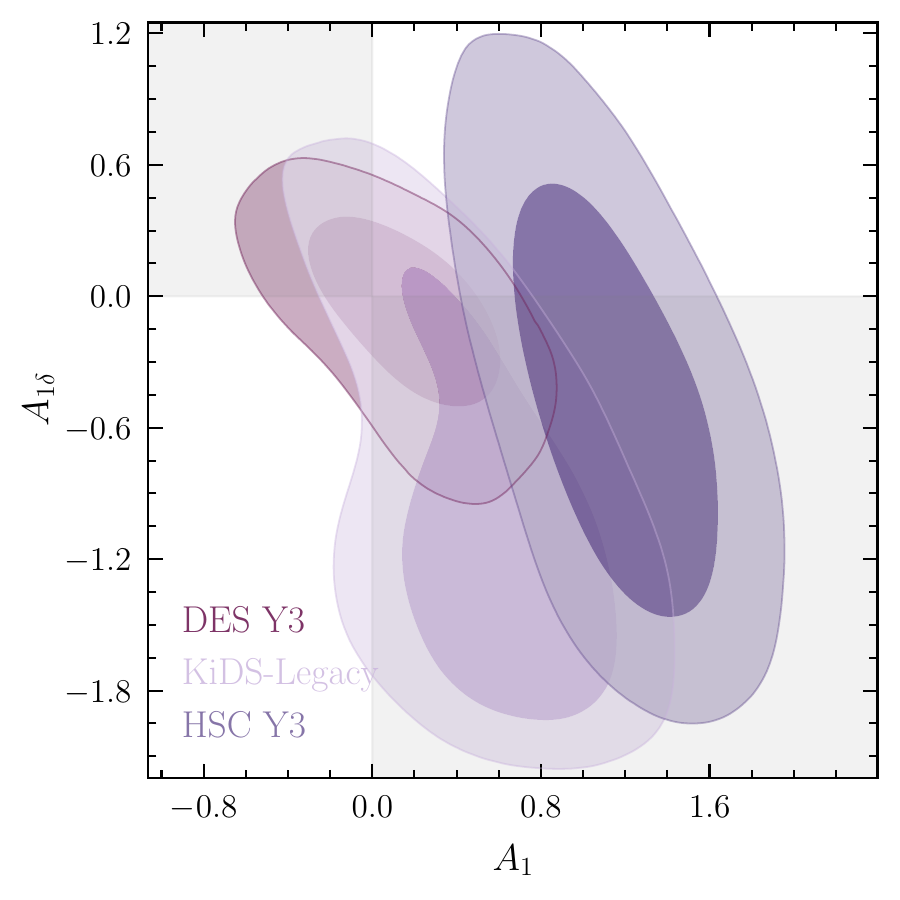}
    \caption{$68\%$ and $95\%$ posterior confidence intervals from our 3 lensing surveys when assuming a 3 parameter tidal alignment model ($A_1$, $\eta_1$, $b_{\rm TA}$). In all cases the data prefer mildly negative values for $b_{\rm TA}$. In the lower panel we show a version of the same analysis that decouples $A_1$ and $A_{1\delta}$ and allows them to vary independently. The grey shaded regions in this space correspond to $b_{\rm TA}<0$. \vspace{0.2cm}}
    \label{fig:ta_all}
\end{figure}

\begin{equation}
    b_{\rm TA} = -0.21^{+0.79}_{-1.26} \quad \quad \; \text{[DES Y3]}
\end{equation}
\begin{equation}
    b_{\rm TA} = -0.31^{+0.65}_{-1.33} \quad \quad \; \text{[KiDS-Legacy]}
\end{equation}
\begin{equation}
    b_{\rm TA} = -0.34^{+0.26}_{-0.51} \quad \quad \; \text{[HSC Y3]}.
\end{equation}

\noindent
Interestingly, all of these datasets favour mildly negative values for this parameter. Indeed the galaxy bias-like value of $b_{\rm TA} = 1$ chosen by \citet{y6-modelling} for simulated tests is disfavoured by all data considered by $1\sigma$ or more. If we compare versions of the model with $b_{\rm TA}$ fixed to either 1 or 0, $R$ always favours the latter, with $R = \mathcal{Z}_{b_{\rm TA}=0}/\mathcal{Z}_{b_{\rm TA}=1} =  2.0$, $1.7$ and $8.8$ for the DES Y3, KiDS-Legacy and HSC Y3 respectively. Reassuringly, at least at the precision of these 3 datasets, the choice of NLA with $b_{\rm TA}=0$ or 1 does not significantly change the posteriors on cosmological parameters.

We should note that the weaker constraints on this parameter from DES and KiDS come from the fact that the preferred $A_1$ in these datasets is small. Since, by convention, $A_{1\delta} = b_{\rm TA} A_1$, any sensitivity to $b_{\rm TA}$ vanishes as $A_1\rightarrow0$. For this reason we also run a version of the model with $A_{1\delta}$ sampled directly (i.e. with the same form as Equation \ref{eq:ia_power_law}, $A_{1\delta}(z) = A_{1\delta} [(1+z)/(1+z_0)]^{\eta_{1\delta}}$). For this we choose a flat prior $A_{1\delta} \in [-2,6]$, which is the range implied by the combination of $b_{\rm TA}\in[-2,2]$ and $A_1\in[-1,3]$\footnote{Though note the two are not entirely equivalent. If $A_{1 \delta}$ is the product of random variables drawn from two uniform distributions (as in the case of sampling $A_1$ and $b_{\rm TA}$), the distribution of the derived $A_{1 \delta}$ is not itself uniform. }.
The resulting posteriors are shown in the lower panel of Figure \ref{fig:ta_all}. The marginalised means for the 3 cases are:

\begin{equation}
    A_{1 \delta} = -0.08^{+0.31}_{-0.25} \quad \quad \; \text{[DES Y3]}
\end{equation}

\begin{equation}
    A_{1 \delta} = -1.03^{+0.26}_{-0.86} \quad \quad \; \text{[KiDS-Legacy]}
\end{equation}

\begin{equation}
    A_{1 \delta} = -0.46^{+0.59}_{-0.46} \quad \quad \; \text{[HSC Y3]}.
\end{equation}

\noindent
In all three cases, the bulk of the posteriors lie in the $A_1>0$, $A_{1\delta}<0$ quadrant, which is consistent with negative $b_{\rm TA}$ (the grey shaded regions in the lower panel of Figure \ref{fig:ta_all}).

A similar preference for negative values of $b_{\rm TA}$, has also been seen in the literature. The same 3 parameter model when run on DES Y6 cosmic shear \citep{y6-cosmicshear} disfavours positive values with more confidence: $b_{\rm TA}=-0.72^{+0.21}_{-0.25}$. We also see the same thing for KiDS-1000 in Appendix \ref{app:kids1000}. Although not statistically significant, we also see a pile up of posterior power at the low end of the $b_{\rm TA}$ prior in \citet{anbajagane25} (see the $b_{\rm TA}$ panel of their Fig. B6).
Measurements of $b_{\rm TA}$ by \citet{paviot26} and \citet{navarro26} using \emph{Euclid}'s \blockfont{Flagship} simulation \citep{castander25} are likewise negative at a significance of several $\sigma$ (see their Fig. 3, where $A_{1\delta}$ in their notation is $b_{\rm TA}$ in ours). Using essentially the same semi-analytic methodology with the MICE simulations \citep{crocce15}, \citet{hoffmann22} similarly see a preference for negative $b_{\rm TA}$ in their red sample (their Fig. 14). Recent work by \citet{ichikawa26} also shows hints of what may be the same effect in the \blockfont{Dark Quest} simulations.
In certain (although not all) samples direct IA measurements have also shown the same preference (see, for example, the RML sample in \citealt{samuroff22} Fig. 10). The fact that this trend seems to exist across surveys and types of measurement suggests it is unlikely to be the result of untracked systematics absorbed by the IA model. What exactly the physical mechanism for $b_{\rm TA}<0$ could be, however is a more difficult question to answer (see discussion in Section \ref{sec:interpretation}).

We should finally note that although the cosmology is generally stable under most variants of the tidal alignment model, there is one exception. Specifically, if we allow the $A_{1\delta}$ term to vary independently from $A_1$, with its own redshift dependence, we see a downward shift of around $1\sigma$ for KiDS-Legacy (see Figure \ref{fig:s8_1d_allmodels} ``TA ($A_{1\delta}$, $\eta_{1\delta}$)''). It is interesting that cases with either no redshift dependence (``TA ($A_{1\delta}$)'', ``TA no $z$''), or where it is pinned to that of $A_1$ (``TA") do not show such a shift. We will return to this in Section \ref{sec:results:zdependence} below. Note that although the overall fit of the model is improved somewhat, in terms of Bayesian evidence the ``TA ($A_{1\delta}$, $\eta_{1\delta}$)'' variant is mildly disfavoured ($R=0.61$ relative to the baseline NLA).

\subsection{Quadratic alignment}

\begin{figure}
    \centering
    \includegraphics[width=\columnwidth]{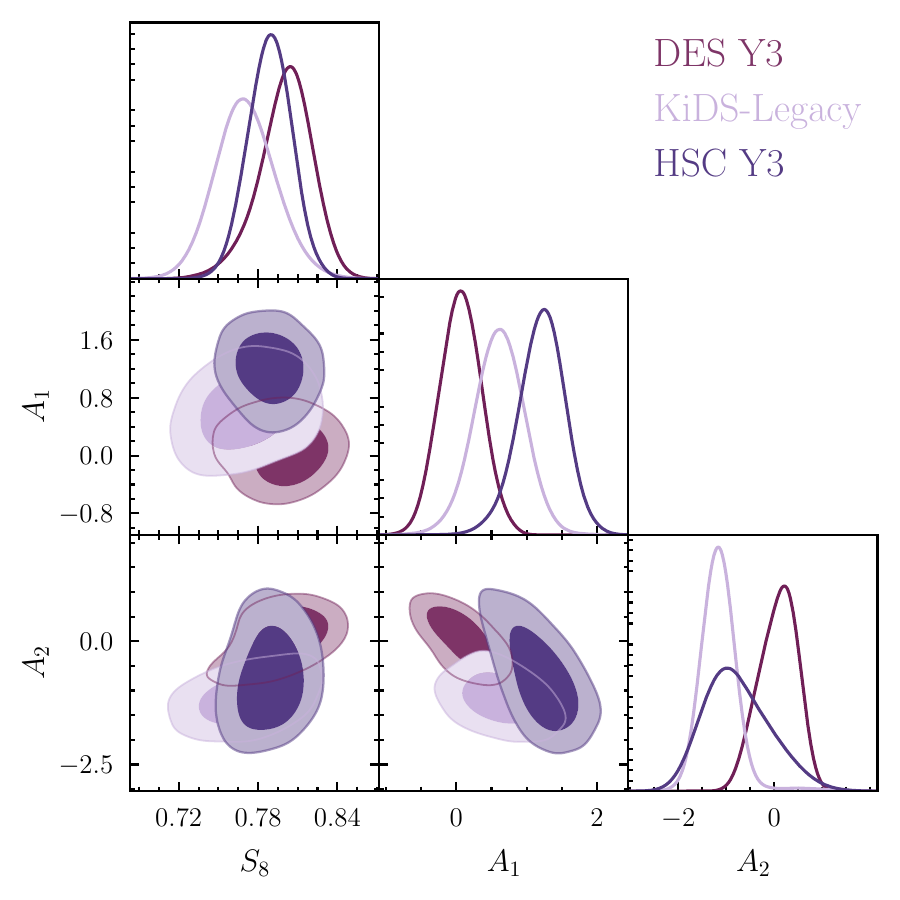}
    \caption{$68\%$ and $95\%$ posterior confidence intervals when assuming a 4 parameter TATT model ($A_1$, $\eta_1$, $A_2$, $\eta_2$ with $b_{\rm TA}=0$). We can see a preference for non-zero $A_2$ values in the cases of KiDS-Legacy and HSC Y3. \vspace{0.4cm}}
    \label{fig:tatt4_all}
\end{figure}

Next, we take our baseline NLA model and we introduce an additional $A_2(z)$ contribution (i.e. the term in Equation \ref{eq:tatt_expansion} with a quadratic scaling in the tidal field $s$). We show the posteriors on $A_2$ in Figure \ref{fig:tatt4_all}, which also correspond to the ``TATT-4'' row in Figure \ref{fig:s8_1d_allmodels}. Whereas DES Y3 continues to be consistent with no alignment ($A_1=A_2=0$), we can see some slight preference for negative $A_2$. This is more pronounced in the case of KiDS-Legacy, which disfavours $A_2=0$ at about $2.3\sigma$.
HSC also tends towards negative $A_2$, but again the contour is broad and $A_2=0$ is only just outside the $1\sigma$ bound (the marginalised $68\%$ confidence interval is at -0.2). 
All three surveys disfavour large positive values: DES Y3 and HSC Y3 independently impose similar upper bounds (at $95\%$ confidence):
\begin{equation}
    A_{2} < 0.80  \quad \quad \; \text{[DES Y3]}
\end{equation}

\begin{equation}
    A_{2} < 0.63  \quad \quad \; \text{[HSC Y3]}.
\end{equation}
For KiDS-Legacy we find that the data prefer the 4-parameter TATT model over NLA fairly strongly ($R=12.1$; see Table \ref{tab:models}). This is accompanied by a downwards shift in $S_8$, which we can see in Figure \ref{fig:s8_1d_allmodels} (``TATT-4'' here). Interestingly we can see that both the mean and MAP (solid and dashed lines) shift, suggesting something more than a projection effect when the parameter space is widened. 
As with the TA model above, it is only once the additional IA term has flexibility in redshift that $S_8$ shifts. Switching to the ``NLA+$A_2$'' model, which fixes $\eta_2=0$, has a much smaller effect (and is not favoured in terms of Bayesian evidence). 
Unsurprisingly given the posteriors in Figure \ref{fig:tatt4_all}, the Bayes ratio for DES and HSC is below 1 for all of these models, indicating a preference for the simpler baseline model. HSC shows a similar trend for negative $A_2$, but with a much milder redshift dependence. In this case there is no corresponding shift in $S_8$ in Figure \ref{fig:s8_1d_allmodels}.

\subsection{Redshift dependence}\label{sec:results:zdependence}

We next consider a class of models designed to test our assumptions about redshift dependence. Unlike in the previous sections, these variants are largely not nested, but rather reparametrisations replacing the fiducial power law. Of these, the per bin variants are perhaps the strongest test of redshift evolution, but suffer from limited constraining power, especially at high redshift.

\begin{figure*}
    \includegraphics[width=2\columnwidth]{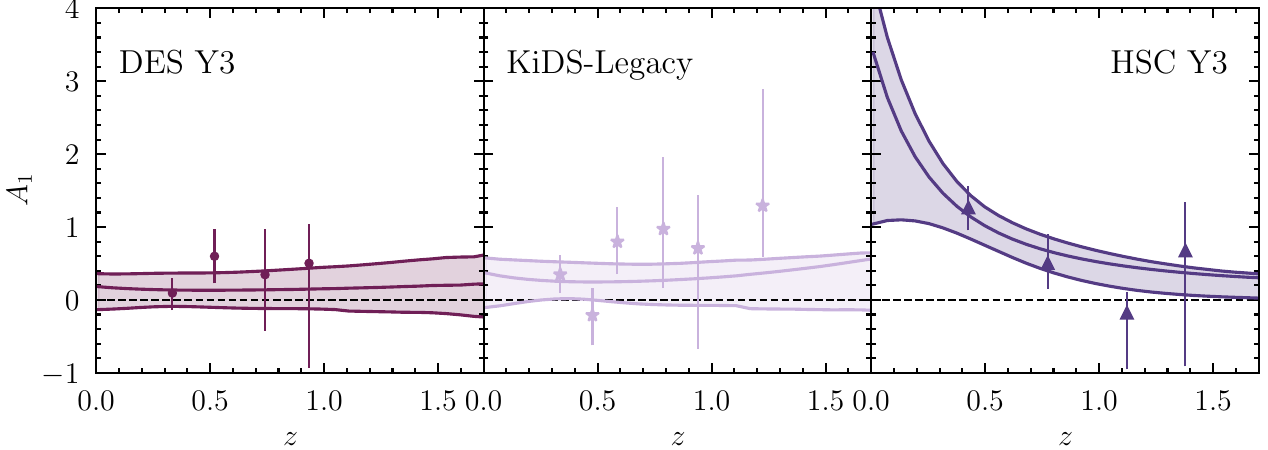}
    \includegraphics[width=2\columnwidth]{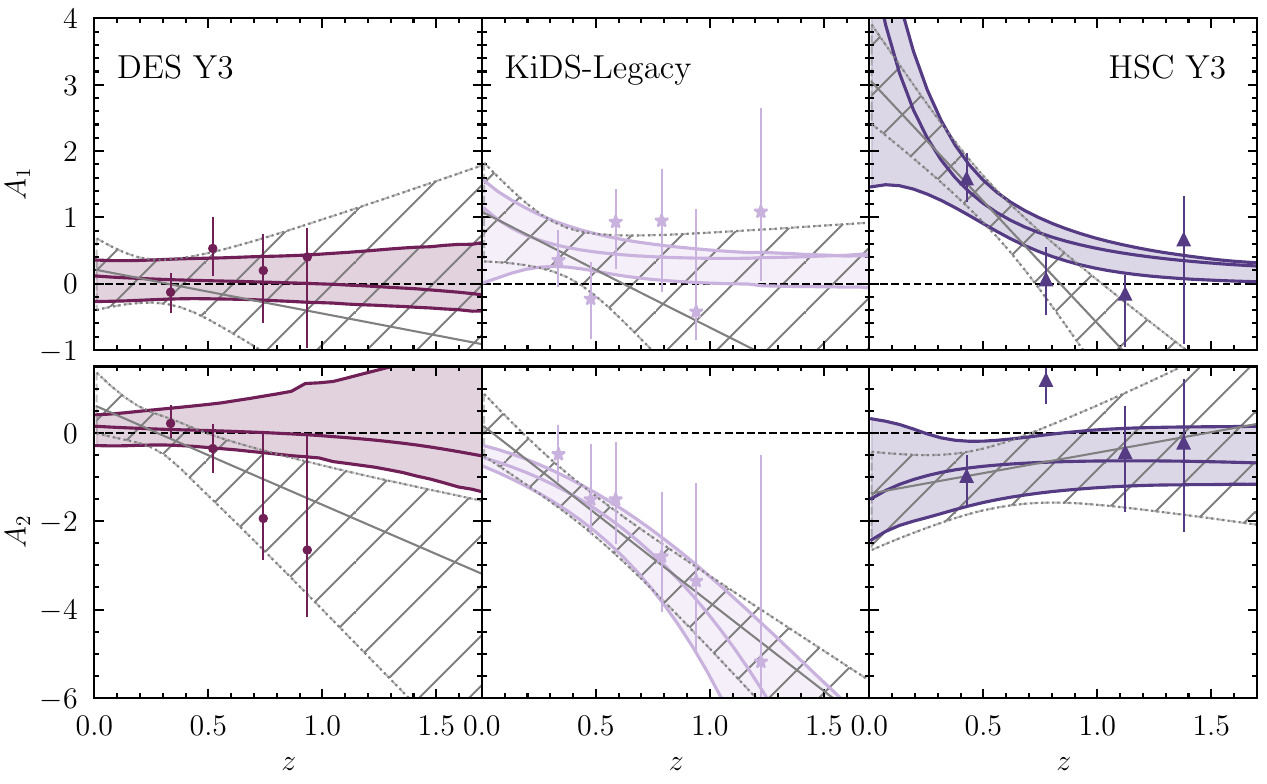}
        \caption{\textbf{Upper:} Alignment amplitude $A_1$ as a function of redshift under the NLA model. The shaded band shows the evolution (mean and $1\sigma$ uncertainty) implied by power law fits. The points and error bars come from a more flexible NLA variant which allows one free amplitude independently in each redshift bin (the x-axis positions are the mean of each $n(z)$). Note that the line is not a fit to the points, and the qualitative agreement points to the sufficiency of the power law model in capturing redshift trends in these data.
        \textbf{Lower:} The evolution of $A_1$ and $A_2$ inferred using the 4-parameter TATT model. The grey cross-hatched band in each panel is the equivalent, but assuming linear evolution with $z$ instead of a power law (as in Equation \ref{eq:ia_linear}). The points are from a per bin version of TATT, analogous to NLA in the upper panel, but also including a free $A_2$ in each bin.
        The pivot redshift assumed in both the linear and power law models is $z_0=0.3$ for DES and KiDS and $z_0=0.5$ for HSC.
    \vspace{0.2cm}}
    \label{fig:A1ofz}
\end{figure*}

Looking first at the upper part of Figure \ref{fig:A1ofz}, we can see that within NLA there is no clear evidence for non-zero evolution in 2 of our 3 surveys. The exception is HSC (the right-most panel), where we see a negative slope, with the $A_1$ declining from around 1 at $z\sim0.5$ to zero at $z\sim 1$ and above. In this case, NLA with a power law (``NLA" in Table \ref{tab:models}) is preferred over the variant with $\eta_1=0$ (labelled ``NLA-1"), with $\mathcal{Z}_{\rm NLA}/\mathcal{Z}_{\mathrm{NLA-1}}=2.7$ (although interestingly the inferred cosmology when assuming the two models is stable; see Figure \ref{fig:s8_1d_allmodels}). 
Comparing with the per bin parametrisation (points + error bars; ``NLA per bin" in Table \ref{tab:models}) we find a consistent picture, with no strong deviations from the power law curve in any data set. We can also see that the HSC trend is largely driven by the first two bins at $z\sim0.4$ and $z\sim0.8$. In all three data sets, the Bayesian evidence favours the power law over the more agnostic per bin parametrisation, suggesting none of them require the extra flexibility (see Table \ref{tab:models}). 

We next turn to the lower section of Figure \ref{fig:A1ofz}, which shows variants of TATT. Here in addition to power law and per bin versions, we consider a variant with linear $z$ dependence (grey hatched bands). This is between the two in terms of flexibility, allowing more flexibility than a power law but still imposing a monotonic functional form.
The picture for $A_1$ within TATT is essentially unchanged relative to NLA. The linear model tends to follow the other fits at low $z$. Things diverge at high $z$, but this is likely just because we are extrapolating a rigid model beyond the region where we can constrain it. In the lower panels we find a more mixed picture. If we compute the Bayes ratio of models with and without $\eta_2$ (compare ``NLA$+A_2$" and ``TATT-4" in Table \ref{tab:models} and Figure \ref{fig:s8_1d_allmodels}) we find $R = \mathcal{Z}_{\eta_2}/\mathcal{Z}_{\mathrm{no}\eta_2} = 0.8$, $R=12.2$ and $R=1.2$ respectively for DES, KiDS and HSC. The strong preference from KiDS-Legacy is perhaps unsurprising given the clear trend in the lower-most/centre panel of Figure \ref{fig:A1ofz}. Interestingly, all three redshift models (power law, linear and per bin) seem to agree fairly well here. There is also a tentative trend in the HSC Y3 case, which allows slightly larger $A_2$ around the pivot redshift of $z=0.5$, falling away at high $z$. We again see good agreement in the inferred $A_2(z)$ from the different models, with no obvious deviations. Coming last to DES Y3, although we see the power law is flat, the per bin and linear versions of TATT seem to prefer some evolution in $A_2$, rising gradually with redshift. We can also see in Figure \ref{fig:s8_1d_allmodels} that these same models produce shifts in $S_8$ of up to $0.7\sigma$. There are a few things to keep in mind here, however. First, the extrapolation of the grey band tends to over-state the confidence of the fit; really we are dominated by the first 2 bins for DES. This is reflected in the size of the per bin error bars at high $z$. Although the means appear to line up with the linear extrapolation, the distributions are wide and consistent with zero. The other thing to remember is that poorly constrained parameters can often suffer from projection effects. If we plot the full posteriors for these models we see characteristic long tails in the joint $S_8-\beta_2$ and $S_8-A_2^4$ posteriors, likely leading to a shift in the mean. The MAP+PJ-HPD regions in Figure \ref{fig:s8_1d_allmodels} (dashed lines) shift less than the means, which is again suggestive of projection effects. 

With this said, it is interesting that the TATT redshift variants do seem to improve the ability of the model to describe the data. This is not the case for NLA -- compare NLA and ``NLA per bin" in Table \ref{tab:models}, where the power law model is always favoured with little to no improvement in $\chi^2$. Instead now compare ``TATT per bin" with ``TATT-4". Here we do see an appreciable improvement in $\chi^2$ for DES and HSC (though not enough to justify the amount of flexibility according to the Bayes ratio). Now consider ``TATT-4 lin$-z$" (the linear model) vs ``TATT-4". Interestingly, for all 3 data sets the former is preferred, albeit only weakly: $R=\mathcal{Z}_{\rm lin}/\mathcal{Z}_{\rm powerlaw} = 1.1, 1.9$ and $3.1$ respectively for DES Y3, KiDS-Legacy and HSC Y3. We also see a small improvement in fit, $\Delta \chi^2=1-2$. It is unclear at this point whether this improvement comes from the faster increase/decline at high/low redshift, the ability to swap sign (as we can see $A_2$ does for DES and KiDS), or some combination.

\vspace{0.5cm}
\section{Interpreting model preferences}\label{sec:interpretation}

To summarise the observations in the previous section, we find the following (for reference see Table \ref{tab:models}). 
In DES Y3 the best fit of the data is very close to zero alignments. More complex models do not improve the quality of the fit substantially, and simpler models are, in general, preferred. 
HSC Y3, in contrast, shows non-zero IAs (both $A_1$ and $A_2$ when given the flexibility). Here adding flexibility, either via $A_{1 \delta}$ or $A_2$, does improve the fit slightly. The strongest preference appears to be one for $A_1$ with some redshift evolution. 
KiDS-Legacy shows the strongest trends of the three datasets, preferring an evolving $A_2$, which is negative at the pivot redshift and gets larger at high $z$. 
All three surveys additionally reject $b_{\rm TA}=1$ in favour of models with small or negative $b_{\rm TA}$, which is also consistent with the findings of \citet{y6-cosmicshear}.

The fact that HSC finds some significant evolution in $A_1$ whereas the other two do not could be down to several factors. Differences in the magnitude limit and details of the luminosity function can lead to significant differences in red fraction as a function of redshift, which in turn can translate into differences in the evolution of $A_1$ (see, for example, \citealt{krause16} Fig. 2). Even if we assume these are the same between surveys, the fraction of red galaxies can have a non-trivial shape as a function of $z$, which declines at high and low $z$. Taken together, the points in the upper panel of Figure \ref{fig:A1ofz} do not rule out a single non-monotonic function, reducing to zero at low redshift and peaking at $z\sim 0.5$ or higher. The three surveys qualitatively agree with each other at any given redshift.
As we can see, the lowest bin of HSC Y3 has a mean redshift more comparable with bin 2 for DES Y3 or KiDS-Legacy, meaning it has no data point in Figure \ref{fig:A1ofz} at lower redshift. This is a possible explanation for the fact that a single power law seems to be a good fit for HSC. Note also that this behaviour is qualitatively the same as predicted by the ``NLA$-M$'' of \citet{wright25} (see the red points their Fig. 12; note the amplitudes in that model are prior dominated). As we can see in their figure, however, the turnover there is at much higher redshift at $z\sim 1$.

The overall trend for $b_{\rm TA}<0$ also has a few possible explanations. The fact that very similar preferences are mirrored in all three cases suggests something other than observational systematics, which are unlikely to be correlated between surveys taken with different instruments and that use differing methodologies. As pointed out in \citet{blazek19}, the $C_{1\delta}$ term can absorb any IA signal contribution with a similar scale dependence (note also that due to scale cuts we are probing only a limited range of physical scales, further opening possibilities for degeneracies between IA terms). Indeed, the version of TATT implemented in \blockfont{CosmoSIS} is complete only up to a certain order (and notably neglects a velocity shear term $C_t$; \citealt{blazek19,schmitz18,bakx23}). If terms beyond this implementation are relevant, it is quite possible that they could be absorbed by $b_{\rm TA}$.
As such, the negative value does not necessarily rule out a physical (rather than systematics-based) explanation. 
Another possibility is that it is an artifact of the approximation whereby the nonlinear matter power spectrum is used to compute first order IA terms, both in NLA and TATT, rather than the linear power spectrum as first proposed by \citet{hirata04}. The reasoning behind this is empirical rather than theoretical \citep{hirata07,bridle07}, and it is an approximation that is likely to break down at some point. This may lead to residual errors that can be absorbed by the model's free parameters.

The relatively strong and evolving $A_2$ in (only) KiDS is somewhat harder to explain. It is possible that differences in the selection function or the shape measurement method itself could result in inherent differences in IA signal \citep{singh16,georgiou19,georgiou25}. Both are expected to be relatively subtle effects, however, given that (a) the underlying shape algorithms are similar (at least between DES and KiDS\footnote{The DES Y3 \blockfont{MetaCalibration} and KiDS-Legacy \textit{lens}fit catalogues both ultimately use model-fitting codes to fit galaxy profiles, though the calibration methods are different. Note that there is also a KiDS implementation of \blockfont{MetaCalibration} \citep{yoon25}, which is a metacalibrated moment based code.}), and (b) isophotal twisting of the sort described in \citet{singh16} is unlikely to be a major factor for the mostly unresolved faint objects that dominate in lensing, particularly at high redshift (as, indeed, \citealt{singh16} note in their conclusions).

On the question of redshift calibration errors as a potential explanation, we note that the posteriors on all of the redshift nuisance parameters $\Delta z^1 - \Delta z^6$ are almost identical under NLA and TATT models. We also run both models using an inflated prior, obtained by scaling the $\Delta z$ covariance matrix by a factor of $(3^2)$\footnote{Note that we rescale the entire covariance matrix here, but preserve the position of the mean of the correlated prior in the 6D $\Delta z$ space, and so maintain the original non-zero central values.}. This weakens the $S_8$ constraint slightly (by about $10\%$) but does not shift the mean of either model. It also does not appreciably change the IA trends: TATT is still preferred, with the same large redshift-evolving $A_2$, $\mathcal{Z}_{\rm{TATT}}/\mathcal{Z}_{\rm{NLA}} = 8.4$. The final posteriors on $\Delta z$ parameters are still near identical between NLA and TATT models. As we will come to in Section \ref{sec:diff_scale_cuts} the statistical preference for large $A_2$ also does not seem to be driven by any one particular redshift bin.
Although not definitive proof, these tests lean away from the idea that what we are seeing is calibration error leaking into the IA part of the model.  

In Appendix \ref{app:scale_cuts} we explore how the fiducial scale cuts for each survey translate into physical separation. Differences here could help explain the preference for TATT if the KiDS fits are driven by higher $k$ modes, where non-NLA IA contributions (plus unmodelled baryon feedback and other sources of uncertainty) are expected to become larger. This exercise, however, does not suggest that the KiDS-Legacy setup probes significantly smaller scales than either of the other two surveys. 

It is notable that at the level of the KiDS data vector, the preferred TATT model tends to \emph{boost} power on small scales in the upper redshift bins (relative to the NLA best fit). This can be seen by comparing the two lines in Figure \ref{fig:xipm_kids}. The steep redshift dependence seen in Figure \ref{fig:A1ofz} damps the IA signal at low $z$, meaning the lower bin-pairs are relatively unaffected. This is interesting as it is the opposite of what we might expect from strong baryon feedback, which would suppress small-scale power. It is also different from the naive expectation for redshift systematics, which one might expect to cause changes in amplitude in certain redshift bins rather than imprinting a strongly scale dependent signal across multiple bins. 

One additional piece of evidence comes from the tests in Appendix \ref{app:theta_binning}. These suggest that the preference for TATT is dependent on the B-mode contribution in the model. If we neglect to include $C_{\mathrm{II}, BB}$ properly, then TATT cannot fit the KiDS data any better than NLA. This is an interesting hint that will be discussed further in Section \ref{sec:diff_scale_cuts}.

Interestingly KiDS-1000 shows a similar pattern, favouring models with free $A_2$, and shifting down in $S_8$ when it is allowed to vary (see our Appendix \ref{app:kids1000}, and also \citealt{porredon25}, who see the same behaviour in a KiDS-1000 $3\times2$pt analysis). The significance of this is difficult to interpret, however, given that KiDS-Legacy and KiDS-1000 are correlated in terms of overlapping data and also methodology.
We also see a very similar trend in the analysis of DECADE by \citet{anbajagane25} (see their Fig. B1), where there is a strong redshift dependent $A_2$ and a similar size shift in $S_8$ between NLA and TATT analyses to what we see here. \citet{anbajagane25,anbajagane25b} perform various tests including catalogue splits based on 46 different quantities and looking for spatial dependence, and find no indication that their IA results are driven by imaging systematics.
Another similar case in the literature is DES Y6, who report a Bayes factor of $R=2.7$ in favour of an equivalent model to our TATT-4 over NLA (see Table IV \citealt{y6-cosmicshear}). This is curious since DES Y6 uses a much of the same methodology as DES Y3, which is consistent with zero for all IA parameters. 

\vspace{0.5cm}
\section{Testing mitigation methods}\label{sec:diff_scale_cuts}

\begin{figure}
    \centering
    \includegraphics[width=\columnwidth]{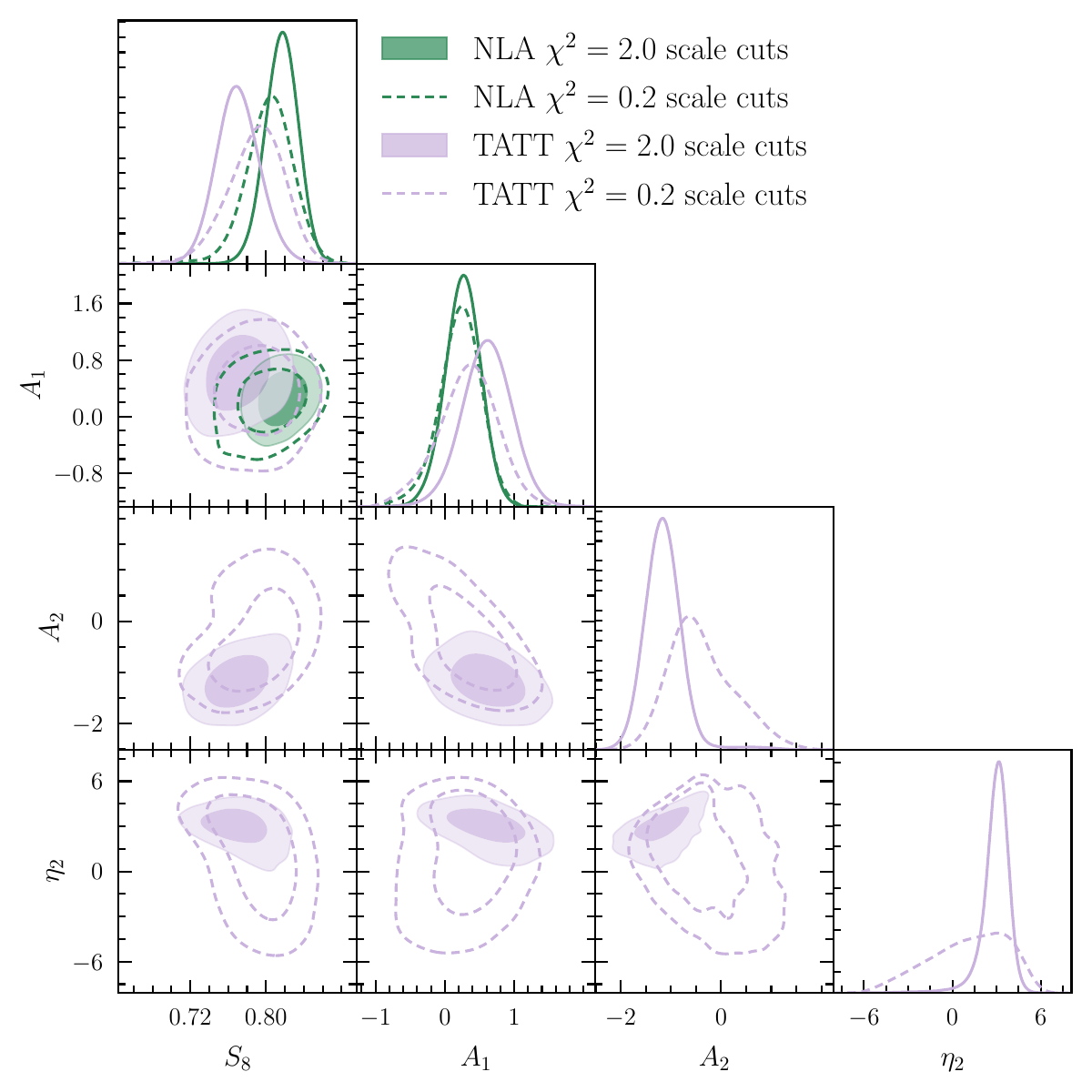}
    \caption{The impact of scale cuts on IA and cosmological posteriors for KiDS-Legacy. The two shaded contours use our fiducial scale cuts, defined by a $\chi^2=2.0$ threshold. The dashed contours show the same two models but analysed using scale cuts that remove significantly more data points on small scales (see Appendix \ref{app:scale_cuts} for details on both). In this alternative case, the two models agree relatively well in $S_8$ and the preference for $A_2\neq0$, $\eta_2\neq0$ disappears.\vspace{0.2cm}}
    \label{fig:tatt_nla_scalecuts}
\end{figure}

Since in Figure \ref{fig:s8_1d_allmodels} we can see some dependence in preferred cosmology on the model complexity, we next perform additional tests in order to better understand this. 

\subsection{Extra scale cuts and dropping redshift bins}

First, we take the KiDS-Legacy case and rerun our analyses using alternative $\chi^2=0.2$ scale cuts (see Appendix \ref{app:scale_cuts}). These cuts are shown there to be robust to $<0.15\sigma$ against extreme baryon feedback scenarios, but importantly remove small angular scales on which other systematics can appear. This reduces the number of data points used in the likelihood to 204 (from 274). The idea here is that any real higher order IA signal is expected to have some scale dependence (i.e. the linear tidal alignment term is expected  dominate on large scales; see \citealt{blazek19} Fig. 1). In principle, then, stricter scale cuts could reduce the need for complexity in the IA model. 
We also test a second approach, which consists of dropping the first KiDS-Legacy redshift bin entirely. The presence of a low $z$ bin is a noticeable difference between KiDS-Legacy and HSC Y3 in Figure \ref{fig:nofz}. It is possible this is an explanatory factor in the difference in sensitivity to the choice of model. After removing all bin-pairs involving the lowest bin, we have 190 data points.

In the first case, we find the stricter scale cuts do change the qualitative picture. Using the $\chi^2=0.2$ cuts, the TATT-4 and NLA $S_8$ posteriors shift into agreement at $\sim 0.5\sigma$ ($0.789^{+0.032}_{-0.025}$ and $0.804^{+0.026}_{-0.022}$ respectively). The strong preference for non-zero $A_2$ and $\eta_2$ (e.g. in Figure \ref{fig:tatt4_all}) also vanishes, with both parameters now being consistent with 0, as can be seen in Figure \ref{fig:tatt_nla_scalecuts}.
This is reflected in the Bayesian evidence: $\mathcal{Z}_{\rm TATT}/\mathcal{Z}_{\rm NLA}=0.5$, which is more or less in line with DES Y3 and HSC Y3 (see Table \ref{tab:models}). The best fit is also similar for the two models: $\chi^2/\mathrm{dof}=223/201$ ($p=0.14$) for NLA and $\chi^2/\mathrm{dof}=220/200$ ($p=0.16$) for TATT (compared with $\Delta\chi^2\sim 12$ between the two in Table \ref{tab:models}).
This suggests some level of scale dependence in the signal $A_2(z)$ is fitting -- once we restrict ourselves to very large scales, NLA performs as well as TATT.
If we compare the NLA and TATT fits in data space (Figure \ref{fig:xipm_kids} and Appendix \ref{app:scale_cuts}), we can see this, with TATT being able to fit a small scale excess of power high $z$ bins of $\xi_{+}$.

Dropping bin 1, on the other hand, has much less impact. The mean $S_8$ for both NLA and TATT are stable at their respective high and low values. In this case we find an evidence ratio of $\mathcal{Z}_{\rm TATT}/\mathcal{Z}_{\rm NLA} = 14.5$ in favour of the TATT model (similar to the preference for TATT over NLA seen in Table \ref{tab:models}). We show posteriors in this case in Appendix \ref{app:nobin1}.
We repeat this exercise, dropping each of the other bins in turn and find that in all cases TATT is preferred, with the posteriors peaking at non-zero values in much the same way as the shaded purple contours in Figure \ref{fig:tatt_nla_scalecuts}. This suggests that the features of the data driving the preference are not confined to a particular redshift bin, but instead enter consistently across the bins. Likewise, dropping the auto-bin correlations, where II dominates, does not qualitatively change the picture, also suggesting a coherent signal across bins (though it does weaken the strength of the preference slightly since it degrades our ability to constrain IA parameters).

\subsection{Alternative two-point statistics}\label{sec:diff_scale_cuts:cosebis}

\begin{figure}
    \centering
    \includegraphics[width=\columnwidth]{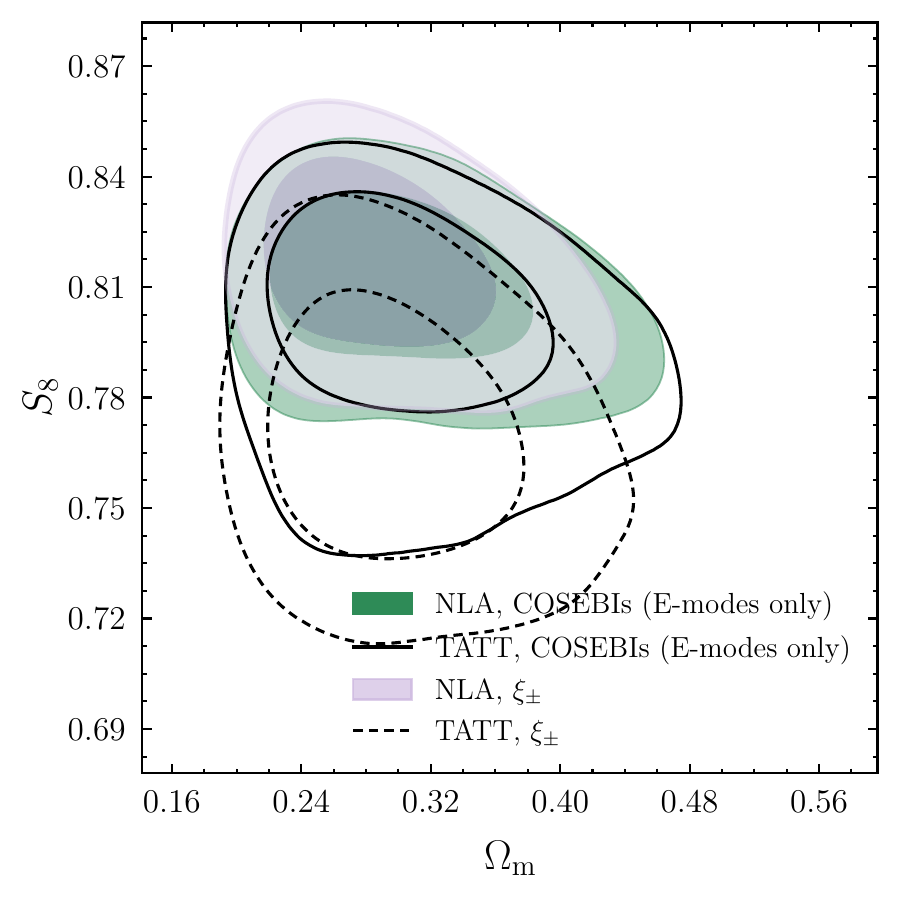}
    \caption{KiDS-Legacy TATT and NLA analyses, using different two-point statistics. The shaded purple and dashed black contours show our fiducial $\xi_\pm$ setup with the scale cuts shown in Figure \ref{fig:xipm_kids}. The $\xi_\pm$ statistics are sensitive to both E-modes and any B-mode signal that may be present in the data. For TATT, the IA induced B-mode term is correctly propagated through to the predicted $\xi_\pm$.
    The green shaded and solid black show an alternative COSEBIs analysis, which by construction should be insensitive to B-modes. For this we use the cuts of \citet{wright25} ($\theta_{\rm min}=2$ arcmin in the COSEBIs integrals and $n<7$). The TATT-NLA difference is notably bigger for $\xi_\pm$ than for COSEBIs. }
    \label{fig:s8omm_cosebis}\vspace{0.1cm}
\end{figure}

Another useful test is to rerun our KiDS-Legacy analysis using the public COSEBIs data vector instead of $\xi_\pm$. COSEBIs are an alternative form of two-point statistic, which are derived from finely binned $\xi_\pm$ measurements but apply filter functions designed to separate E- and B-modes (see \citealt{asgari12} for details). We should stress that this is an imperfect test: although we can unify priors, sampling and some modelling choices, we cannot ensure we are including the same (angular or physical) scales when using the two statistics. For COSEBIs we use the KiDS modules with the fiducial settings from \citet{wright25}, which apply a flat limit $\theta_{\rm min}=2$ arcmin, and then discard modes $n>6$. This is quite different from the fiducial cuts in our $\xi_\pm$ analyses, which vary by bin pair, as dictated by the impact of baryon feedback (see Section \ref{sec:theory} and Appendix \ref{app:scale_cuts}). Even before the different scale weighting inherent to the statistics, then, it is not possible to make sure we are comparing exactly like-for-like.
With these caveats aside, the results can be seen in Figure \ref{fig:s8omm_cosebis}. We can see that in the COSEBIs analysis the differences between TATT and NLA are much smaller. More precisely, we see behaviour closer to that of DES Y3 and HSC Y3, with TATT primarily acting to asymmetrically widen the error bars to low $S_8$ without shifting the upper $1\sigma$ contour. The Bayesian evidence here favours NLA, $R=0.28$. In both cases the model-data fit is good, with $\chi^2/\mathrm{dof}=125/121.4$ ($p=0.41$) for NLA and $\chi^2/\mathrm{dof}=124/120.8$ ($p=0.43$) for TATT. In short, the trend we saw before seems to vanish in COSEBI space.
As in \citealt{wright25}, we are only fitting $E_n$ here. We can, however, make model predictions for $B_n$ under different TATT scenarios. We take the best-fit TATT parameters from our $\xi_\pm$ analysis and propagate them through to a B-mode COSEBI prediction $B_n^{\rm TATT-bestfit}$. We can then compute a $\chi^2$ between this prediction and the real $B_n$ data. Compared with a null-$\chi^2$ (i.e. with the predicted $B_n=0$ for all $n$), the TATT prediction is closer to the measured $B_n$ ($\Delta \chi^2\sim20$; from $\chi_{\rm null}^2=151$ to $\chi_{\rm TATT-bestfit}^2=131$ with 126 data points). Note, however, that despite this, the data are statistically consistent with zero B-modes ($p=0.06$; see also Fig. 8 of \citealt{wright25}, which reports the same null $p-$value). 

Although not shown in Figure \ref{fig:s8omm_cosebis}, we also run an analysis that jointly fits $E_n$ and $B_n$ COSEBI measurements. In this case we recover something similar to our fiducial $\xi_\pm$ analysis: TATT is preferred over NLA, and $S_8$ shifts between them.  
This is interesting in combination with the findings in Appendix \ref{app:theta_binning}, as it suggests that the model may be responding to a real B-mode signal in the data.

\subsection{High $S_8$ or low $S_8$?}

This brings us to an obvious question -- which of these results should we trust for KiDS-Legacy? Although there are intermediate cases, we can broadly classify our results into two camps: high $S_8$ ($\sim0.81$) or low $S_8$ ($\sim0.77$). It is worth briefly walking through what it would imply for each of these to be the (more) correct. As a first step, we re-run our real-space analysis using the scale cuts from \citet{wright25} ([2,300] arcmin for $\xi_+$, [4, 300] arcmin for $\xi_-$). Doing this gives very similar results to our fiducial cuts, with an even stronger preference for TATT. This rules out an unlikely large noise fluctuation caused by the different input $\theta$ as the cause of the difference between TATT $\xi_\pm$ and TATT COSEBIs in Figure \ref{fig:s8omm_cosebis}.

Let's first hypothesise that the low $S_8$ case is correct. As discussed in Section \ref{sec:interpretation} and seen in Figure \ref{fig:xipm_kids}, there is a small $\theta$ feature in the $\xi_\pm$ data vector in the upper redshift bins. The B-mode terms in TATT fit this feature adequately, returning an unbiased $S_8$ and a reasonably good $\chi^2$. $\xi_\pm$ NLA is biased high as it does not have the flexibility to fit the small scale feature, and so $S_8$ tries to compensate. Crucially in this case the E-mode COSEBIs analysis must also be biased high. Assuming the E/B mode separation is exact, this implies the feature in the data is not a B-mode at all (it just happens to be fit well by the B-mode part of TATT), and so contaminates $E_n$ at the same level as $\xi_\pm$. With this contamination, neither NLA nor TATT without its B-mode terms are able to fit the data adequately. 

Our second hypothesis is that the higher $S_8$ is accurate. In this scenario, $\xi_\pm$ TATT tries to fit the feature in the data, but does so imperfectly, leading to biased $S_8$ and large IA parameters. NLA is unbiased (or roughly so), but only because the model lacks the flexibility to move, and so the fit accepts a worse $\chi^2$. The COSEBIs analyses either correctly separate off a real B-mode signal, or they are sufficiently different in their sensitivity to small physical scales that they are insensitive to whatever causes the bump at low $\theta$.

Definitively disentangling these two scenarios is difficult without knowing more about the physical origin of the small scale feature. There is some tentative evidence for the second hypothesis, however. First, as noted in Section \ref{sec:diff_scale_cuts:cosebis}, there does seem to be a real B-mode signal in $B_n$, which can be fit by TATT (albeit one small enough to allow $B_n$ to be statistically consistent with zero). This is not incompatible with there also being bias in $E_n$, but it would require an additional source of E-mode error, which by coincidence biases $S_8$ in exactly the same way as the B+E-mode error in $\xi_\pm$. Second, once we remove the smallest scales it is TATT that shifts to higher $S_8$ rather than NLA to lower $S_8$ (as in Figure \ref{fig:tatt_nla_scalecuts}). If TATT were fitting the small scales without residual error we would expect the opposite.

\vspace{0.5cm}
\section{Extrapolating to LSST Year 1}\label{sec:lsst}

 \begin{figure*}
     \centering
     \includegraphics[width=0.66\columnwidth]{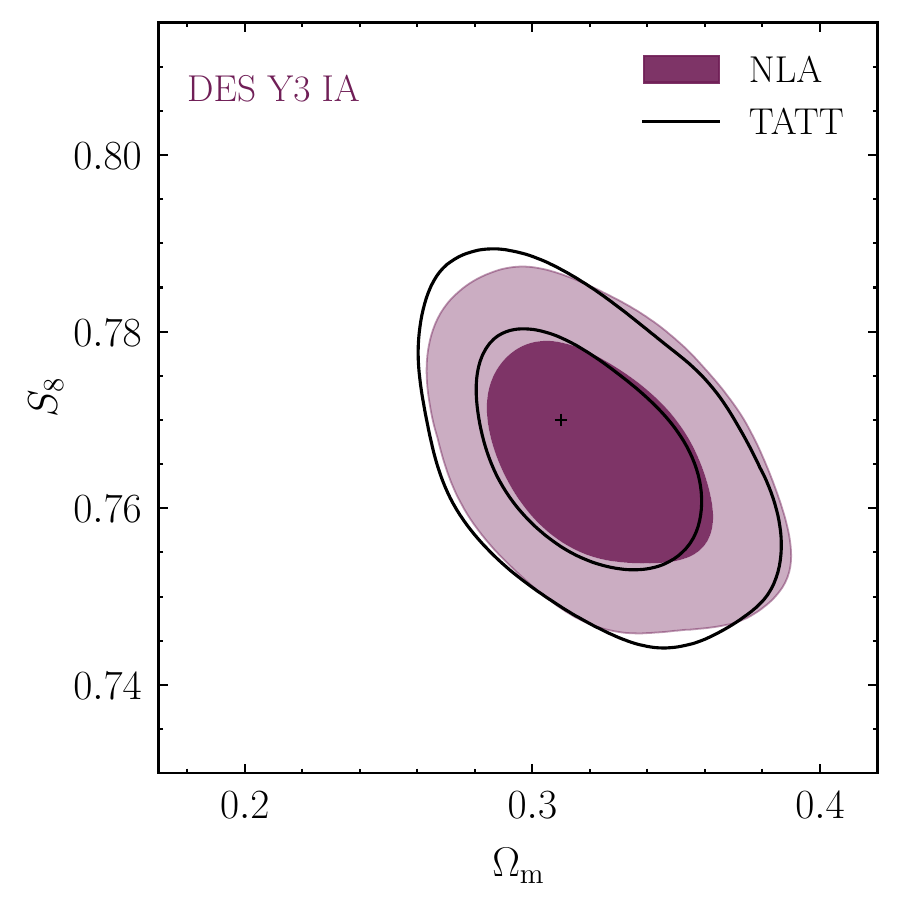}
     \includegraphics[width=0.66\columnwidth]{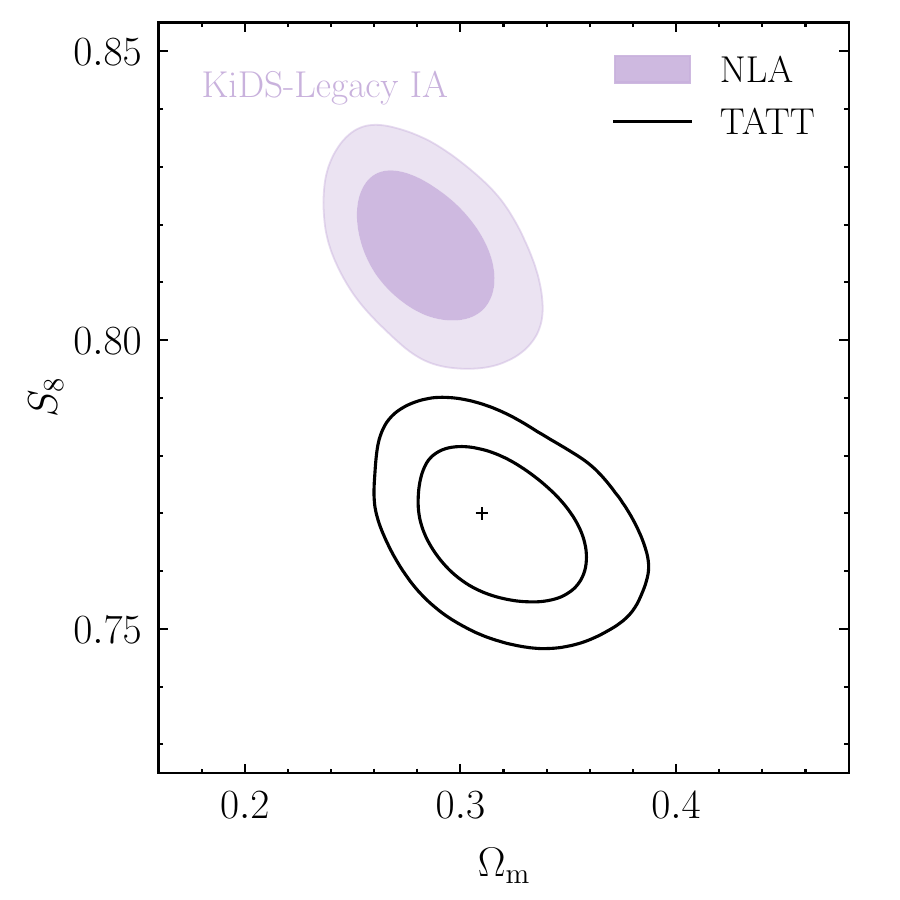}
     \includegraphics[width=0.66\columnwidth]{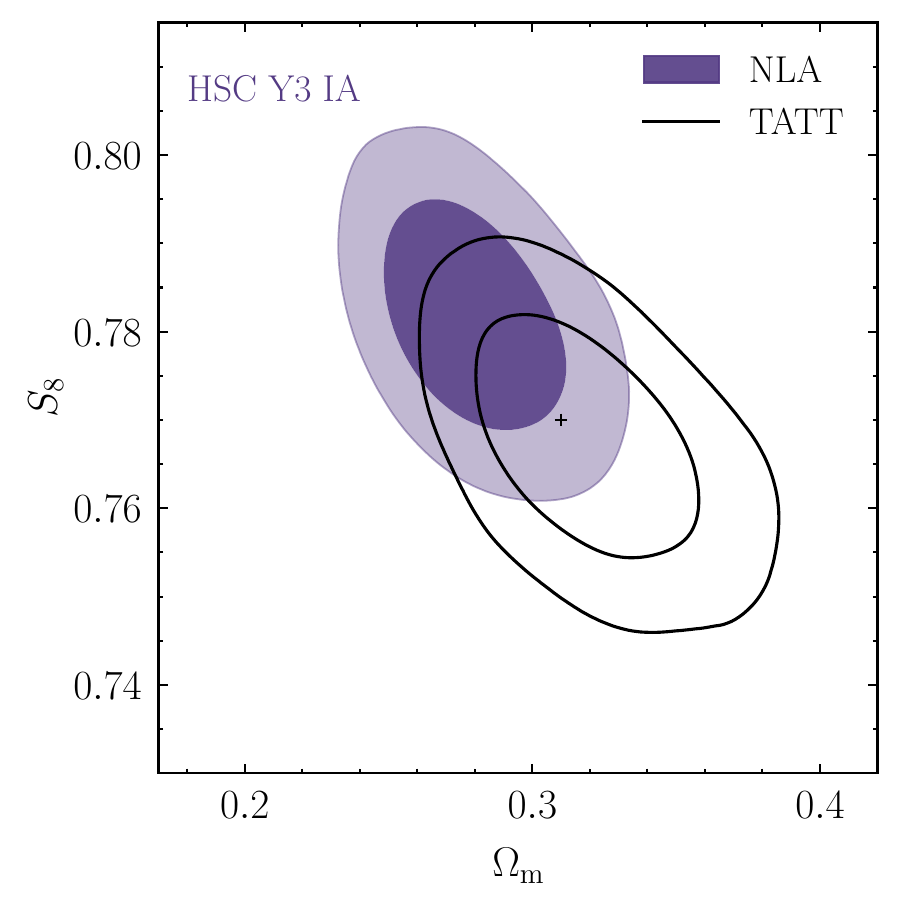}
     \caption{Posteriors from a simulated LSST Y1 like cosmic shear analysis, under different input IA scenarios, as labelled. The three cases use mock data generated using TATT parameter values based on DES Y3, KiDS-Legacy and HSC Y3. As in previous figures, we show both the $68\%$ and $95\%$ confidence intervals. The cross marks the input cosmology used to generate the mock data.}
     \label{fig:s8_lsst}
 \end{figure*}

We next consider how the different IA trends would impact a future LSST analysis, should they persist unchanged. To do this we generate simulated LSST Year 1 (Y1; \citealt{srd18}) like cosmic shear data vectors with 3 different input IA scenarios, representing the IA scenarios preferred respectively by DES Y3, KiDS-Legacy and HSC Y3. Specifically, we choose $(A_1 = 0.06; A_2 = 0.08; \eta_1 = 0.03; \eta_2 = 0.71; b_{\rm TA} = -0.21)$ for our DES Y3 scenario, $(A_1 = 0.61; A_2 = -1.14; \eta_1 = -1.54; \eta_2 = 2.92; b_{\rm TA} = -0.31)$ for KiDS-Legacy and $(A_1 = 1.21; A_2 = -0.76; \eta_1 = -3.13; \eta_2 = -0.84; b_{\rm TA} = -0.34)$ for HSC Y3. These reflect the parameter preferences seen in Section \ref{sec:results}. For other aspects of the mock data we use the setup of \citet{samuroff24} (see their Section 4.5 and Appendix C for details), which is based on the DESC Science Requirements Document (SRD; \citealt{srd18}). In brief, the synthetic LSST Y1 source sample is split into 5 equal number redshift bins. We use an analytic covariance matrix, computed using \blockfont{CosmoCov}\footnote{\url{https://github.com/CosmoLike/CosmoCov}} \citep{fang20}, which includes super-sample and connected non-Gaussian contributions (again, see \citealt{samuroff24} for assumed number densities and other details). The priors on redshift and shear calibration parameters are somewhat pessimistic, being based on DES Y3; given the predicted survey specifications for a dataset still years away from completion will almost certainly change, however, this is one approximation among many. Since our aim here is to gauge the qualitative impact of the different IA scenarios at the increased depth and precision of future data, not to make a precise prediction of LSST constraints, we consider this sufficient. 

We analyse each of these 3 data vectors twice, using the two models shown in Figure \ref{fig:s8omm_baseline}: 2-parameter NLA and 5-parameter TATT. The posteriors in the best-constrained $S_8-\Omega_{\rm m}$ space are shown in Figure \ref{fig:s8_lsst}. In the DES Y3 scenario (left hand panel Figure \ref{fig:s8_lsst}) we can see that both models are unbiased to well within $1\sigma$. This is unsurprising given the input values of non-NLA parameters are small. The difference in best $\chi^2$ is also minimal, suggesting that the higher order contributions are simply small enough to be ignored in this case. The KiDS-Legacy and HSC like scenarios (middle and right panels), in contrast, shows a clearer difference between the two models. In the former case the difference is quite extreme, with an offset in the 2D $S_8-\Omega_{\rm m}$ plane of about $5\sigma$. Although the two have similar constraining power, we can see the extra depth and redshift bins do not guarantee precise self-calibration of cosmology parameters. In the HSC case the offsets are not as large ($1.3\sigma$ in 2D, $1.5\sigma$ in terms of the 1D $S_8$ shift), but still larger than would be commonly tolerated in simulated validation tests. It is worth noting here that although we only consider \lcdm, future LSST data may allow meaningful constraints on \wcdm~or even $(w_0-w_a)$ cosmologies from cosmic shear alone. It is plausible that the extra parameters could introduce new degeneracies that worsen sensitivity to IA modelling error (indeed we see hints of this already in e.g. Fig. 11 of \citealt{samuroff24}) and Fig. 8 of \citealt{navarro26}.

Taken as a whole, this exercise makes the case for the fiducial model in future LSST analyses being something at least as complex as 5-parameter TATT. The loss of constraining power is minimal, and the Stage III surveys do not unequivocally rule out IA scenarios that can cause significant biases in cosmological inference that assumes NLA. 
Given the limitations of this (and indeed, at this stage, any) Stage IV forecast, it will be necessary to test this once the details of the first year LSST data and modelling choices have converged. Our conclusion is, however, in line with what has been seen in previous studies (e.g. \citealt{navarro26} for \textit{Euclid}).

\vspace{0.5cm}
\section{Conclusions}\label{sec:conclusions}

We have developed a coherent analysis framework, in which we have considered three of the largest public lensing data sets to date. Using model comparison statistics and a selection of subspaces and reparametrisations of the TATT model we find:

\begin{itemize}
    \item When analysed in a consistent framework DES Y3, KiDS-Legacy and HSC Y3 are consistent with each other in terms of cosmological parameters. DES Y3 and HSC Y3 are relatively stable to changes in the choice of IA model. KiDS-Legacy shows more sensitivity, at up to $\sim 1.5\sigma$ in $S_8$ depending on the choice of model. Similar levels of model dependence have also been reported in recent analyses of other datasets \citep{y6-cosmicshear,anbajagane25,porredon25}.
    \item All three surveys show a preference for low or negative $b_{\rm TA}$, with the Bayes ratio preferring a model with $b_{\rm TA}=0$ over $b_{\rm TA}=1$ by a factor of between 2 and 9. When $A_{1\delta}$ is allowed to vary independently of $A_1$, the data prefer a combination of negative $A_{1\delta}$ combined with positive $A_1$ (which is equivalent to negative $b_{\rm TA}$). 
    \item The different datasets indicate different redshift trends, with DES Y3 and KiDS-Legacy consistent with zero redshift evolution in $A_1$. HSC Y3 on the other hand prefers a signal that declines gradually with $z$. When analysed with a flexible per bin parametrisation, all three datasets are qualitatively consistent with an evolving signal that peaks at $z\sim0.4-0.6$.
    \item The KiDS-Legacy data strongly prefer a non-zero quadratic alignment component with $A_2<0$ at the pivot $z_0=0.3$ combined with a steep positive gradient in the amplitude. This is in contrast to HSC Y3, which also favours negative $A_2$ (albeit at lower significance), but with a negative redshift gradient, and DES Y3, which prefers $A_2=0$.
    \item When propagated to simulated data approximating LSST Y1, we show that the IA preferences of Stage III surveys have the potential to cause major biases in cosmological parameters if an overly simple IA model is assumed. It is likely that additional information from galaxy-galaxy lensing can help to break degeneracies and diagnose such biases \citep{samuroff24}, but will not mitigate them entirely.
\end{itemize}

One obvious caveat here is that we had to choose a particular analysis setup, not least regarding scale cuts. Both the sensitivity in $S_8$ to IA modelling choices and the preference for more complex models in KiDS-Legacy are dependent on our choice of angular scales to use. That is, we find that stricter scale cuts can effectively remove both, bringing TATT and NLA models into agreement with each other to $\ll1\sigma$. Given this interplay, it may in future be useful to include some form of IA contamination when deriving scale cuts for future analysis. Procedurally this could mean decoupling effects and validating cuts on multiple simulated data vectors. Alternatively, one could create mock data that includes a combination of small scale effects (baryon feedback, but also unmodelled higher order IA and other scale dependent uncertainties), and then design cuts that mitigate all these effects together. On a more general note, it is interesting to see that a cautious approach to scale cuts can effectively mitigate both IAs and baryons. This, and the consequential trade-offs in terms of model complexity, will be an important factor to consider when planning future ``all-scales" analyses, facilitated by improvements in modelling of the dark matter power spectrum and baryon feedback (see e.g. \citealt{arico23} for discussion).

A related question is the choice of two-point statistic. We chose to use real-space correlation functions $\xi_\pm$, given the availability of public data and code. It is true, however, that different statistics access the matter power spectrum via different filters, meaning there are inherent differences in their sensitivity to different modes. They also have different degrees of separation between E- and B-mode signals. This in turn will affect their susceptibility to IA mismodelling. Indeed, we have seen that switching between real-space and COSEBI KiDS-Legacy analyses has a significant impact on the model preferences of the data (though it is difficult to say whether this extends to a general statement of greater robustness of COSEBIs compared to $\xi_\pm$, or if it is specific to the specifics of the KiDS data).

It has been argued (e.g. \citealt{ferri25}) that biases due to unmodelled higher order IA terms may be generally smaller in harmonic space analyses, given their more localised impact in $\ell$. Real-space measurements, on the other hand, mix information from a broad range of $k$ into every $\theta$, meaning it can be difficult to avoid including information from small physical scales (see, for example, \citealt{preston24} Fig. 2). Clearly this interacts with the choice of cuts, however. Since we know theoretically how these statistics respond to $k$ modes, we should be able to validate them using simulations and design a robust analysis. There have been a handful of comparisons in the literature, but most to date have shown consistency in terms of IA between different two-point statistics. For example \citealt*{y3-cosmicshear2} and \citealt{doux22} see very similar TATT parameter constraints in $\xi_\pm$ and $C(\ell)$ based analyses of DES Y3; likewise for \citealt{dalal23} and \citet{li23} for HSC Y3. It is worth noting, though, that none of these data sets favour anything more complicated than NLA. It will be interesting to see, for example, what the harmonic space analysis of DES Y6 (currently ongoing) finds. Given the current literature, perhaps the best approach is to run different statistics concurrently, and compare their results (e.g. similar to the approach taken by HSC and KiDS). If they are consistent in cosmology and IAs, this is reassuring. If not, the differences may be enlightening for future analyses. 

The preference for negative $b_{\rm TA}$ seen in this work will likely become more significant in future as datasets get more constraining. Indeed, we are already beginning to see signs of this in DES Y6 \citep{y6-cosmicshear}. There, unlike in our case, the choice of whether to vary $b_{\rm TA}$ or fix it to 1 has an impact on cosmological results, as well as on the quality of the fit. The differences in $A_1(z)$ trend may point to differences in galaxy sample between surveys, but they may also be the result of different regions of sensitivity (that is, the apparent disagreement is only strong in the extrapolated regimes). Our results are not incompatible with a single trend that is followed by the three surveys, assuming that trend has a non-power law shape that peaks and falls away both at high and low $z$. The fact that all three data sets considered here are stable to changes in redshift parametrisation (including an agnostic per bin parametrisation that does not assume a functional form with redshift) suggests this is not a limiting factor, at least at the precision of Stage III data. Either way, however, understanding this evolution and the limits of the standard power law parametrisation will be important for Stage IV surveys such as LSST.

With regard to the design of future analyses, as we have seen, it is useful to be able to change the flexibility of our IA models in a controlled way. As well as having the ability to fix/free amplitudes and redshift scalings, which will allow model comparison and empirical model selection, we would also include details like the pivot redshift, which may need to be adjusted for the deeper data of LSST. Given the trends seen in Section \ref{sec:results}, it will also be valuable to test alternative redshift dependences, in order to establish the robustness of future cosmology results. This may mean the variants explored in this paper (linear in $z$ and per bin forms) but could include other parametrisations (e.g. those discussed in \citealt{wright25}). Finally, if we wish to use scale cuts to mitigate IA uncertainty, it will be helpful to factor IAs in at the stage of determining scale cuts. For this it may be useful to implement more complex models than the current implementation of TATT (e.g. effective field theory or halo based models; \citealt{bakx23,fortuna21}). Even if these are not applied in the final cosmological analysis on data, they can be used as contamination for model validation and testing scale cuts.

Intrinsic alignments have historically been one of the largest sources of systematic uncertainty in cosmology analyses with the current and previous generations of weak lensing surveys. To date, a range of mitigation techniques have been tested in the literature \citep{joachimi_schneider10,samuroff18,dalal23,campos23,mccullough24,wright25,stolzner25,y6-cosmicshear}, but there is no consensus about the best approach. As the next generation of datasets become available, probing to higher redshift and new galaxy populations, this uncertainty will only deepen. There is some cause for optimism, however, in that many of the analysis tools needed have been developed. It is now up to the community to identify the best route forwards. 

\vspace{0.25cm}

\section*{Acknowledgements}

No generative AI was used at any stage of this analysis.

All figures showing 2D contours were made using \blockfont{GetDist} \citep{lewis19}.

This paper has undergone internal review in the LSST Dark Energy Science Collaboration. The reviewers were David Sanchez-Cid and Christos Georgiou. Many thanks also to Benjamin St\"olzner and the KiDS team for their help in testing and understanding the KiDS results in this paper.

SS acknowledges financial support from the Spanish Ministry of Science, Innovation and Universities through the PID2024-159420NB-C41 project and the “Excelencia Severo Ochoa” program (CEX2024-001441-S) from MICIU AEI 10.13039/501100011033. IFAE is partially funded by the CERCA program of the Generalitat de Catalunya. JB is supported in part by the National Science Foundation (AST-2206563, AST-2442796), the Department of Energy (DE-SC0024787), and NASA (Roman Research and Support Participation program, 80NSSC24K0088). CG is funded by the MICINN project PID2022-141079NB-C32. N\v{S} is supported in part by the US Department of Energy, Office of Science, DOE grant DE-SC0010007.

The DESC acknowledges ongoing support from the Institut National de Physique Nucl\'eaire et de Physique des Particules in France; the Science \& Technology Facilities Council in the United Kingdom; and the Department of Energy and the LSST Discovery Alliance in the United States.  DESC uses resources of the IN2P3 Computing Center (CC-IN2P3--Lyon/Villeurbanne - France) funded by the Centre National de la Recherche Scientifique; the National Energy Research Scientific Computing Center, a DOE Office of Science User Facility supported by the Office of Science of the U.S.\ Department of Energy under Contract No.\ DE-AC02-05CH11231; STFC DiRAC HPC Facilities, funded by UK BEIS National E-infrastructure capital grants; and the UK particle physics grid, supported by the GridPP Collaboration.  This work was performed in part under DOE Contract DE-AC02-76SF00515.

\section*{Author Contributions}

Overall project design, implementation and paper writing were carried out by S. Samuroff. 
J. Blazek, C. Georgiou and D. Sanchez-Cid assisted with scientific interpretation and discussions, and provided feedback on the manuscript. 
A. Bera and N. \v{S}ar\v{c}evi\'{c} provided feedback and infrastructural support.

\vspace{0.05cm}

\bibliographystyle{mnras}
\bibliography{refs}



\appendix

\section{Appendix A. derivation and validation of scale cuts }\label{app:scale_cuts}

\begin{figure*}
    \centering
    \includegraphics[width=1.7\columnwidth]{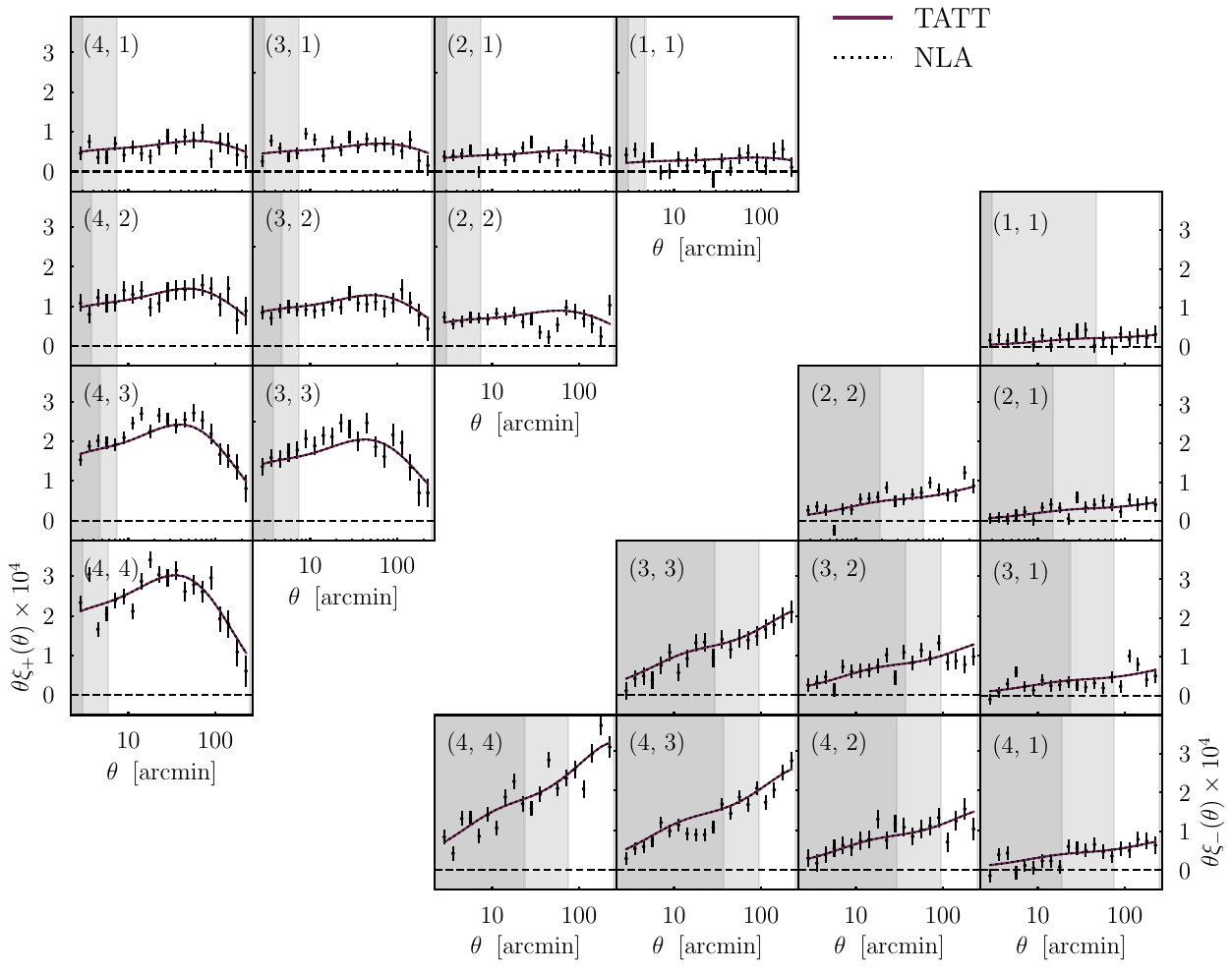}
    \caption{Measured shear correlation functions from DES Y3. Both $\xi_+$ (upper triangle) and $\xi_-$ (lower right) are measured in 20 logarithmically spaced bins in the range [2.5, 250] arcmin. Each panel represents a pair of redshift bins. The shaded grey regions show the scales excluded in the analysis of this data vector, using $\chi^2=2$ and $\chi^2=0.2$ cuts. The redshift distributions of galaxies in each bin are shown in the top panel of Figure \ref{fig:nofz}. The two lines overlain correspond to theory predictions evaluated at the MAP values from TATT (4 parameters) and NLA (2 parameters) model fits. The two are almost indistinguishable by eye, which is reflected in the stable $\chi^2$ shown in Table \ref{tab:models}.  \vspace{0.5cm}}
    \label{fig:xipm_des}
\end{figure*}

\begin{figure*}
    \centering
    \includegraphics[width=1.7\columnwidth]{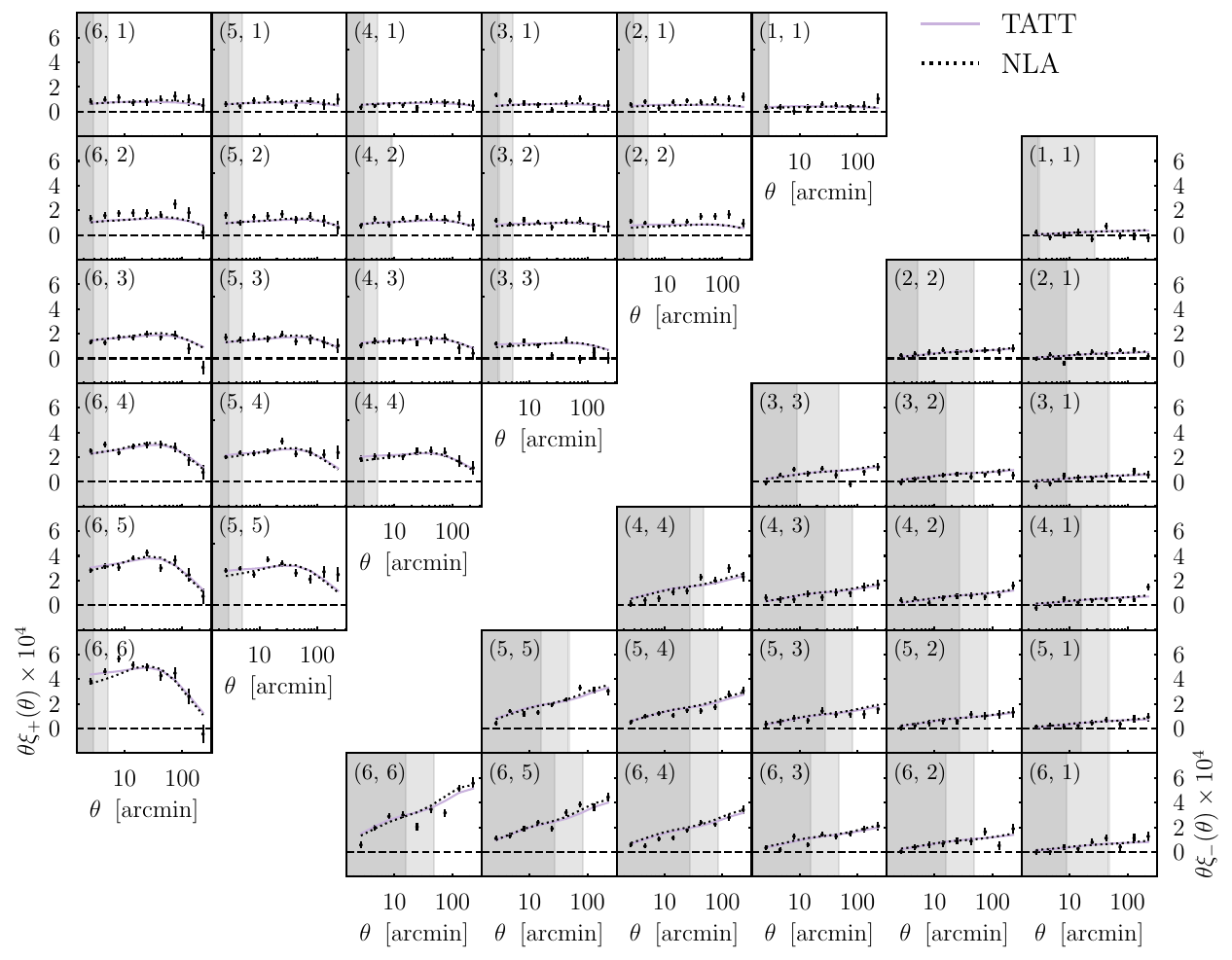}
    \caption{Measured shear correlation functions from KiDS-Legacy. Both $\xi_+$ (upper triangle) and $\xi_-$ (lower right) are measured in 9 logarithmically spaced bins in the range [2, 300] arcmin. Each panel represents a pair of redshift bins. The shaded grey regions show the scales excluded in the analysis of this data vector, using $\chi^2=2$ and $\chi^2=0.2$ cuts. The redshift distributions of galaxies in each bin are shown in the middle panel of Figure \ref{fig:nofz}. The two lines overlain correspond to theory predictions evaluated at the MAP values from TATT and NLA fits. The additional flexibility of TATT tends to boost power on small scales and high redshift, resulting in a $\Delta \chi^2 \sim 12$ compared with NLA (see Table \ref{tab:models}). 
    \vspace{0.5cm}}
    \label{fig:xipm_kids}
\end{figure*}

\begin{figure*}
    \centering
    \includegraphics[width=1.7\columnwidth]{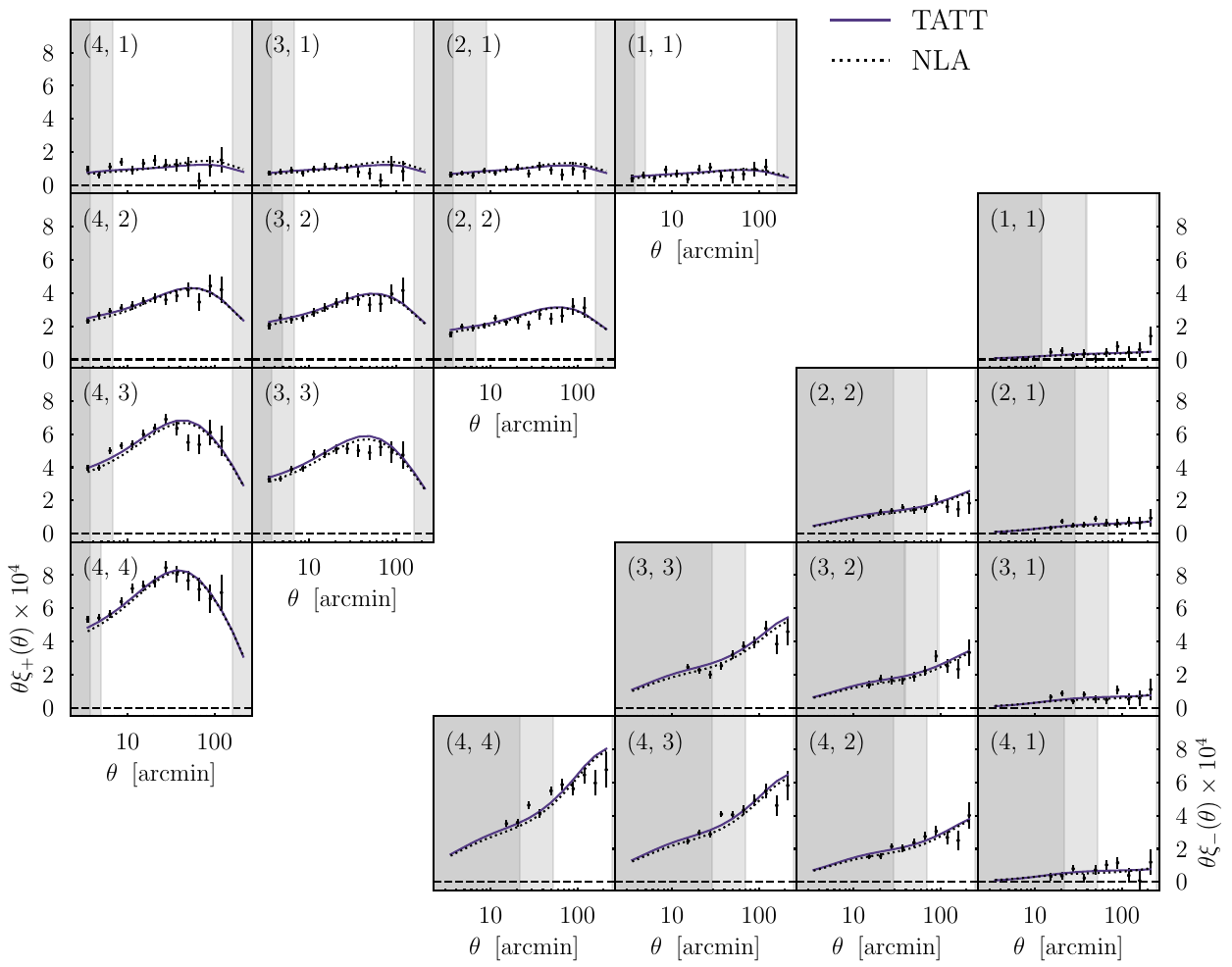}
    \caption{Measured shear correlation functions from HSC Y3. The public $\xi_+$ (upper triangle) and $\xi_-$ (lower right) measurements have different binning, as shown. $\xi_+$ is measured in 13 bins between 2.5 and 160 arcmin; $\xi_-$ on the other hand has 10 bins in the range [10, 250] arcmin. Each panel represents a pair of redshift bins. The shaded grey regions show the scales excluded in the analysis of this data vector, using $\chi^2=2$ and $\chi^2=0.2$ cuts. The redshift distributions of galaxies in each bin are shown in the lower panel of Figure \ref{fig:nofz}. The two lines overlain correspond to theory predictions evaluated at the MAP values from TATT (4 parameters) and NLA (2 parameters) model fits. The two are similar but not identical, with TATT boosting the power of $\xi_+$ at small scales. The $\Delta \chi^2$ between the two is $\sim 3$ (Table \ref{tab:models}). \vspace{0.5cm}}
    \label{fig:xipm}
\end{figure*}

As discussed in Section \ref{sec:theory}, we aim in this work to analyse our three datasets within as coherent a framework as possible. This means unifying the choices around modelling (e.g. the matter power spectrum), sampling and priors. It also, however, means deriving an equivalent set of cuts for each, robust to the same level of accuracy. To do this, we follow roughly the methodology of \citet{y6-cosmicshear} and \citet{y6-modelling}, which we will briefly describe below. The measured data vectors and their corresponding scale cuts are shown in Figures \ref{fig:xipm_des}-\ref{fig:xipm}.

The key thing to understand in our scale cuts methodology is that our model contains a fixed level of baryon suppression (\blockfont{HMCode2020} with $\mathrm{log}_{10}T_{\rm AGN}=7.7$). As such, instead of having one form of contamination to which we compare our baseline, we have two. For each of our datasets we generate three simulated data vectors: one baseline (with $\mathrm{log}_{10}T_{\rm AGN}=7.7$), one with less extreme feedback (dark matter only, consistent with very low levels of baryon feedback) and one with more extreme (\blockfont{bahamas-8}). For a given set of cuts, we can condense the amount of baryon contamination into a single number $\chi^2 = \mathrm{max}[\chi^2(D_{0}, D_{\rm max bary}), \chi^2(D_{0}, D_{\rm min bary})]$, where $D_{0}$ is our baseline data vector. 
The $\chi^2$ above is defined as:
\begin{equation}
    \chi^2(D^{ij}_0,D^{ij}) = \mathrm{exp}\left ( (D^{ij}-D^{ij}_0)^TC_{ij}^{-1}(D^{ij}-D^{ij}_0) \right ),
\end{equation}
\noindent
where $D^{ij}$ and $C_{ij}^{-1}$ are the subsections of the data vector and the inverse of the fiducial covariance matrix corresponding to bin pair $ij$.
We set a target $\chi^2$, and for each bin pair iteratively remove data points until we reach this target. In this way, we can control the stringency of our scale cuts.
Given all of the above, we can generate scale cuts for each survey with some choice of $\chi^2$. With those cuts in hand, we can run mock chains on our three baryon scenarios, and assess the offsets between the resulting posteriors. 

After carrying out this process for DES Y3, KiDS-Legacy and HSC Y3 separately we end up with the following. We have ``$\chi^2=2.0$" cuts, which keep baryon-induced biases below $0.5\sigma$ in both the 2D $S_8-\omegam$ plane and the 1D marginalised $S_8$ posterior. Note that this is an upper-limit on the bias, based on two extreme scenarios --  in practice we expect these cuts to be robust to $<0.5\sigma$. In the DES Y6 analysis \citep{y6-modelling} we also tested a range of intermediate scenarios, lying between \blockfont{bahamas-8} and DMO, but with slightly different scale and redshift dependencies to their power suppression. At the precision of DES Y6 we saw no evidence of bias from inaccuracies in the shape predicted by \blockfont{HMCode2020}.

We also have a set of more conservative cuts, for which we reduce the target $\chi^2$ by an order of magnitude from 2.0 to 0.2. In all cases this second set of cuts reduces residual biases to well below $0.2 \sigma$. See Table \ref{tab:scale_cuts} for a summary of the biases for the various scenarios and data sets.

\begin{figure}
    \centering
    \includegraphics[width=\columnwidth]{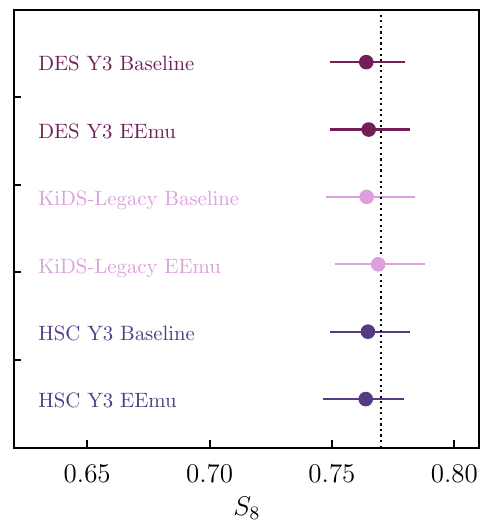}
    \caption{A simulated test of sensitivity to error in our estimator of the nonlinear matter power spectrum. Each colour is a survey (DES, KiDS, HSC). In each case we show the marginalised $S_8$ posterior from a baseline chain (where the simulated data can be reproduced exactly by the data) and one run on a data vector that includes a \emph{Euclid} Emulator \citep{knabenhans21} prediction for $P(k)$. All chains here were run with the baseline $\chi^2=2.0$ scale cuts. \vspace{0.1cm}}
    \label{fig:s8_ee}
\end{figure}

\begin{figure}
    \centering
    \includegraphics[width=\columnwidth]{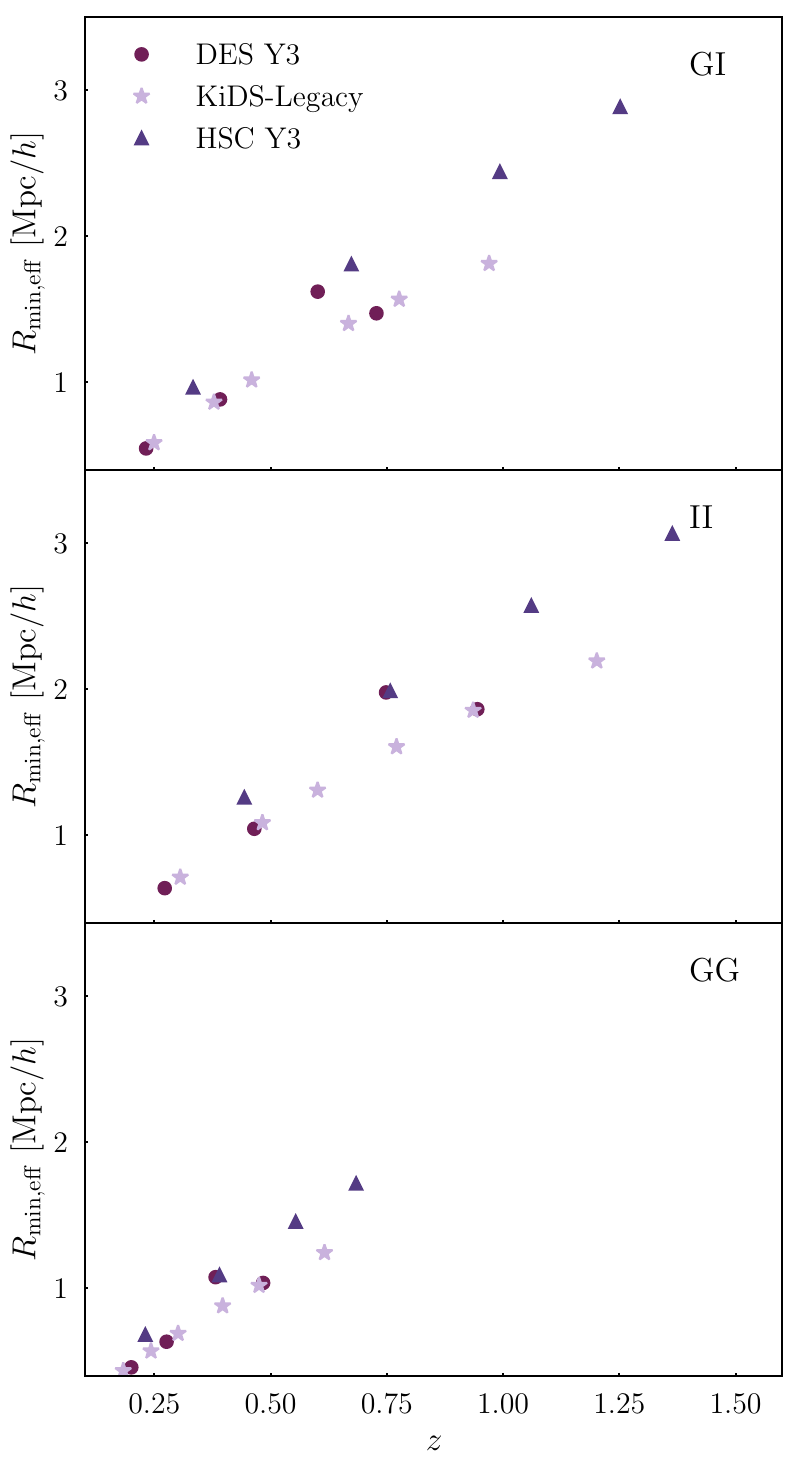}
    \caption{\vspace{0.1cm}Approximate minimum comoving scale probed by each survey with redshift. Here we show the scale cuts for only the auto-correlation bin pairs. The redshift here is an effective redshift, taken to be the mean of the relevant kernel for each bin (see Appendix \ref{app:scale_cuts} and Equation \ref{eq:r_min}). \vspace{0.2cm} }
    \label{fig:scale_cuts_comoving}
\end{figure}

\begin{table}
	\centering	 
	\vspace{-0.2cm}
	\begin{tabular}{lccccc}
		\hline
		Data & Cuts & $\Delta S_8$ & $\Delta S_8$ & $\Delta S_8\omegam$ & $\Delta S_8\omegam$   \\ 
  		 &  ($\chi^2$) & max & min &  max &  min    \vspace{0.1cm}\\ \hline 
            DES Y3 & 2.0 & $0.49 \sigma$ & $0.45 \sigma$ & $0.16 \sigma$ & $0.14\sigma$ \vspace{0.1cm}\\
            DES Y3 & 0.2 & $0.15\sigma$ & $0.10\sigma$ & $0.03\sigma$ & $0.01\sigma$ \vspace{0.1cm}\\
            KiDS-Legacy & 2.0 & $0.42\sigma$ & $0.26\sigma$ & $0.09\sigma$ & $0.08\sigma$ \vspace{0.1cm}\\
            KiDS-Legacy & 0.2 & $0.11\sigma$ & $0.09\sigma$ & $0.01\sigma$ & $0.01\sigma$ \vspace{0.1cm}\\
            HSC Y3 & 2.0 & $0.23 \sigma$ & $0.37 \sigma$ & $0.05\sigma$ & $0.10\sigma$ \vspace{0.1cm}\\
            HSC Y3 & 0.2 & $0.02\sigma$ & $0.14 \sigma$ & $0.02\sigma$ & $0.06\sigma$ \vspace{0.1cm}\\
            \hline
            KiDS-1000 & 2.0 & $0.48\sigma$ & $0.50\sigma$ & $0.19\sigma$ & $0.23\sigma$ \vspace{0.1cm}\\
            KiDS-1000 & 0.2 & $0.15\sigma$ & $0.17\sigma$ & $0.04\sigma$ & $0.03\sigma$ \vspace{0.1cm}\\
		\hline
	\end{tabular}
 \caption{A summary of the scale cuts used in this work. For each survey, we show two sets of cuts. The first are optimised cuts, which are close to saturating the $0.5\sigma$ bias bound in one or more of the extreme baryon scenarios. The other are more strict, and reduce sensitivity to baryons to $<\sim 0.2 \sigma$. In each case we show biases measured in 1D (marginalised $S_8$ only) and 2D ($S_8-\omegam$). The ``max" and ``min" labels indicate minimal and maximal baryon scenarios (i.e. plausible limits of above and below our fiducial \blockfont{HMCode} model). \vspace{-0.2cm}
 }\label{tab:scale_cuts}
\end{table}

Beyond the process described above, we also test all of our cuts against an alternative nonlinear matter power spectrum prediction. Specifically, we generate mock data using the \blockfont{EuclidEmulator2} at the cosmology shown in Table \ref{tab:cosmology_priors}, and analysing it with our fiducial \blockfont{HMCode2020}. As shown in Figure \ref{fig:s8_ee}, at least with cosmic shear, the fiducial cuts are minimally sensitive to errors in our choice of power spectrum modelling. We should note here that the $\chi^2=0.2$ cuts remove more scales than the fiducial $\chi^2=2$ ones, meaning that since the latter is robust to $P(k)$ error to a small fraction of $1\sigma$, the same should hold true for the former. 

Note that the above process is a small departure from the DES Y6 methodology presented in \citet{y6-modelling}, in that we choose to decouple tests of the impact of nonlinear $P(k)$ error from those of baryon feedback. Given the minimal impact seen in Figure \ref{fig:s8_ee} this was deemed acceptable for the precision of the three datasets considered here. In future analyses, however, it may be advisable to consider the combination of the two when deriving scale cuts, as did \citet{y6-modelling}.

For each combination of data and $\chi^2$ threshold, we calculate a rough conversion from minimum angular scale $\theta_{\rm min}$ to minimum physical (comoving) separation $R_{\rm min}$. At a fixed redshift one can simply compute the corresponding comoving separation as $R_{\rm min} = \theta_{\rm min} \chi(z_{\rm mean})$. Since the different (IA and lensing) signals have broad redshift kernels, in practice a given $\theta_{\rm min}$ corresponds to a range of scales with different weights. 
We thus calculate the following as an approximate minimum scale:
\begin{equation}\label{eq:r_min}
    R^{ij}_{\rm min, eff} = \theta^{ij}_{\rm min}\int \chi K(\chi) \mathrm{d}\chi,
\end{equation}

\noindent
with $K=n^i(\chi)n^j(\chi)$ for II, $K=g^i(\chi)n^j(\chi)$ for GI and $K=g^i(\chi)g^j(\chi)$ for GG. Here $g^i$ and $n^i$ are the lensing kernel and estimated redshift distribution for galaxies in redshift bin $i$.
Comoving distances $\chi$ are calculated using same fiducial cosmology described in Section \ref{sec:theory}. We show $R_{\rm min}$ as a function of $z$ for different bin pairs in Figure \ref{fig:scale_cuts_comoving}. Note that the x-axis in Figure \ref{fig:scale_cuts_comoving} is the mean of the relevant kernel, $z=\int K(z') \mathrm{d}z'$. This is different for GG, II and GI, and so the points are shifted horizontally relative to each other in the three panels.

As we can see in Figure \ref{fig:scale_cuts_comoving}, the different surveys are roughly comparable at a given redshift. Due to the nature of the kernels, we can see that the lensing autocorrelation (i.e. cosmic shear, GG) tends to probe to smaller physical scales than either of the IA components.
The smallest scales probed are in the lowest redshift bins, with KiDS-Legacy and DES Y3 reaching $\sim 0.45 \mathrm{Mpc}/h$. 
Given the lack of an equivalent low redshift bin, HSC Y3 does not reach quite such small scales. As we go upwards in redshift, we do not see large differences in minimum scales, with the three roughly following the same trend. We should stress again that this is an approximate calculation, and that a more complete calculation would involve integrating over the Bessel functions through which the power spectrum is filtered as it enters $\xi_+$ and $\xi_-$. Nonetheless, the lack of significant differences weighs against differences in physical scales included as an explanation for the IA preferences of KiDS-Legacy. 

Finally, to get a better sense of how these scales are weighted in the different surveys, we calculate the signal-to-noise of each redshift bin pair, $S/N^{ij}=D^{ij,T}C^{-1}D^{ij}$. Using this as a weight, we evaluate a weighted mean $R_{\rm min, eff}$ for each survey. For the GI kernel this gives us $\bar{R}_{\rm min,eff}=1.6, 1.5, 2.4$ Mpc$/h$ respectively for DES Y3, KiDS-Legacy and HSC Y3. For II the corresponding minimum scales are $1.9,1.7,2.7$ Mpc$/h$. For cosmic shear GG they are $1.1, 1.0, 1.5$ Mpc$/h$. Again, HSC tends to probe larger scales on average, due to the higher mean redshift. Although the mean minimum scale is lower for KiDS compared with DES, the difference is tiny.

\section{Appendix B. The impact of $\theta$ binning and B-modes}\label{app:theta_binning}

In this Appendix we explore the impact of choices around binning in angular scale on intrinsic alignment inference. Although not physically related, for practical reasons this test is tied in with the question of IA induced B-modes. 

The approach to $\theta$ binning in the model differs between DES and KiDS. The DES Y3 pipeline uses the following expression (see \citealt{y3-methods}) to predict the cosmic shear correlation for redshift bin pair $ij$ (and the same for Y6; see \citealt{y6-modelling}):
\begin{multline}\label{eq:des_proj}
    \xi^{ij}_{\pm} (\theta) = \sum_{\ell} \frac{2\ell + 1}{2\pi\ell^2(\ell+1)^2} \left [ G^+_{\ell,2}(\mathrm{cos\theta}) \pm G^-_{2,\ell}(\mathrm{cos\theta}) \right ] \\
    \times \left(C^{ij}_{\gamma,EE}(\ell) \pm C^{ij}_{\gamma,BB}(\ell) \right ).
\end{multline}
\noindent
The E- and B-mode angular power spectra $C_{\gamma,EE/BB}(\ell)$ are specified by the theory (from power spectra, via the extended Limber equation; \citealt{loVerde08}). The $G^\pm_{\ell,2}$ terms are sums of associated Legendre polynomials. The full expressions can be found in Appendix A and B of \citet{y3-covariance}.
For a $\theta$ bin with limits $[\theta_{\rm min},\theta_{\rm max}]$ the polynomials in Equation \ref{eq:des_proj} are then averaged as:
\begin{equation}\label{eq:des_binav}
    \left [ G^+_{2,\ell} \pm G^-_{2,\ell} \right ]_{\theta} = \frac{\int^{\mathrm{cos}\theta_{\rm max}}_{\mathrm{cos}\theta_{\rm max}} G^+_{2,\ell}(x) \pm G^-_{2,\ell}(x) \mathrm{d}x}{\mathrm{cos}\theta_{\rm max} - \mathrm{cos}\theta_{\rm min}}
\end{equation}
\noindent
This formalism is described by \citet{stebbins96} and treats the curvature of the sky properly. As we can see from Equation \ref{eq:des_binav} however, it weights angles equally in $\mathrm{cos}\theta$, and so does not account for evolution in the number of pairs within the bin.

The KiDS approach (\citealt{asgari21}), in contrast, is as follows.
A finely sampled theory prediction for $\xi_\pm$ is evaluated using the flat sky approximation. We have:
\begin{equation}\label{eq:kids_proj}
    \xi^{ij}_\pm(\theta) = \int_{0}^{\infty} \frac{\ell}{2\pi} \left ( C^{ij}_{\gamma,EE}(\ell) \pm C^{ij}_{\gamma,BB}(\ell) \right ) J_{0/4}(\theta \ell) \mathrm{d}\ell,
\end{equation}
\noindent
where $J_0$ and $J_4$ are Bessel functions of the first kind of 0th and 4th order. As derived in \citet{stebbins96}, Equation \ref{eq:kids_proj} emerges from Equation \ref{eq:des_proj} in the small angle/flat sky limit. An important technical note is that by default the KiDS pipeline assumes $C^{ij}_{\gamma,BB}=0$, which is correct under their fiducial IA model, since NLA does not predict any B-mode signal. Any variants of TATT with either $A_2\neq0$ or $A_{1\delta}\neq0$, however, do predict non-zero $C^{ij}_{\gamma,BB}$. To correctly account for this we make minor additions to our KiDS-like setup to keep track of, and propagate through, the TATT B-mode contribution.

Within a given $\theta$ bin, the theory is then averaged:
\begin{equation}\label{eq:kids_binav}
    \left [ \xi^{ij}_\pm \right ]_\theta = \frac{\sum_{\theta'} N_{\mathrm{p}, \theta'} \xi^{ij}_\pm (\theta') }{\sum N_{\mathrm{p}, \theta'}}.
\end{equation}
\noindent
The sum here runs over the range $[\theta_{\rm min},\theta_{\rm max}]$ for a given angular scale bin. $N_{\mathrm{p}, \theta'}$ is the number of galaxy pairs at a separation $\theta'$ and $\xi^{ij}_\pm$ is the theory from Equation \ref{eq:kids_proj} evaluated at the same angle. In practice this is done by re-measuring the shear two-point functions in fine bins of $\theta$, and using the resulting weighted pair-counts from \blockfont{treecorr}\footnote{\url{https://rmjarvis.github.io/TreeCorr/\_build/html/overview.html}} to provide $N_{\rm p}$.

These two schemes have different approximations, expected to work in different regimes. Specifically, the DES-like approach does not rely on assuming a flat sky, which is expected to produce a correction at large separations. The KiDS-like approach neglects the curved sky, but correctly accounts for exact evolution in number counts across the width of the $\theta$ bins. This correction is expected to be larger in the KiDS case than for DES and HSC, where the fiducial binning is considerably finer.

\begin{figure}
    \centering
    \includegraphics[width=\columnwidth]{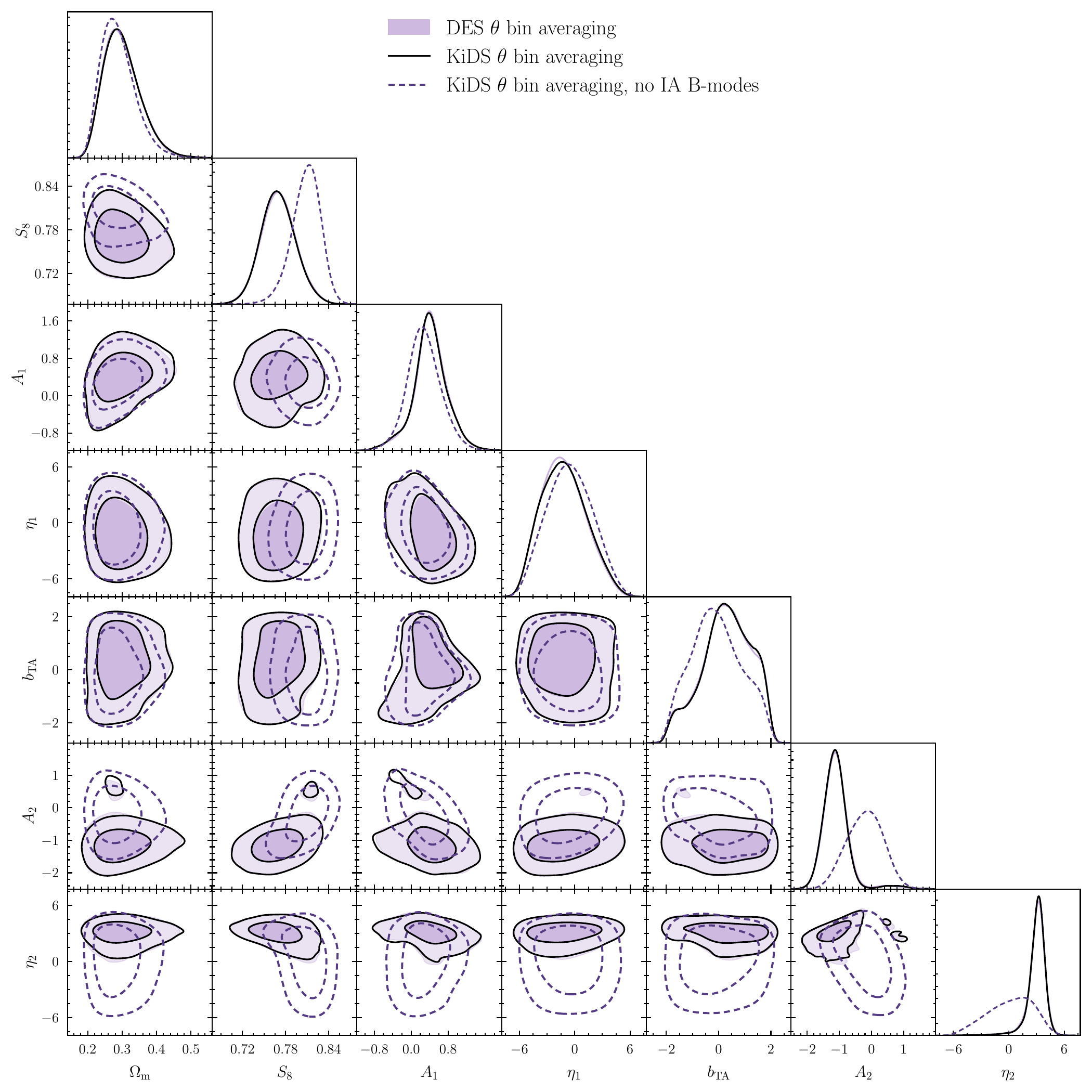}
    \caption{The impact of theory $\theta$ bin averaging on KiDS-Legacy. All contours show the same data, analysed using a DES-like bin averaging approach (Equation \ref{eq:des_binav}; purple), or a KiDS-like approach (Equation \ref{eq:kids_binav}; black solid). The dashed dark purple line shows the KiDS-like approach, but neglecting the TATT-induced B-mode contribution.}
    \label{fig:s8omm_binavg}
\end{figure}

To test the impact of the different $\theta$ bin averaging approaches we analyse KiDS-Legacy using both with a DES-like setup (using Equations \ref{eq:des_proj} and \ref{eq:des_binav}) and a KiDS-like setup (using Equations \ref{eq:kids_proj} and \ref{eq:kids_binav} \textit{with} the B-mode term). All other aspects of the pipeline are as described in Section \ref{sec:theory}. The reason we only use KiDS here is that we have the tabulated galaxy pairs, released with DR5, meaning we can evaluate Equation \ref{eq:kids_binav}; this is not the case for DES and HSC. 
We can see the result by comparing the shaded purple and black contours in Figure \ref{fig:s8omm_binavg}. The two are essentially identical. We also find no change in the best $\chi^2$ or Bayesian evidence. This is also consistent with what we find using a simple point in the centre of the priors: the theory predictions differ by $\Delta \chi^2=0.4$ and differences at the level of the data vector are $<1\%$ on all but the largest scales (where signal-to-noise is low). The lack of a shift here suggests that neither (a) the flat sky approximation nor (b) the use of Equation \ref{eq:des_binav} in place of the exact measured pair-counts, is causing significant biases. Note that the fact that these two are interchangeable does not mean that bin averaging is not important, or that one can simply evaluate the model at some nominal $\theta$; rather it suggests that the respective approximations of the two schemes are not significant, meaning we are free to use either.
It will be useful to return to this this question with future LSST data, regardless of the final choice of binning. The ideal approach would be a hybrid one that incorporates the curved sky correction implemented in DES, but also includes the correct $N_{\rm p}$ weighting.

Things become more interesting when we consider the original KiDS pipeline (KiDS $\theta$ bin averaging, but with no B-mode term in Equation \ref{eq:kids_proj}). This is shown by the dashed lines in Figure \ref{fig:s8omm_binavg}. Essentially without the B-mode contribution the KiDS-Legacy TATT contour shifts upwards in $S_8$, back into agreement with NLA. The preference for non-zero $A_2-\eta_2$ also disappears, leaving a broad posterior consistent with zero. This is interesting, as it suggests the KiDS IA preference discussed in Section \ref{sec:results} is dependent on the B-mode part of the TATT model. We discuss what this might mean physically in Section \ref{sec:interpretation} and \ref{sec:diff_scale_cuts}.

\section{Appendix C. constraining power and effective degrees of freedom }\label{app:nparam}

Typically cosmic shear analyses involve extensive calibration using image simulations, spectroscopic data and other sources of information. This means that we, in general, have fairly informative priors on at least some of the nuisance parameters we end up marginalising over. Additionally, we often include cosmological parameters in our model that are not well constrained by shear alone but nonetheless can correlate with $S_8$ (for example, neutrino mass $m_{\nu}$ and the local expansion parameter $h$). As a result, though the inference can include 10-30 parameters, many of these can be prior-dominated. In such circumstances it is usual to estimate an ``effective" number of free parameters to assess goodness of fit and associated statistics. 

To do this we follow \citet{raveri19} and modify the number of parameters as:
\begin{equation}
    N_{\rm param, eff} = N_{\rm param} - \mathrm{Tr}(\mathbf{C}_{p} \cdot \mathbf{C}^{-1}_{\Pi}),
\end{equation}
\noindent
where $N_{\rm param}$ is the nominal number of free parameters and $\mathbf{C}_p$ and $\mathbf{C}_\Pi$ are the covariance of the posterior and the prior respectively. We estimate $\mathbf{C}_\Pi$ by drawing $\sim 10,000$ random points from the prior associated with each model (using the \blockfont{CosmoSIS} \emph{apriori} sampler). The effective number of degrees of freedom for a given analysis is then this number subtracted from the number of data points used in the likelihood $N_{\rm dof} = N_{\rm data} - N_{\rm param, eff}$. A summary of the effective degrees of freedom of all the models considered in this paper is shown in Table \ref{tab:nparam_eff}.

To find the best fit for a given model, we take the single sample from \blockfont{Nautilus} that maximises the likelihood. Although the associated parameter values are noisy, this gives us a relatively stable estimate for the best $\chi^2$. The Bayesian evidence values used for model comparison in Section \ref{sec:results} are also obtained using \blockfont{Nautilus}.

\begin{table}
	\centering	 
	\vspace{-0.2cm}
	\begin{tabular}{lcccc}
		\hline
            Data (cuts) & Data points & Model & $N_{\rm param}$ & $N_{\rm param, eff}$ \\
            \hline
            DES Y3 & 291 & no IA & 14 & 4.01 \\
            DES Y3 & 291 & NLA-1 & 15 & 4.54  \\
            DES Y3 & 291 & NLA & 16 & 4.77 \\
            DES Y3 & 291 & NLA$+ b_{\rm TA}=1$ & 16 & 4.74 \\
            DES Y3 & 291 & TA no $z$ & 16 & 4.98 \\
            DES Y3 & 291 & TA & 17 & 5.06 \\
            DES Y3 & 291 & TA ($A_{1\delta}$) & 17 & 5.56 \\
            DES Y3 & 291 & TA ($A_{1\delta}, \eta_{1\delta}$) & 18 & 5.37 \\
            DES Y3 & 291 & NLA + $A_2$ & 17 & 5.72 \\
            DES Y3 & 291 & TATT-4 & 18 & 5.46 \\
            DES Y3 & 291 & TATT-5 & 19 & 5.84 \\
            DES Y3 & 291 & NLA per bin & 18 & 5.47 \\
            DES Y3 & 291 & TATT-4 lin$-z$ & 18 & 5.90 \\
            DES Y3 & 291 & TATT per bin & 22 & 8.26 \\
            \hline
            KiDS-Legacy & 274 & no IA & 12 & 2.92 \\
            KiDS-Legacy & 274 & NLA-1 & 13 & 3.59 \\
            KiDS-Legacy & 274 & NLA & 14 & 3.59 \\
            KiDS-Legacy & 274 & NLA$+ b_{\rm TA}=1$ & 14 & 3.68 \\
            KiDS-Legacy & 274 & TA no $z$ & 14 & 3.81 \\
            KiDS-Legacy & 274 & TA & 15 & 3.84 \\
            KiDS-Legacy & 274 & TA ($A_{1\delta}$) & 15 & 4.36 \\
            KiDS-Legacy & 274 & TA ($A_{1\delta}, \eta_{1\delta}$) & 16 & 4.26 \\
            KiDS-Legacy & 274 & NLA + $A_2$ & 15 & 4.35 \\
            KiDS-Legacy & 274 & TATT-4 & 16 & 5.22 \\
            KiDS-Legacy & 274 & TATT-5 & 17 & 5.37 \\
            KiDS-Legacy & 274 & TATT-4 lin$-z$ & 16 & 5.33 \\
            KiDS-Legacy & 274 & NLA per bin & 18 & 5.75 \\
            KiDS-Legacy & 274 & TATT per bin & 24 & 8.96 \\
            \hline
            HSC Y3 & 193 & no IA & 18 & 3.73 \\
            HSC Y3 & 193 & NLA-1 & 19 & 4.31 \\
            HSC Y3 & 193 & NLA & 20 & 4.82 \\
            HSC Y3 & 193 & NLA$+ b_{\rm TA}=1$ & 20 & 5.07 \\
            HSC Y3 & 193 & TA no $z$ & 20 & 5.02 \\
            HSC Y3 & 193 & TA & 21 & 5.51 \\
            HSC Y3 & 193 & TA ($A_{1\delta}$) & 21 & 5.83 \\
            HSC Y3 & 193 & TA ($A_{1\delta}, \eta_{1\delta}$) & 22 & 5.78 \\
            HSC Y3 & 193 & NLA + $A_2$ & 21 & 5.59  \\
            HSC Y3 & 193 & TATT-4 & 22 & 6.03 \\
            HSC Y3 & 193 & TATT-5 & 23 & 6.70 \\
            HSC Y3 & 193 & TATT-4 lin$-z$ & 22 & 6.39 \\
            HSC Y3 & 193 & NLA per bin & 22 & 5.78 \\
            HSC Y3 & 193 & TATT per bin & 26 & 7.73 \\
		\hline
	\end{tabular}
 \caption{Nominal and effective number of free parameters for different data and model setups considered in this paper. The effective number of parameters in each case is calculated as $N_{\rm param, eff} = N_{\rm param} - \mathrm{Tr}(\mathbf{C}_{p} \cdot \mathbf{C}_\Pi^{-1})$ (i.e. the relative gain in constraining power compared to the prior $\Pi$). The effective degrees of freedom (used to evaluate reduced $\chi^2$ and $p-$values) is then $N_{\rm dof} = N_{\rm data} - N_{\rm param, eff}$. Note that all of the above use the $\chi^2=2.0$ scale cuts. }\label{tab:nparam_eff}
\end{table}

\section{Appendix D. Additional results from KiDS-1000}\label{app:kids1000}

As part of this analysis we also included the public KiDS-1000 data in all steps from scale cut validation to inference. These data share some of the calibration methodology (as well as a large fraction of galaxies) with KiDS-Legacy, but are much less constraining. We therefore opt to include KiDS-Legacy in the main sections of the paper, but show KiDS-1000 here for completeness. Details of the data and calibration choices can be found in \citet{asgari21}. As with KiDS-Legacy, we compute the weighted average signal in each $\theta$ bin using the public pair counts released by the KiDS collaboration (see the discussion in Appendix \ref{app:theta_binning}).

The KiDS-1000 source sample contains $\sim21$ million galaxies, with an effective number density of $n_{\rm eff}=6.17$ galaxies/arcmin$^2$ \citep{giblin21}. Galaxies are divided into five redshift bins.
Using simulated analyses, we find $\chi^2=2$ cuts to be sufficient to mitigate biases in \blockfont{Bahamas-8} and gravity only baryon scenarios to $\Delta S_8<0.5\sigma$. We also find that a pivot at $z_{\rm piv}=0.3$ does a good job of avoiding projection effects in the redshift power law parameters $\eta_{1,2}$.

\begin{figure}
    \centering
    \includegraphics[width=\columnwidth]{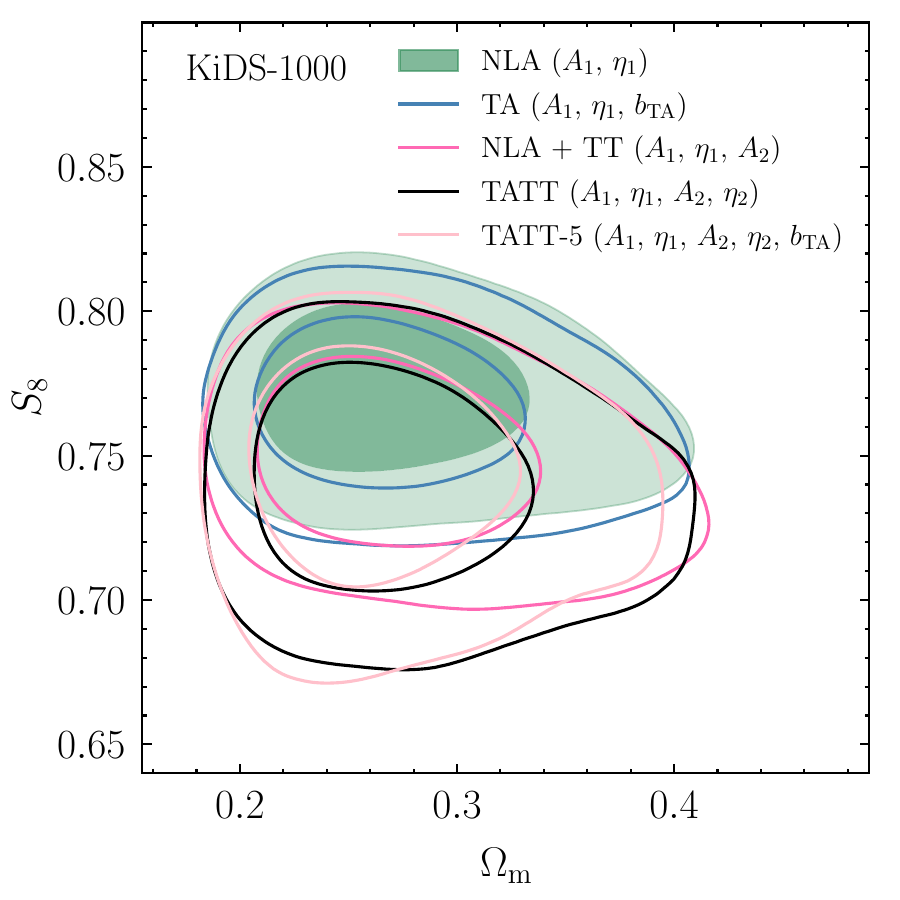}
    \caption{KiDS-1000 cosmic shear cosmology constraints under different IA modelling assumptions. The model gradually builds in complexity as we go from NLA (green shaded contours) to TATT-5 (light pink). The largest shift is seen when non-zero values of $A_2$ are allowed (green to dark pink).}
    \label{fig:s8omm_kids1000}
\end{figure}

A comparison of models run on the KiDS-1000 data can be found in Figure \ref{fig:s8omm_kids1000} and Table \ref{tab:kids1000_models}. We can see a few trends here. First, as with the other datasets, there is a preference for negative $b_{\rm TA}$. This is enough to disfavour model variants with a fixed $b_{\rm TA}=1$ component (the Bayes ratio between versions of NLA with $b_{\rm TA}=1$ and $b_{\rm TA}=0$ is $R=3.1$ in favour of the latter). We find a marginalised mean of:
\begin{equation}
    b_{\rm TA} = -0.60^{+0.46}_{-0.92} \quad \quad \; \text{[KiDS-1000]}
\end{equation}
This broadly agrees with the findings from the other datasets in Section \ref{sec:results:bta}. As can be seen in Figure \ref{fig:s8omm_kids1000}, the choices around $b_{\rm TA}$ cause only small differences in cosmology parameters, with $S_8$ stable to a fraction of a $\sigma$. Note that the best fit $A_1$ is a little bit higher in KiDS-1000 than KiDS-Legacy, meaning the contour looks similar to the HSC one in Figure \ref{fig:ta_all}, with the same slight $A_1-b_{\rm TA}$ degeneracy.  

\begin{table}
	\centering	 
	\vspace{0.2cm}
	\begin{tabular}{c|ccc}
		\hline
              & \textbf{KiDS-1000} & &    \\
            Model & $\mathcal{Z}_{\rm model} /\mathcal{Z}_{\rm NLA}$ & $\chi^2/N_{\rm dof}$ & $p-$value \\
            \hline
            \hline
            no IA & 1.17 & $246/223$ & 0.13  \\
            NLA-1 & 0.94 & $243/222$ & 0.16 \\
            \textbf{NLA} & 1.00 & $241/222$ & 0.18  \\
            NLA + $b_{\rm TA}=1$ &  0.32 & $242/222$  & 0.17  \\
            TA           & 1.09 & $241/222$ & 0.17   \\
            NLA + $A_2$  & 48.72 & $232/222$ & 0.30  \\
            TATT-4       & 25.71 & $232/221$ & 0.29  \\
            TATT         & 17.59 & $231/221$ & 0.30 \\
		\hline
	\end{tabular}
 \caption{Model comparison metrics for KiDS-1000. As in Table \ref{tab:models} we show (left-right) the evidence ratio relative to the baseline 2 parameter NLA model $R=\mathcal{Z}_{\rm model} /\mathcal{Z}_{\rm NLA}$; the best $\chi^2$ achieved by the model (per effective degree of freedom); the $p-$value of that best-fit. For the purposes of evaluating degrees of freedom and $p-$values, we follow the process described in Appendix \ref{app:nparam}.}\label{tab:kids1000_models}
\end{table}

Another interesting feature of Table \ref{tab:kids1000_models} and Figure \ref{fig:s8omm_kids1000} is that opening up flexibility in the quadratic IA term has a non-trivial impact. Once $A_2$ is included as a free parameter, the mean $S_8$ shifts downwards by $\Delta S_8 \sim 1 \sigma$. The effect here is similar to that in KiDS-Legacy (Figure \ref{fig:s8omm_baseline} and Section \ref{sec:results}), in producing a coherent shift to low $S_8$ rather than just a an asymmetric widening of the contours.
Although the $A_2$ parameter is not well constrained in these cases and the posterior is bimodal in the $A_1-A_2$ plane, the shift is accompanied by a small improvement in $\chi^2$. We also see an (albeit small) Bayesian evidence preference for models where $A_2$ is allowed to vary. This suggests something more than a projection effect caused by model nonlinearities.
We also note that similar behaviour was seen in the analysis of \citet{porredon25}, who used DESI lenses to carry out a $3\times2$pt analysis of KiDS-1000, DES Y3 and HSC Y3 (see their Appendix B and Figure 11).

\section{Appendix E. updates since published analyses}\label{app:des_binning}

This Appendix discusses the changes introduced since the respective survey publications. These are mostly minor, with the exception of an update to the HSC redshift priors, which we discuss below.

\subsection{E.1: DES Y3}

As discussed in \citet{mccullough24}, as of February 2025 there is a small update to the fiducial DES Y3 redshift bin assignment. While this did not affect the estimated redshift distributions themselves, it did require recomputing the shear two-point functions, and so resulted in a small change in the data vector relative to the $n(z)$. 

We test the impact in our analysis configuration, testing three cases: no IA marginalisation, TATT with a redshift power law and TATT with a linear $z$ dependence. In each case we find almost no change in cosmological parameters, and a very small worsening of the best fit (by around $\Delta\chi^2\sim0.08$). This is all consistent with the findings of \citet{mccullough24}. The biggest difference at the parameter level is in the IA parameters, with a slight tightening of the contours about $A_1=A_2=0$.

Unlike the fiducial analysis of \citet*{y3-cosmicshear2}; \citet{y3-cosmicshear1}, we do not include shear ratios in the fiducial likelihood when analysing DES Y3. 

\subsection{E.2: KiDS-Legacy}

We use the real-space two-point measurements and calibration choices of \citet{wright25} without modification. Note that our model choices, particularly for IAs and the matter power spectrum, and scale cuts are not the same as in the published analysis. Also bear in mind that the fiducial KiDS-Legacy analysis uses COSEBIs rather than $\xi_\pm$. We therefore do not expect to match their cosmology results exactly.

\subsection{E.3: HSC Y3}

For HSC we choose to use the recalibrated version of the redshift distributions instead of the original ones of \citet{li23,dalal23}. Although the binning is the same, \citet{choppindejanvry25b} use DESI spectra to improve the calibration of the highest two bins in particular. We follow the recommendation of \citet{choppindejanvry25b} and use the results of their clustering redshift analysis on scales $0.3-3 \mathrm{Mpc/h}$\footnote{Available here \url{https://github.com/JeanCHDJdev/desi-y3-hsc}}. This update better constrains the shape of the $n(z)$, which is important for our (IA-related) purposes. It also better characterises the means of the $n(z)$ at high redshift, allowing Gaussian $\Delta z$ priors to be used in all bins (Table 1 of \citealt{choppindejanvry25}). This significantly improves the cosmological constraining power of these data.

\subsection{E.4: Comparing with published results}

\begin{figure*}
    \centering
    \includegraphics[width=\columnwidth]{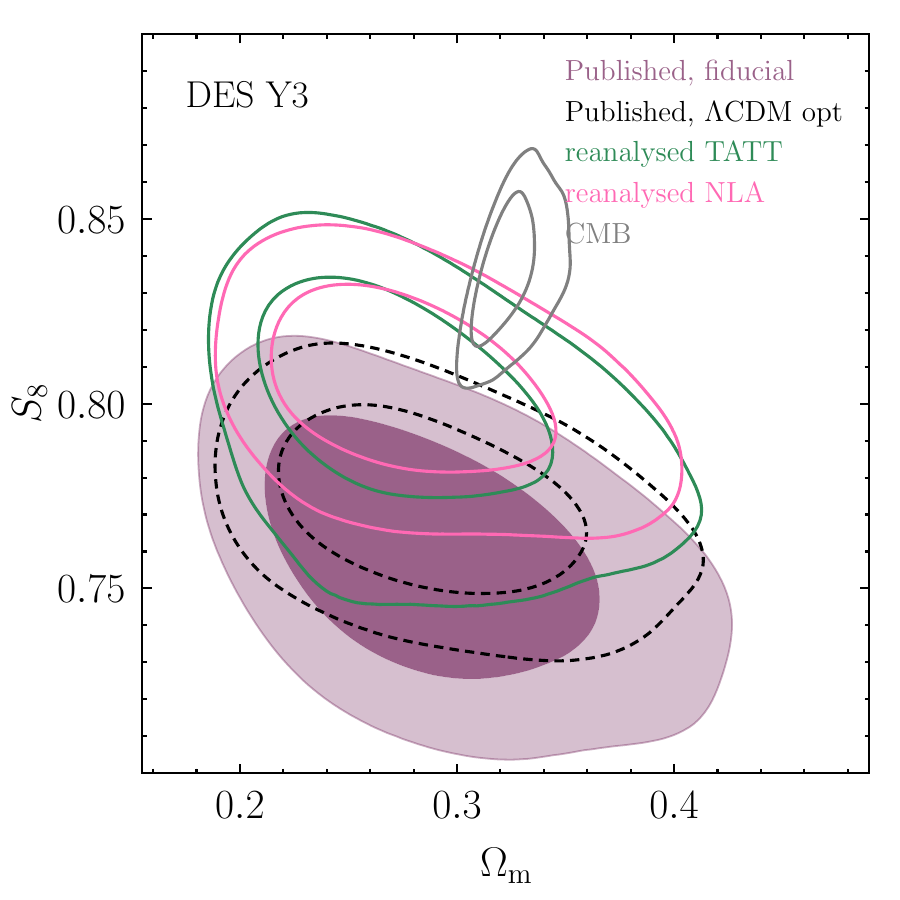}
    \includegraphics[width=\columnwidth]{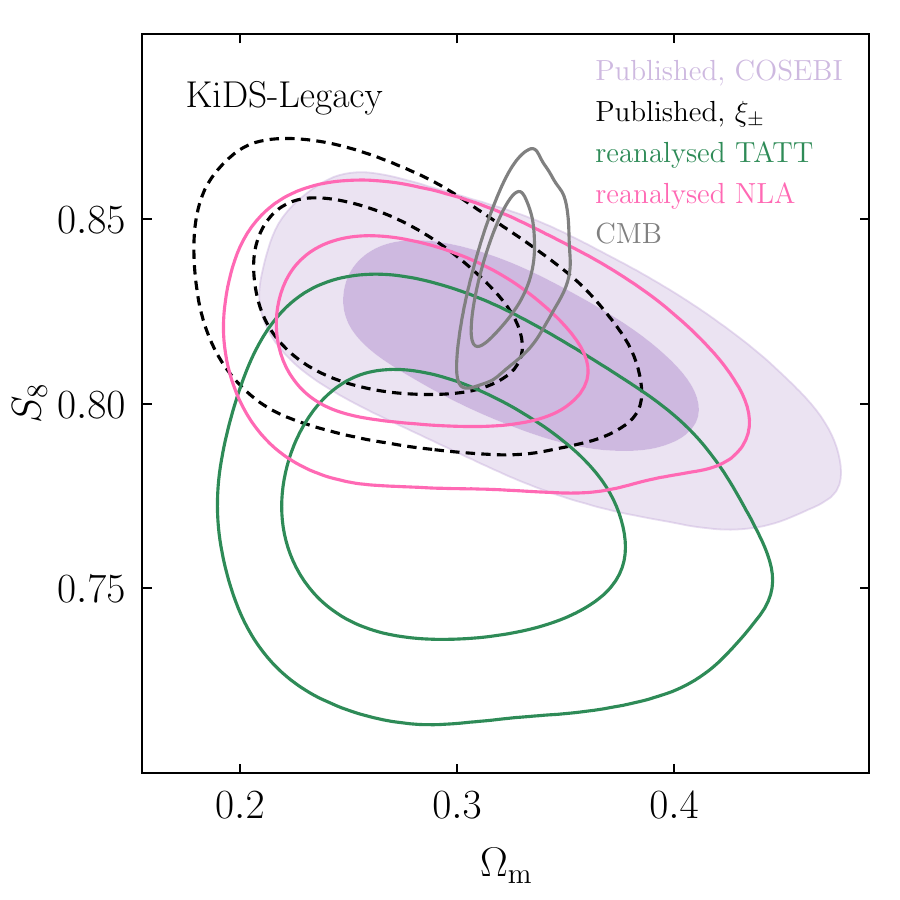}
    \includegraphics[width=\columnwidth]{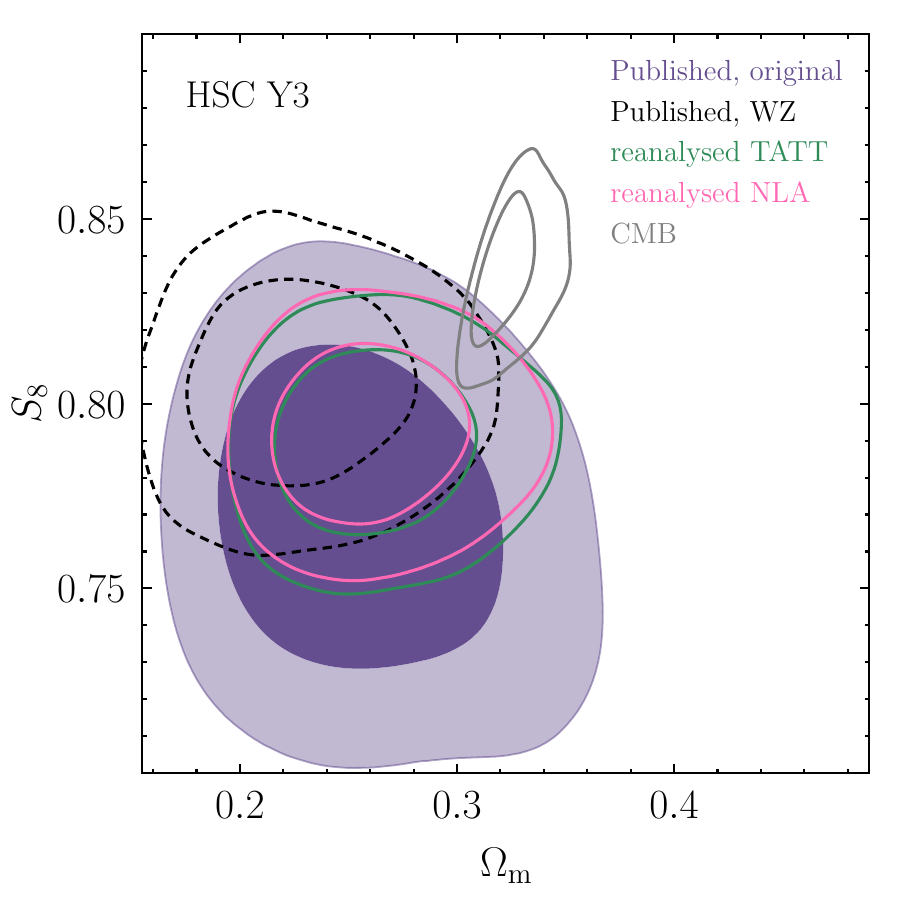}
    \caption{A comparison of the original published cosmology posteriors from the three surveys with our reanalysis. The shaded contours come respectively from: \citet*{y3-cosmicshear2} and  \citet{y3-cosmicshear1} (DES Y3); \citet{wright25} (KiDS-Legacy); \citet{li23} (HSC Y3). We also include three additional cases as black dashed lines: DES Y3 with $\Lambda$CDM optimised scale cuts (\citealt*{y3-cosmicshear2}; \citealt{y3-cosmicshear1}), the $\xi_\pm$ analysis of KiDS-Legacy from \citet{wright25}, and the reanalysis of HSC Y3 by \citet{choppindejanvry25}. The latter demonstrates that the difference in constraining power comes largely from the recalibrated $n(z)$ estimates. The differences between the published and reanalysed posteriors comes from a combination of updates to the data and changes in modelling choices, priors and scale cuts (see Appendix \ref{app:des_binning}).\vspace{0.3cm}}
    \label{fig:published_vs_reanalysed}
\end{figure*}

Each of these cosmic shear datasets has at least one official cosmology analysis, developed by the respective collaborations. For comparison, we plot the public chains from \citet*{y3-cosmicshear2}; \citet{y3-cosmicshear1}; \citet{wright25} and \citet{li23} in Figure \ref{fig:published_vs_reanalysed}. 

Considering each in turn, we see that DES Y3 is shifted by over $1\sigma$ compared with the published chains. Although there are several differing factors that can play a part, one important one is thought to be the relatively conservative cuts in the original papers, which caused a downwards shift in $S_8$ (see Fig. 8 of \citealt*{y3-cosmicshear2}, which shows either a simpler IA model or more optimal scale cuts causes a small upwards shift in $S_8$). The black dashed contour in Figure \ref{fig:published_vs_reanalysed} shows the  ``$\Lambda$CDM optimised" cuts developed by \citet*{y3-cosmicshear2}; \citet{y3-cosmicshear1}. These incorporate more small scale information by dropping the requirement that the cuts pass validation tests both in $\Lambda$CDM and $w$CDM. As we can see, this produces a small upwards shift in the $S_8-\Omega_{\rm m}$ plane.
Another significant factor is the switch from \blockfont{HaloFit} to \blockfont{HMCode2020} to evaluate the matter power spectrum, which was shown by \citet{deskids23} to cause a potentially significant upward shift in $S_8$. In addition to the change in dark matter $P(k)$ model, we also choose to include a fixed baryon feedback component ($\mathrm{log}_{10}T_{\rm AGN}=7.7$), whereas the original Y3 analysis did not.

In the case of KiDS-Legacy, the difference between our NLA reanalysis and the original contour from \citet{wright25} is relatively small (especially in the marginalised $S_8$). The small differences we do see are likely to come from differences in prior choices and the choice of statistics/scale cuts (COSEBIs vs $\xi_\pm$). We can see that the $\xi_\pm$ analysis of \citet{wright25} (black dashed) is closer in $\Omega_{\rm m}$ to our results, but a little bit higher in $S_8$. We should keep in mind however that the choice of scales to use is not the same (either between the published COSEBI and $\xi_{\pm}$, or between our $\xi_{\pm}$ analyses and that of \citealt{wright25}), and so in both cases the shifts are a combination of choices around scale cuts and inherent differences in the statistics. Note also that \citet{wright25} does not consider an IA model equivalent to the green contour in Figure \ref{fig:published_vs_reanalysed}, instead using variants closer to the baseline NLA model (pink).

Finally there is a notable difference in the volume of the HSC contour when comparing published to reanalysed versions. This is predominantly not the result of any change in modelling, but rather the recalibration of \citet{choppindejanvry25}, which we adopt here. Our results here are consistent with, but not identical to, those found by \citet{choppindejanvry25} (see the dashed black contours in Figure \ref{fig:published_vs_reanalysed} and the blue contours in their Fig. 2). The offset here is largely in the $\Omega_{\rm m}$ direction, and arises from a combination of modelling choices (notably \citet{choppindejanvry25} opted to use \blockfont{HMCode2016}), and differences in scale cuts. 
 
\section{Appendix F. Results when dropping bin 1}\label{app:nobin1}

In this appendix we show the results of our KiDS-Legacy analysis with the lowest 1 of 6 redshift bins removed. The motivation here is that the lower bin is typically the most sensitive to IAs, and the expected lensing signal is small. In addition to this, HSC Y3 does not have an equivalently low redshift bin, and so this is a useful exercise understand the differences in stability to model choices. In total cutting bin 1 removes 6 bin pairs (1-1, 1-2 ... 1-6). And 84 data points (the difference between the two shaded bands in Figure \ref{fig:xipm_kids}).

\begin{figure}
    \centering
    \includegraphics[width=\columnwidth]{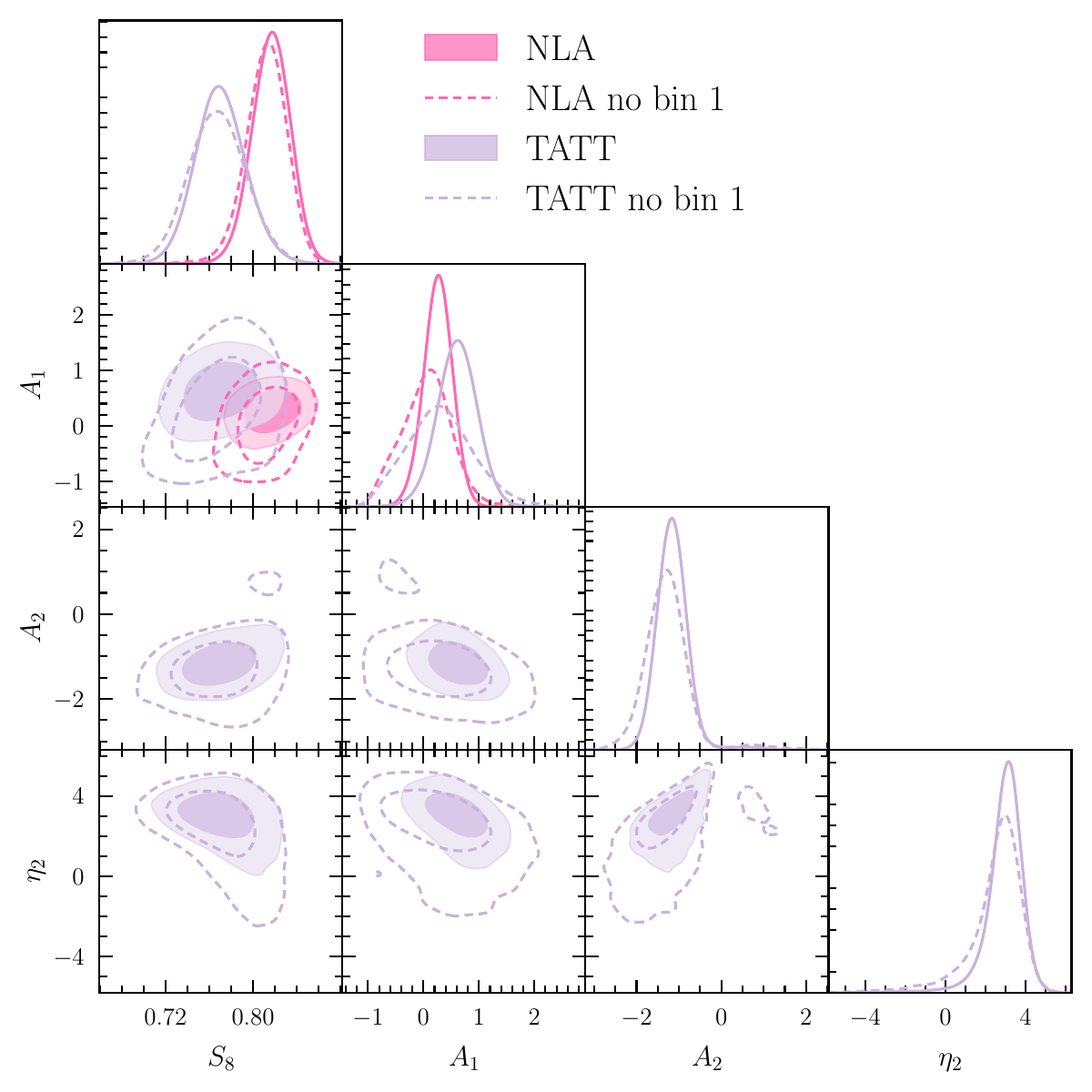}
    \caption{The impact of cutting the lowest redshift bin on IA and cosmological posteriors for KiDS-Legacy. The shaded contours show NLA and TATT analyses with all 6 bins. The dashed contours show the same models, but with bin 1 removed. The primary difference is a degradation in constraining power on $A_1$, with the marginalised $S_8$ posteriors and preference for $A_2\neq0$ relatively unaffected.}
    \label{fig:nobin1}
\end{figure}

We show the $1\sigma$ and $2\sigma$ posteriors on cosmology and IA parameters in Figure \ref{fig:nobin1}. We show NLA (2 parameters) and TATT (4 parameters) in pink and purple, with analyses with and without bin 1 shown by the solid and dashed contours. As we can see, although the extra cut expands the uncertainty, particularly on the linear IA amplitude $A_1$, the results are not qualitatively different. That is, the discrepancy between models is relatively unchanged, and TATT still prefers (the same) large non-zero $A_2$ that evolves with redshift.

Overall this tells us a few things. First, sensitivity to IAs is not limited to the lowest bin. It also suggests that the reasons for the stability seen in the case of HSC are potentially more to do with depth and shape of the $n(z)$ more than the inclusion or not of very low redshift galaxies. It also tells us that the feature in the data leads to $A_2<0$ is not limited to low redshift (although it appears to be, at least somewhat, confined in angular scale; see Section \ref{sec:diff_scale_cuts}).

\vspace{2cm}
\end{document}